\documentclass[a4paper, 11 pt, twoside]{report}
\usepackage[onehalfspacing]{setspace}
\usepackage[top=3.0cm, bottom=3.0cm, left=3.0cm, right = 2.0cm]{geometry}
\usepackage[utf8]{inputenc}
\usepackage[T1]{fontenc}
\usepackage{amsmath, amsfonts, amssymb}
\usepackage[otfmath]{newpxtext}
\usepackage{graphicx}
\usepackage{mathrsfs}
\usepackage{lmodern}
\usepackage{xcolor}				% Controle das cores
\usepackage{microtype} 			% Melhorias de justificação
\usepackage{fancyhdr}
\usepackage{lipsum}
\usepackage[symbols,nogroupskip,sort=none]{glossaries-extra}
\usepackage{tikz}
\usepackage{titlesec}
\usepackage{fmtcount} % Pacote para converter números em palavras
\usepackage{enumitem}
\usepackage[numbers,sort&compress]{natbib}
\usepackage{pdfpages}
\setcitestyle{square,numbers}
\usepackage{subfigure}
\usepackage{physics}
\usepackage{longtable}
\usepackage{booktabs}
\usepackage{array}
\usepackage{epigraph} 
\usepackage[colorlinks=true,
            citecolor=blue,
            linkcolor=blue]{hyperref}

\titleformat{\chapter}[display]
  {\Large\centering}
  {\bfseries\chapterlabel}
  {1ex}
  {\vspace{1ex}\Large\MakeUppercase}

\newcommand{\chapterlabel}{Chapter \Numberstring{chapter}}

\let\oldappendix\appendix
\renewcommand{\appendix}{
  \oldappendix
  \renewcommand{\chapterlabel}{Appendix \thechapter}
}

\titleformat{\section}
  {\normalfont\large\bfseries} % Estilo: Fonte normal, tamanho 'large' e negrito
  {\thesection}                % Rótulo: O número da seção (ex: 1.1)
  {1em}                        % Espaçamento horizontal entre número e título
  {}                           % Código antes do título (vazio aqui)

\newcommand{\erfc}{\operatorname{erfc}}
\newcommand{\F}{\operatorname{F}}

\begin{document}

%--------------------------------------------------------------------------------------------------------------------------------%
%Capa do Projeto%

\newgeometry{top=3.0cm, bottom=2.0cm, left=2.0cm, right = 2.0cm} %remove as margens pre definidas para esta página em específico, deixando com que a capa e a folha de rosto fiquem centralizadas. Todas as páginas após a folha de rosto estão com margens como foi definido no preâmbulo do documento%

%--------------------------------------------------------------------------------------------------------------------------------------%
%Capa e folha de rosto

%\renewcommand{\familydefault}{\sfdefault}
\begin{titlepage}

\thispagestyle{empty}

%%%%%%%%%%%%%%%%%%%%%%%%%%%%%%%%%%%%%%%%%%%%%%%%%%%%%%%%%%%%%%
% University
%%%%%%%%%%%%%%%%%%%%%%%%%%%%%%%%%%%%%%%%%%%%%%%%%%%%%%%%%%%%%%

\begin{center}

{\Large\bfseries Federal University of ABC}

\vspace{0.2cm}

{\large Center of Natural Sciences}

\vspace{0.1cm}

{\large Graduate Program in Physics}

\vspace{2.8cm}

%%%%%%%%%%%%%%%%%%%%%%%%%%%%%%%%%%%%%%%%%%%%%%%%%%%%%%%%%%%%%%
% Title
%%%%%%%%%%%%%%%%%%%%%%%%%%%%%%%%%%%%%%%%%%%%%%%%%%%%%%%%%%%%%%

{\huge\bfseries
Coherent Quantum Hairy Black Holes from Gravitational Decoupling
}

\vspace{0.3cm}

\noindent
\rule{0.75\textwidth}{0.8pt}

\vfill

%%%%%%%%%%%%%%%%%%%%%%%%%%%%%%%%%%%%%%%%%%%%%%%%%%%%%%%%%%%%%%
% Author
%%%%%%%%%%%%%%%%%%%%%%%%%%%%%%%%%%%%%%%%%%%%%%%%%%%%%%%%%%%%%%

{\Large\textbf{Henrique Barros Navarro}}

\vspace{2cm}

\end{center}

%%%%%%%%%%%%%%%%%%%%%%%%%%%%%%%%%%%%%%%%%%%%%%%%%%%%%%%%%%%%%%
% Thesis information
%%%%%%%%%%%%%%%%%%%%%%%%%%%%%%%%%%%%%%%%%%%%%%%%%%%%%%%%%%%%%%

\begin{flushright}
\begin{minipage}{0.55\textwidth}
\small

\textbf{Master's Dissertation}

\vspace{0.4cm}

A dissertation submitted to the Graduate Program in Physics at Universidade Federal do ABC in partial fulfillment of the requirements for the degree of Master of Science in Physics.
\vspace{1cm}

\textbf{Advisor}\\
Prof. Dr. Roldão da Rocha Junior.

\end{minipage}
\end{flushright}

\vfill

%%%%%%%%%%%%%%%%%%%%%%%%%%%%%%%%%%%%%%%%%%%%%%%%%%%%%%%%%%%%%%
% Bottom
%%%%%%%%%%%%%%%%%%%%%%%%%%%%%%%%%%%%%%%%%%%%%%%%%%%%%%%%%%%%%%

\begin{center}

{\large Santo André, Brazil}

\vspace{0.2cm}

{\large 2026}

\end{center}

\end{titlepage}
\pagenumbering{roman}
\thispagestyle{empty}

\begin{center}
    
\large{Henrique Barros Navarro}
\vfill
\Large{\textbf{Coherent Quantum Hairy Black Holes from Gravitational Decoupling}}

\end{center}

\vfill
\hfill
\begin{minipage}{7cm}
A dissertation submitted to the Graduate Program in Physics at Universidade Federal do ABC in partial fulfillment of the requirements for the degree of Master of Science in Physics.
\end{minipage}

\vfill

\begin{center}

{\large Universidade Federal do ABC - UFABC} \\[0.5cm]
{\large Centro de Ciências Naturais e Humanas - CCNH}\\[0.5cm]
{\large Graduate Program in Physics}

\vfill

{\large Advisor: Prof. Dr. Roldão da Rocha Junior.}

\vfill

Santo André, Brazil\\[0.5cm]
2026

\end{center}

%folha de rosto

\restoregeometry
%--------------------------------------------------------------------------------------------------------------------------------------%

%--------------------------------------------------------------------------------------------------------------------------------------%
%Elementos pré textuais
\newpage

\includepdf[]{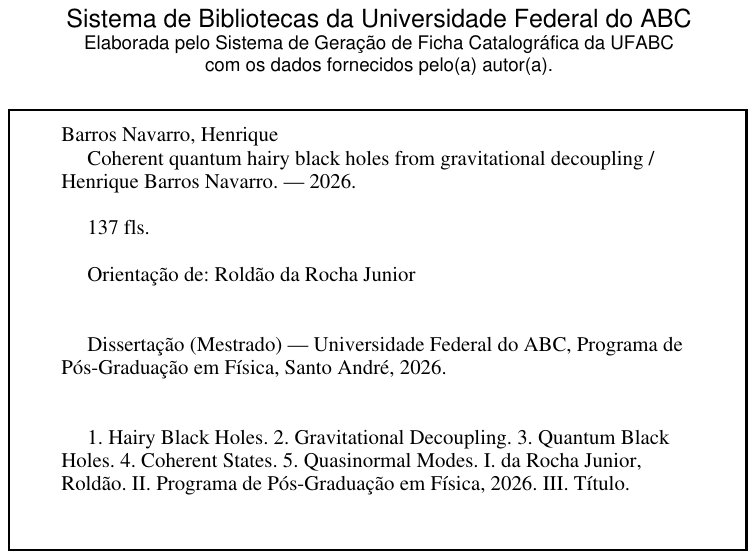}

\newpage
\clearpage
\begin{center}
    \vspace*{\fill}
    Este exemplar foi revisado e alterado em relação à versão original, de acordo com as observações levantadas pela banca examinadora no dia da defesa, sob responsabilidade do autor e com a anuência do orientador.
    \vspace{3em}
\end{center}
\clearpage
\newpage

\restoregeometry %aqui encerra a centralização das margens%\input{Pré-Textual/Alteração}
\newpage
\includepdf{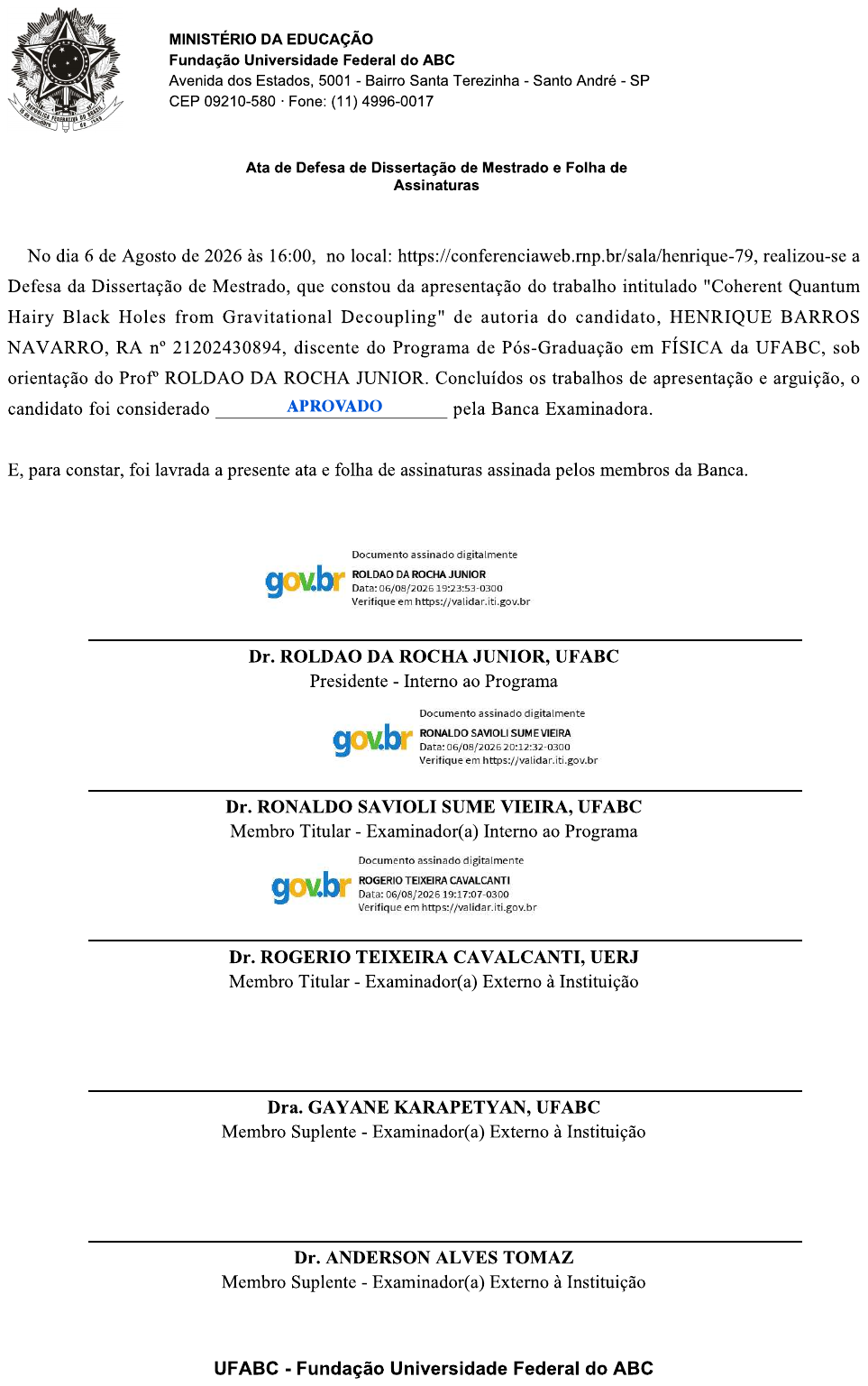}
\newpage
\newpage
\clearpage
\begin{center}
    \vspace*{\fill}
    \textit{This study was financed in part by the Coordenação de Aperfeiçoamento de Pessoal de Nível Superior – Brasil (CAPES) – Finance Code 001}
    \vspace*{\fill}
\end{center}
\clearpage
\newpage

\newpage
\clearpage
\begin{center}
    \vspace*{\fill}
    \textit{To Julia, Joaquim and Thor.}
    \vspace*{\fill}
\end{center}
\clearpage
\newpage

%\input{Pré-Textual/blankpage}
%Epígrafe ("Per Aspera, Ad Astra")

%\thispagestyle{empty}

\epigraph{"There is nothing like looking, if you want to find something. You certainly usually find something, if you look, but it is not always quite the something you were after."}{J.R.R. Tolkien}

\newpage%\input{Pré-Textual/blankpage}
\newpage
\chapter*{Acknowledgments}

Although this work was developed over the last two years, it is truly the result of almost 27 years of growth, learning, failures, and successes. I have never achieved anything alone, because I have always been fortunate to be surrounded by people who supported me in countless ways.

I would like to start by thanking my advisor, Professor Roldão da Rocha. Throughout these last two years, he has been the best advisor I could ask for, not only due to his scientific and teaching competence, but especially for being extremely empathetic, human, and gentle. I have learned much more than I could have expected, and the entire process has surely been much more pleasant because of him. Thank you so much for all the talks, jokes, advice, corrections, patience, and dedication. 

My parents, Elaine and João, I believe, are one of the main reasons why I have decided to pursue a Master's degree. Not because they actively led me to it, but because they have always taught me that knowledge is the most valuable resource one can have in life. Ever since I was born, they have done everything in their power to ensure I had the best possible education. They have always encouraged curiosity, questioning, reading, and learning. I love and thank them for that, and for everything else they have done for me all my life. I would not have been able to do this work if not for their unconditional support.

I would also like to thank my sister, Juliana, for always being my companion and friend throughout many hard times we went through together as a family. It has always been comforting to know that, despite hardship, I would have you by my side. I could not forget to also thank my grandparents, Julia and Joaquim (\textit{in memoriam}). If I am who I am today, it is because of their love and care throughout my childhood. My grandmother, Julia, despite not having completed her elementary education, has always been good at math. If I am a physicist today, it is because she taught me to add and multiply. My grandfather, Joaquim, was the kindest soul I have ever met. He was an exquisite storyteller and a fine artist. If I love hearing and reading stories today, it is because he read them to me first. Thank you, and I love both of you always. I must also thank my two dogs, Thor (\textit{in memoriam}) and Pax, for always being with me and for making my life brighter.

They say friends are the family we choose, and I could not think of better families for myself. I would like to start thanking my friends Lucas Pavan, Matheus Aleixo, and Nicholas Navarrete for our everyday talks, hangouts, jokes, and laughs. To Lucas and Nicholas, I feel immensely grateful for having been with you since school and for seeing all of us grow in life together. To Matheus, I am grateful for having welcomed you into my life and already feel as if we are much older friends. And especially, thank you all for making me feel certain that I will have you to cheer me up even in the darkest times. 

I would also like to thank my friends Gabriela Choi, Gabriel Zolla, and Guilherme Do Val. Guilherme, it has been wonderful to call you my friend for almost all my life and to watch our bond grow even stronger over the years. Gabriel, I feel immensely lucky to have met you by chance in my first year of college and to have gained one of my closest friends. Gabriela, I also feel fortunate to have been at the right place at the right time to see you become such an important part of our lives. Thank you all for the countless lunches, dinners, game nights, and conversations we have shared.

I had the pleasure and fortune of meeting wonderful friends throughout my academic trajectory. Apart from those aforementioned, I would also like to thank Welder Ribeiro, who became my closest friend throughout my physics journey. Thank you for being with me throughout all the hardships we encountered while pursuing these degrees. I would also like to thank Eduardo Lourenço,  Ellen da Silva, William de Pádua, Geovanna Elvira, Lucas de Alexandri, and Vitor Guimarães for sharing some of these good and bad times in physics.

If I am the man I am today, it is because I have been lucky enough to have wonderful women in my life. They have taught me about love and friendship in a way only women can, and because of them, I am a better man. To cite some of them, apart from those already mentioned, I would like to thank Beatriz Malichesqui, Ana Beatriz Castellani, and Alane Pedrosa. You all have been, for different amounts of time, the most wonderful and loving friends a man could have, and I could not thank you enough for this.

I must also thank the people I have met during my years as a teacher at Escola Preparatória da UFABC (EPUFABC). I made some good friends there, who have shown me great support throughout my Master's degree, and for that I am thankful. I want to give special thanks to all those who have been my students throughout these years and trusted me to be their teacher. I have learned and grown a lot because of them.

I firmly believe everyone needs art in their life. It has been one of the greatest sources of support I have found through many difficult moments, including while writing this dissertation. I would like to thank every artist who dedicates their life to making the world more beautiful. In particular, I am deeply grateful to Taylor Swift and Olivia Rodrigo for the songs that have accompanied me throughout these past few years and have been a constant source of comfort during difficult times. I also thank Brandon Sanderson, whose books have been my refuge over the last two years. Although I cannot mention every artist who has been important to me, many others deserve my sincere gratitude.

Finally, I would like to thank all of the teachers, professors, and advisors I had throughout my life. Everything I know and hope to know someday is due to them. They have inspired me not only to seek knowledge, but also to spread it. I hope I can inspire younger generations the same way I have been inspired before. 

The author gratefully acknowledges the support provided by the Coordenação de Aperfeiçoamento de Pessoal de Nível Superior – Brazil (CAPES). This study was financed in part by CAPES – Finance Code 001.

\newpage%\input{Pré-Textual/blankpage}
\chapter*{Abstract}
\addcontentsline{toc}{chapter}{Abstract}

Black holes provide a unique arena for testing gravity in the strong-field regime. Although gravitational-wave observations and black hole imaging have established their astrophysical existence, fundamental issues such as spacetime singularities and the classical no-hair conjecture remain unresolved. In this work, we investigate the quantum properties of a hairy black hole obtained through the gravitational decoupling (GD) method, a systematic framework for generating new solutions of Einstein’s field equations by decoupling gravitational sources. We apply the coherent-state approach to quantum black holes to analyze quantum corrections to the GD geometry, implementing a graviton condensate. We examine how these corrections modify the spacetime structure, with particular emphasis on the regularization of the central singularity, the horizon structure, and the effective matter distribution. Our results provide insight into the interplay between GD and quantum effects, offering a consistent framework for exploring regular hairy black holes beyond the classical regime.

\vspace{1cm}

\noindent\textbf{Keywords:} Hairy Black Holes, Gravitational Decoupling, Quantum Black Holes, Coherent States.

\chapter*{Resumo}
\addcontentsline{toc}{chapter}{Resumo}

Buracos negros constituem um cenário ideal para investigar a gravidade no regime de campo forte. Apesar da observação de ondas gravitacionais e a captura de imagem de um buraco negro terem estabelecido sua existência no contexto astrofísico, questões fundamentais como singularidades do espaço-tempo e a clássica conjectura da ausência de cabelo permanecem em aberto. Neste trabalho, nós investigamos as propriedades quânticas de uma solução de buraco negro com cabelo obtida através do método de desacoplamento gravitacional, um formalismo que possibilita a obtenção de novas soluções das equações de campo de Einstein através do desacoplamento de fontes gravitacionais. Aplicamos a abordagem de estados coerentes para buracos negros quânticos, a fim de analisar correções quânticas na geometria do buraco negro obtida por desacoplamento gravitacional, modelando-o como um condensado de grávitons. Investigamos como tais correções modificam a estrutura espaço-temporal, dando ênfase particularmente na regularização da singularidade central, na estrutura de horizontes, e na distribuição efetiva de matéria. Nossos resultados fornecem uma perspectiva sobre a correlação entre o desacoplamento gravitacional e efeitos quânticos, oferecendo uma metodologia consistente para explorar buracos negros regulares além do regime clássico.

\vspace{1cm}

\noindent\textbf{Keywords:} Buracos negros com cabelo; desacoplamento gravitacional; buracos negros quânticos, estados coerentes.%\input{Pré-Textual/blankpage}

\chapter*{List of Publications}
\addcontentsline{toc}{chapter}{List of Publications}

This dissertation has resulted in the following publication:

\begin{enumerate}

\item
H.~B. Navarro, and R.~da Rocha,

\textit{Coherent quantum hairy black holes from gravitational decoupling: regularity, geodesics, and scalar ringdown},

Classical and Quantum Gravity. Accepted for publication on: 15/07/2026.

DOI:
\url{https://doi.org/10.1088/1361-6382/ae8c0c}

\end{enumerate}%\input{Pré-Textual/blankpage}

\chapter*{List of Symbols}
\addcontentsline{toc}{chapter}{List of Symbols}

\renewcommand{\arraystretch}{1.25}

\begin{longtable}{>{$}l<{$} p{0.72\textwidth}}

\toprule
\textbf{Symbol} & \textbf{Description} \\
\midrule
\endhead

\mathcal{M} & Manifold \\

T_p \mathcal{M} & Tangent vector space \\

\partial_\mu & Partial derivatives with respect to the $\mu$-coordinate \\

\mathbf{g} & Metric tensor \\

g_{\mu \nu} & Metric components \\

\nabla & Covariant derivative in curved spacetime \\

\Gamma^\alpha_{\mu\nu} & Christoffel symbols \\

R^{\rho}_{\phantom{\rho}\sigma \mu \nu} & Riemann curvature tensor \\

R & Ricci scalar \\

R_{\mu\nu} & Ricci tensor \\

G_{\mu\nu} & Einstein tensor \\

T_{\mu\nu} & Energy-momentum tensor \\

S & Action \\

\mathcal{L} & Lagrangian density \\

G_{\rm N} & Newton's gravitational constant \\

c & Speed of light \\

r & Schwarzschild radial coordinate \\

\xi^a & Killing field \\

M & Black hole mass \\

Q & Electric charge \\

J & Angular momentum \\

a & Specific angular momentum \\

\mathcal{K} & Kretschmann scalar \\

r_\star & Tortoise coordinate \\

r_{\rm H} & Event horizon radius \\

r_{\rm CH} & Cauchy horizon radius \\

F_{\mu \nu} & Electromagnetic tensor \\

\theta_{\mu \nu} & Extra energy-momentum tensor in GD \\

\rho & Energy density of a perfect fluid \\

p_r & Radial pressure of a perfect fluid \\

p_t & Tangential pressure of a perfect fluid \\

\alpha & Gravitational decoupling hair parameter \\

\ell & Hair (decoupling) length parameter \\

R_{\rm H} & Gravitational Schwarzschild radius ($2G_{\rm N} M$) \\

N & Number of constituent gravitons \\

\ell_P & Planck scale \\

m_P & Planck mass \\

\epsilon_G & Energy scale of gravitons \\

\lambda_G & Characteristic graviton wave-length \\

\hbar & Reduced Planck constant \\

U_{\rm N} & Newtonian binding energy \\

V_{\rm N} & Classical Newtonian potential \\ 

R_s & Quantum length scale \\

\ket{g} & Coherent state \\

\hat{\Phi} & Scalar field operator \\

f(r) & Metric function of a spherically symmetric geometry\\

V(r) & Effective potential associated with f(r) \\

\Phi(r) & Massless scalar field \\

\Box & Covariant d'Alembert operator \\

V_{\textsc{RN}} & Classical RN potential \\

V_{\textsc{RN}}^{\textsc{q}} & Quantum-corrected RN potential \\

V_{\textsc{GDH}}^{\textsc{q}} & Coherent quantum GD hairy black hole potential \\ 

m(r) & Misner--Sharp mass \\

R_\gamma & Photon ring radius \\

b_c & Critical impact parameter \\

Y_{lm} & Spherical harmonics \\

P_{lm} & Legendre polynomials \\

\Psi & Perturbing scalar field \\

\omega & Quasinormal mode frequency \\

V_0 & Scalar effective potential in the wave equation \\

n & Overtone number of QNMs \\

l & Multipole number of QNMs \\

\bottomrule

\end{longtable}

\chapter*{List of Abbreviations}
\addcontentsline{toc}{chapter}{List of Abbreviations}

\renewcommand{\arraystretch}{1.25}

\begin{longtable}{p{0.18\textwidth} p{0.74\textwidth}}

\toprule
\textbf{Abbreviation} & \textbf{Meaning} \\
\midrule
\endhead

BH & Black Hole \\

CQHBH & Coherent Quantum Hairy Black Hole \\

GD & Gravitational Decoupling \\

GR & General Relativity \\

EEP & Einstein Equivalence Principle \\

GW & Gravitational Wave \\

GWs & Gravitational Waves \\

MGD & Minimal Geometric Deformation \\

EGD & Extended Geometric Deformation \\

DEC & Dominant Energy Condition \\

SEC & Strong Energy Condition \\

QNM & Quasinormal Mode \\

QNMs & Quasinormal Modes \\

RN & Reissner--Nordström \\

WKB & Wentzel--Kramers--Brillouin \\

\bottomrule

\end{longtable}%\input{Pré-Textual/blankpage}
%--------------------------------------------------------------------------------------------------------------------------------------%
%Sumário%

%\thispagestyle{empty}
\tableofcontents

%Essa parte do trabalho leva em conta a paginação de divisões, seções e capítulos. Deverá ser feito após a conclusão da monografia, para que não seja necessário conferir as páginas em que estão inseridos todos os tópicos.

%Os itens pré-textuais, como capa, resumo, dedicatória etc, não deverão estar presentes no sumário, que deve conter apenas a localização dos elementos textuais.

%\input{Pré-Textual/blankpage}
\listoffigures
\addcontentsline{toc}{chapter}{List of Figures}

\listoftables
\addcontentsline{toc}{chapter}{List of Tables}
%--------------------------------------------------------------------------------------------------------------------------------%
%Texto do projeto abaixo%

\cleardoublepage
\pdfbookmark[0]{Main Text}{maintext}
\pagenumbering{arabic}

\pagestyle{fancy}
\fancyhf{}
\fancyhead[LO]{\textit{\nouppercase\leftmark}}
\fancyhead[RE]{\textit{\nouppercase\rightmark}}
\fancyhead[RO]{\thepage}
\fancyhead[LE]{\thepage}
%\fancyfoot[c]{\thepage}
%--------------------------------------------------------------------------------------------------------------------------------%
%--------------------------------------------------------------------------------------------------------------------------------%
%--------------------------------------------------------------------------------------------------------------------------------%
%--------------------------------------------------------------------------------------------------------------------------------%
%--------------------------------------------------------------------------------------------------------------------------------%
%--------------------------------------------------------------------------------------------------------------------------------%
%--------------------------------------------------------------------------------------------------------------------------------%
%--------------------------------------------------------------------------------------------------------------------------------%
%--------------------------------------------------------------------------------------------------------------------------------%
%--------------------------------------------------------------------------------------------------------------------------------%
%--------------------------------------------------------------------------------------------------------------------------------%
%--------------------------------------------------------------------------------------------------------------------------------%

\chapter{Introduction}

General Relativity (GR) is one of the foundations of modern physics. Since Einstein first proposed this new framework as the theory explaining the gravitational interaction in 1915, GR has been subjected to various tests and has proven to be consistent with our macroscopic observations of the universe. 

One of the most recent and remarkable feats of GR was the detection of gravitational waves (GWs) by laser-interferometric observatories, which has advanced the understanding of the strong-field regime of gravity \cite{LIGOGW150914}. Emitted during the late stages of binary mergers, GWs enable tests of solutions to the Einstein field equations and their extensions. In particular, the ringdown phase of compact binary coalescences is governed by quasinormal modes (QNMs), which are sensitive to deviations from the Kerr and Reissner--Nordström (RN) geometries. Consequently, GW observations provide a powerful probe of black hole hair and short-range modifications of gravity. 

The no-hair conjecture of black holes implies that during gravitational collapse, only three parameters characterize the black hole: Its mass $M$, angular momentum $J$, and electric charge $Q$, and additional independent parameters are referred to as hair. However, the classical no-hair conjecture is expected to be modified once quantum effects are taken into account. {The possibility of testing the no-hair conjecture has become one of the main scientific goals of gravitational-wave astronomy. Within GR, the ringdown spectrum of an isolated black hole is completely determined by its conserved charges, implying that all QNM frequencies are uniquely fixed once the final mass, angular momentum, and charge are specified. Therefore, any statistically significant deviation from the predicted spectrum may indicate the existence of additional degrees of freedom, modifications of the underlying gravitational dynamics, or the onset of quantum gravitational effects. }

From this perspective, black holes endowed with additional hair provide well-motivated theoretical laboratories for investigating departures from the classical picture. Extra gravitational sectors, scalar fields, or effective matter sources can modify both the spacetime geometry and the associated perturbation potentials, leading to observable changes in the QNM spectrum, shadow properties, lensing observables, and particle dynamics. Such modifications are expected to become particularly relevant in the strong-field regime, where classical GR is likely to receive corrections from more fundamental theories. Concomitantly, quantum-gravitational effects are also expected to manifest most prominently in regions of extremely large spacetime curvature, such as the vicinity of black hole horizons or central singularities. Although a complete theory of quantum gravity remains unknown, effective approaches that consistently incorporate quantum corrections into classical geometries offer valuable insights into possible observable signatures. The combination of black hole hair with quantum corrections therefore provides a particularly consistent and compelling framework for exploring deviations from classical GR while maintaining analytical control over the underlying spacetime solutions.

In this work, we make use of the gravitational decoupling (GD) framework, which is an approach that has emerged as a robust framework for constructing self-gravitating compact stellar configurations and black holes from seed solutions in GR \cite{Ovalle2017a,ovalle2019decoupling}. This technique naturally induces anisotropic matter distributions and allows for analytical solutions of the Einstein field equations through the introduction of additional sources in the energy-momentum tensor, encoding tidal and gauge charges, scalar hair, or any contributions from extended theories of gravity \cite{contreras2021gravitational,Leon:2023nbj,Yousaf:2024src,Ramos:2021drk, Sharif:2023ecm, Morales:2018urp, Panotopoulos:2018law, Singh:2019ktp,Casadio:2015gea,daRocha:2021sqd}. Relativistic nuclear theory indicates that stellar interiors at high densities develop pressure anisotropies \cite{Gavassino:2023xkt,Berkimbayev:2025ail}, which are naturally accommodated by the  GD method, where the additional gravitational sector induces effective radial and tangential pressures that differ even when starting from isotropic seed solutions
~\cite{Heras:2018cpz, Torres:2019mee, Hensh:2019rtb, Maurya:2023uiy, Iqbal:2025xqf, Tello-Ortiz:2023poi,Khatoon:2025spa,Zubair:2026znq,Fernandes-Silva:2018abr}.  
The GD approach plays a prominent role in gauge/gravity correspondences, accounting for black hole solutions in the infrared (IR) regime \cite{daRocha:2017cxu,Meert:2020sqv,Casadio:2017sze,Meert:2021khi,daRocha:2012pt,Abdalla:2009pg}, including holographic entanglement entropy approaches \cite{daRocha:2020gee,DaRocha:2019fjr}.  GD black holes have been extensively investigated through gravitational lensing analyses \cite{Cavalcanti:2016mbe,Wang:2025hzu,Liang:2024xif}, redshift measurements \cite{Gabbanelli:2018bhs}, and studies within analog gravity \cite{daRocha:2017lqj,Casadio:2024uwj,Li:2022hkq}.

An important recent advancement especially is the emergence of black hole solutions with gravitational decoupling (GD) hair \cite{ovalle2021hairy,Rincon:2019jal,Avalos:2023ywb,Albalahi:2024vpy,Sharif:2025oeu,Andrade:2025xxl,Prihadi:2025rwg,dePaiva:2025eux}. GD hairy black holes possess extra degrees of freedom that are not related to quasilocal conserved charges, and the study of such primary hair contributes meaningfully to the consistent analytical modeling of compact objects and black holes within GR and quantum gravity frameworks. Extensions of GD hairy black holes to asymptotically AdS spacetimes have also been reported \cite{Zhang:2022niv,Lin:2024ubg}. From an observational perspective, their QNM mode spectra and associated signatures have been investigated in Refs. \cite{Guimaraes:2025jsh,Cavalcanti:2022cga,Ribeiro:2025ohn,Yang:2022ifo,Avalos:2023jeh,Al-Badawi:2024iax,Tello-Ortiz:2024mqg}. 
The thermodynamic stability of GD hairy black holes has been analyzed in Refs. \cite{Ditta:2023arv,Mansour:2024mdg,Mahapatra:2022xea,Misyura:2024fho,Astefanesei:2024wfj}, while possible astrophysical accretion scenarios were proposed in Ref. \cite{Rehman:2023eor}. The GD hairy black hole solution developed in \cite{ovalle2021hairy} will be employed thoroughly in this work to build a model of a coherent quantum GD hairy black hole, which is a quantum-corrected version of the referred hairy black hole solution.

The nature of spacetime at trans-Planckian scales remains one of the central open problems in gravitational physics. Although classical solutions of GR accurately describe macroscopic phenomena, they generically predict curvature singularities, signaling the breakdown of the theory \cite{Casadio:2021gdf}. Black holes, in particular, suggest that quantum effects must modify the classical description in the high-curvature regime. A relevant framework addressing this issue is provided by the corpuscular, or coherent-state, approach to gravity, in which classical fields emerge as macroscopic quantum states of many weakly interacting quanta \cite{Casadio:2017cdv,casadio2022geometry,Muck:2016stv}. The gravitational field can be described as a coherent state of gravitons, and black holes correspond to Bose--Einstein condensates of soft gravitons, whose collective dynamics reproduce the classical geometry in a mean-field limit \cite{Casadio:2015bna,Giusti:2019wdx}. This viewpoint is formalized in the quantum $N$-portrait of black holes \cite{Dvali:2011aa}, which provides a microscopic interpretation of black hole entropy, evaporation, and deviations from exact thermal behavior, predicting the existence of quantum hair \cite{Dvali:2012rt}. Within this framework, the coherent state approach to quantum black holes offers a straightforward quantum-mechanical implementation of these ideas, without aiming to constitute an ultraviolet-complete theory of quantum gravity, while capturing leading quantum corrections to the classical black hole geometry. Collective effects of the graviton condensate were further shown to modify semiclassical expectations near the horizon \cite{Flassig:2012re}. These effects were scrutinized in the context of the GD setup \cite{Casadio:2016aum,fernandes2018extended}. A thorough quantum field-theoretical approach to graviton bound states is reported in Refs. \cite{Hofmann:2014jya,Casadio:2013hja}, whereas Ref. \cite{Battista:2023iyu} discusses quantum geometries in the context of effective field theory models of gravity.

Related developments were pursued within effective quantum-geometry approaches, in which a smeared structure replaces a sharply defined horizon. The horizon properties of quantum black holes were studied in Refs. \cite{Casadio:2015jha, Cavalcanti:2022adb}. They have since been extended to increasingly realistic quantum-corrected Schwarzschild and RN  geometries, as well as rotating quantum black holes \cite{Cadoni:2018dnd}. The role of quantum hair and its contribution to entropy was investigated in Ref. \cite{Feng:2024bsx}, and quantum effects during gravitational collapse were analyzed in Ref. \cite{Calmet:2023met}. Black holes with quantum matter cores were proposed in Refs. \cite{Casadio:2024lzd,Casadio:2023pmh}, and the construction of coherent quantum black holes carrying electric charge was accomplished, e.g., in Refs. \cite{feng2025horizon,Antonelli:2025mcv,Meert:2025cct}. Therefore, GD hairy black holes can provide a natural arena in which quantum gravitational effects can manifest at horizon scales while remaining consistent with classical behavior at large distances.

An important consequence of the corpuscular or coherent-state picture is the emergence
of an intrinsic length scale associated with the spread of the graviton wavefunction. Since a
coherent state cannot support arbitrarily short wavelengths, the resulting spacetime geometry
is effectively smeared at small scales, providing a natural mechanism for regularizing curvature divergences \cite{casadio2016matter}. Several recent works have implemented this idea by introducing Gaussian or other smearing functions in momentum space, yielding quantum-corrected black hole metrics that are non-singular and exhibit modified horizon structures \cite{Cirilo-Lombardo:2023cxb}.

In this work, we construct coherent quantum GD hairy black holes by applying the coherent-state Gaussian smearing procedure to the classical GD solution. In particular, the mass and charge contributions in the metric function are replaced by their coherent-state counterparts obtained from a graviton condensate with finite spatial extension, while the GD deformation sector responsible for the gravitational hair is consistently incorporated. The resulting geometry preserves the asymptotic behavior of the classical solution at large distances, where the graviton condensate behaves effectively as a point source, while significantly modifying the near-core region and regularizing the central singularity.

We then analyze the resulting spacetime in detail, computing the effective stress-energy tensor, Misner--Sharp mass, and the associated energy density and pressures. We further study the horizon structure and causal properties, as well as the behavior of curvature invariants near the origin, identifying conditions under which the geometry is regular. We proceed to examine geodesic motion and optical observables, highlighting the combined effects of quantum
corrections and GD hair. Finally, we compute and analyze the QNMs of the coherent quantum GD hairy black hole under scalar field perturbations, comparing them to the frequencies of classical GR solutions. These results have been compiled in Ref. \cite{navarro2026coherent}.

The coherent quantum GD hairy black hole developed in this work provides a unified theoretical framework in which the effects of primary gravitational hair and coherent-state quantum corrections can be investigated simultaneously. By combining the gravitational decoupling formalism with the coherent-state approach, the resulting spacetime incorporates physically motivated deformations of the classical geometry together with quantum modifications arising from the finite spatial extension of the graviton condensate. This interplay provides an analytically tractable setting for studying how both mechanisms jointly affect the horizon structure, geodesic motion, optical observables, and the QNM spectrum of black holes.

{Ultimately, the construction and analysis of coherent quantum GD hairy black holes contribute to the broader effort of understanding how quantum gravitational phenomena may manifest in realistic astrophysical environments. As current and next-generation gravitational-wave detectors continue to improve their sensitivity, increasingly precise measurements of black hole ringdown signals may be able to constrain or reveal deviations from the predictions of classical GR. In this context, the present model provides a valuable theoretical laboratory for exploring the observational consequences of quantum corrections and gravitational hair, while strengthening the connection between analytical black hole physics, quantum gravity phenomenology, and gravitational-wave astrophysics.}
This work is organized as follows. In Chapter \ref{chap: GR} we start by defining the main aspects of GR, such as the concepts of spacetime as a four-dimensional manifold, tensors, the metric, the concept of curvature, and finally the Einstein field equations. In Chapter \ref{chap:BH} we discuss the basic theory of black holes in GR, and briefly summarize the main features of the Schwarzschild and Reissner--Nordström black hole solutions, defining the concepts of curvature singularities and event horizons. In Chapter \ref{chap: GD} we detail the gravitational decoupling approach and how it can be used to generate new solutions of the Einstein equations from previously known ones. We give special attention to the derivation of the hairy black hole solution done in Ref. \cite{ovalle2021hairy}, which is, as previously mentioned, the main solution we explore throughout this work. In Chapter \ref{chap:coherent}, we start by giving an overview of the coherent states approach to quantum black holes, then proceed to apply it to the GD hairy black hole solution obtained in the previous chapter, yielding the coherent quantum GD hairy black hole solution. Afterwards, we investigate some of the main features of this quantum-corrected geometry, such as the associated energy-momentum tensor, the regularity conditions, and observational properties in the strong-field regime. Chapter \ref{chap: QNM} is dedicated to the discussion and application of the basic theory of scalar ringdown of black holes to our coherent quantum GD hairy black hole. The quasinormal frequencies are obtained via the third-order WKB approximation. We show how the real and imaginary frequencies are affected by both the quantum corrections and the GD hair charges, and verify relevant deviations from the classical GD hairy black holes and, in particular, from the Schwarzschild geometry. Finally, Chapter \ref{chap:conclusion} presents conclusions and outlines possible extensions regarding applications of coherent quantum GD hairy black holes.

\chapter{General Relativity}
\label{chap: GR}

This chapter is dedicated to an overview of the basics and essentials of Einstein's General Relativity (GR). This work is developed within this theoretical framework, and it can be defined as a four-dimensional theory of gravitation in which spacetime is dynamical. GR has been our best description of gravitational interactions for more than a hundred years, and has been tested extensively. One of the most recent and important achievements of the theory was the detection of Gravitational Waves (GW) by the LIGO/Virgo collaboration in 2015, generated in the merger of compact objects in binary systems \cite{LIGOGW150914}. Another important event was the recent imaging of the supermassive black hole in the center of the galaxy M87 by the Event Horizon Telescope (EHT) Collaboration \cite{EHT:2019dse}, which further supported the existence of black holes, predicted by GR.

    Despite being consistently proven to describe a theory for macroscopic gravitational interactions, GR appears to be inconsistent with the basic principles of Quantum Mechanics. The quest for a quantum description of gravity has led theoretical physicists to different frameworks, but it remains an open problem in the field. In this case, black hole physics could provide an effective approach to studying how gravity behaves when quantum effects are not negligible.

We start this chapter by defining the GR viewpoint of spacetime and how it can be properly described as a four-dimensional manifold. We next discuss basic notions of tensors and differential geometry, which is the basic mathematical framework on which GR is built. We then proceed to introduce Einstein's field equations, which are the set of equations that describe the dynamical properties of spacetime, and finish the chapter by introducing the basic concepts surrounding black holes and the relevant black hole solutions for the rest of our work. 

\section{The spacetime manifold}

Within the framework of GR, gravity is seen as the curvature of spacetime (the set of all events). Because of that, one of the first and most important definitions we must make is: What exactly is spacetime? The mathematical model used for spacetime defines it as a pair $(\mathcal{M}, \mathbf{g})$, where $\mathcal{M}$ is a four-dimensional differentiable manifold, and $\mathbf{g}$ is a Lorentzian metric on $\mathcal{M}$ \cite{Hawking:1973uf}. A differentiable manifold on which a symmetric $\binom{0}{2}$ tensor field $\mathbf{g}$ has been employed to act as the metric at each point is called a pseudo-Riemannian manifold, which is the case for the spacetime manifold of GR. The metric tensor endows the structure of the manifold and will be the object that completely defines its curvature \cite{Schutz:1985jx}.

An important property of the spacetime manifold is that, although it may possess curvature globally, it always admits a locally flat tangent space $T_p \,\mathcal{M}$ at every point. This property is commonly referred to as local flatness and reflects the fact that, in a sufficiently small neighborhood of any point $p$ in spacetime, the geometry can be approximated by that of flat Minkowski space. Physically, this means that one can always define a local Lorentz frame in a curved spacetime, and thus we can always construct a local inertial frame at any event. This property is closely related to the equivalence principle, which states that locally the effects of gravity can be eliminated by an appropriate choice of reference frame \cite{Schutz:1985jx, carroll2019spacetime}.

The tangent space $T_p \, \mathcal{M}$ is a vector space that can be identified with the space of directional derivative operators along curves through $p$. By defining the tangent vectors as directional derivatives, we define them in a way that refers only to the intrinsic structure of the manifold, not to its possible embeddings in $\mathbb{R}^n$. To properly define a tangent vector in such a vector space, we start by defining $\mathcal{F}$ as the space of all smooth functions on $\mathcal{M}$ (that is, $C^{\infty}$ maps $f: \mathcal{M} \mapsto \mathbb{R}$). Each curve through a point $p$ in the manifold defines an operator in this space, the directional derivative, which maps $f \mapsto df/d\lambda$ at $p$ \cite{carroll2019spacetime, Wald:1984rg}.

One possible basis for the tangent space $T_p \, \mathcal{M}$ is formed by the set of $n$ directional derivatives at $p$, namely the partial derivatives $\partial_\mu$ at $p$, where we consider a coordinate chart with coordinates $x^\mu$. This can be mathematically expressed as
\begin{equation}
    \frac{d}{d\lambda} = \frac{d  x^\mu}{d\lambda} \,\partial_\mu \, ,
\end{equation}
where $d/d\lambda$ is the tangent vector to the curve with parameter $\lambda$, and $dx^\mu / d\lambda$ are the components of such tangent vector. This particular basis $\hat e_{(\mu)} = \partial_\mu$ is known as a coordinate basis for $T_p \, \mathcal{M}$ \cite{carroll2019spacetime}.

The transformation law for such vectors under changes of coordinates is immediate. Since the basis vectors are $\hat e_{(\mu)} = \partial_\mu$, the basis in a new coordinate system $x^{\mu'}$ are given by the chain rule as
\begin{equation}
    \partial_{\mu'} = \frac{\partial x^\mu}{\partial x^{\mu'}} \, \partial_\mu \, .
\end{equation}
The transformation law for vector components, demanding that the vector $V = V^\mu \partial_\mu$ remains invariant under a change of basis, reads
\begin{equation}
    V^\mu \partial_\mu = V^{\mu '} \partial_{\mu '} = V^{\mu '}  \frac{\partial x^\mu}{\partial x^{\mu'}} \, \partial_\mu \, ,
\end{equation}
and hence, since the matrix $\partial x^{\mu'}/\partial x^{\mu}$ is the inverse of the matrix $\partial x^{\mu}/\partial x^{\mu '}$, we can define the vector transformation law as 
\begin{equation}
    V^{\mu'} = \frac{\partial x^{\mu'}}{\partial x^{\mu}} \, V^{\mu} \, .
\end{equation}

Having defined the tangent space $T_p \,\mathcal{M}$ and its tangent vectors, we can now define the dual space $T^*_p \, \mathcal{M}$ that contains dual vectors (one-forms) as elements of the dual vector space. The cotangent space $T_p^* \mathcal{M}$ is the set of linear maps $\omega: T_p \, \mathcal{M} \mapsto \mathbb{R}$. The main example of a one-form is the gradient of a function $f$, which we denote as $\dd f$. The action on a vector $d/d\lambda$ is the directional derivative of the function \cite{carroll2019spacetime}
\begin{equation}
    \dd f \left(\frac{d}{d\lambda}\right) = \frac{df}{d\lambda} \, . \label{eq: one form over a vector}
\end{equation}

The same way partial derivatives along coordinate axes are a natural basis for the tangent space, the gradients of the coordinate functions $x^\mu$ provide a natural basis for the cotangent space $T_p^* \, \mathcal{M}$. The relation \eqref{eq: one form over a vector} leads to
\begin{equation}
    \dd x^\mu (\partial_\nu) = \frac{\partial x^\mu}{\partial x^\nu} = \delta^\mu_\nu \, .
\end{equation}
So we can conclude that the gradients $\{\dd x^\mu\}$ make an appropriate set of basis one-forms. An arbitrary one-form is expanded into its components as $\omega = \omega_\mu \, \dd x^\mu$, and the transformation law for basis one-forms reads
\begin{equation}
    \dd x^{\mu '} = \frac{\partial x^{\mu'}}{\partial x^\mu} \, \dd x^\mu \, .
\end{equation}
For the one-form components, their transformation law is defined as
\begin{equation}
    \omega_{\mu '} = \frac{\partial x^{\mu}}{\partial x^{\mu '}} \, \omega_\mu \, .
\end{equation}
The generalization of vectors and dual vectors can be done through the definition of tensors. Let $V$ be a finite-dimensional vector space and $V^*$ denote its dual vector space. A $(k, l)$ tensor $\mathbf{T}$ is defined as being the multilinear map from a set of $k$ dual vectors and $l$ vectors to $\mathbb{R}$, that is \cite{Wald:1984rg}
\begin{equation}
    \mathbf{T} : \underbrace{V^* \times \dots \times V^*}_k \times \underbrace{V \times \dots \times V}_l \mapsto \mathbb{R} \, .
\end{equation}
In other words, given $k$ dual vectors and $l$ vectors, $\mathbf{T}$ produces a real number, and it does so in such a manner that if we fix all but one of the vectors or dual vectors, it is a linear map on the remaining variable. According to this definition, a tensor of type $(0,1)$ is the definition of a dual vector, while a $(1,0)$ tensor is an ordinary vector \cite{Wald:1984rg}.

The components of the tensor $\mathbf{T}$ in a coordinate basis can be obtained by acting the tensor on basis one-forms and vectors, 
\begin{equation}
    T^{\mu_1 \ldots \mu_k}_{\phantom{\mu_1 \ldots \mu_k}{\nu_1 \ldots \nu_l}} = T(\dd x^{\mu_1}, \dots , \dd x^{\mu_k}, \partial_{\nu_1}, \dots,  \partial_{\nu_l}) \, .
\end{equation}
This is equivalent to the expansion
\begin{equation}
    \mathbf{T} = T^{\mu_1 \dots \mu_k}_{\phantom{\mu_1 \dots \mu_k}{\nu_1 \dots \nu_l}} \; \partial_{\mu_1} \otimes \dots \otimes \partial_{\mu_k} \otimes \dd x^{\nu_1} \otimes \dots \otimes \dd x^{\nu_l}\, ,
\end{equation}
where the operation $\otimes$ denotes the outer (or tensor) product. One way to construct tensors is to take the outer product of vectors and dual vectors \cite{Wald:1984rg}. The transformation law for tensors is a consequence of the previously defined transformation laws of vectors and one-forms, and it can be read as
\begin{equation}
    T^{\mu_1' \ldots \mu_k'}_{\phantom{\mu_1 \ldots \mu_k}{\nu_1' \ldots \nu_l'}} = \frac{\partial x^{\mu_1'}}{\partial x^{\mu_1}} \dots  \frac{\partial x^{\mu_k'}}{\partial x^{\mu_k}} \,  \frac{\partial x^{\nu_1}}{\partial x^{\nu_1'}} \dots \frac{\partial x^{\nu_l}}{\partial x^{\nu_l'}} \, T^{\mu_1 \ldots \mu_k}_{\phantom{\mu_1 \ldots \mu_k}{\nu_1 \ldots \nu_l}} \, . \label{eq: tensor transformation law}
\end{equation}

In many books that cover the topic of tensors, Eq. \eqref{eq: tensor transformation law} is treated as the defining property of a tensor. While it is not an incorrect approach, the definition of a tensor as a multilinear map on vectors and dual vectors is much more convenient and general, since it does not depend on the choice of a coordinate system, and thus, the quantity defined by the tensor will not change when we change the coordinate system. This definition reflects the most important aspect of a tensor, which is the fact that tensors are geometrical entities that are independent of a choice of coordinate system \cite{Wald:1984rg, carroll2019spacetime}.

\section{The metric tensor and spacetime intervals}

One of the most important tensor quantities in GR is the metric tensor $\mathbf{g}$. The metric $\mathbf{g}$ on a manifold $\mathcal{M}$ is a symmetric, nondegenerate tensor field of type $(0,2)$. This means that it consists of a linear map from $V_p \times V_p$ into real numbers, and it can be understood as an inner product on the tangent space at each point. In a coordinate basis, we may expand the metric in terms of its components $g_{\mu \nu}$ as \cite{Wald:1984rg}
\begin{equation}
    \mathbf{g} = \sum_{\mu, \nu} g_{\mu \nu} \, \dd x^{\mu} \otimes \dd x^{\nu} \, . \label{eq: definition of the metric tensor}
\end{equation}

The metric in GR is such an important tensor because it contains all the information we need to describe the curvature of the manifold. As Carroll mentions in Ref. \cite{carroll2019spacetime}, it is possible to compose a list of examples of its various uses, not all completely independent. The metric in GR
\begin{enumerate}
    \item supplies a notion of past and future;
    \item allows the computation of path length and proper time;
    \item determines the shortest distance between two points, and therefore the motion of test particles;
    \item replaces the Newtonian gravitational field;
    \item provides a notion of locally inertial frames and therefore a sense of no rotation;
    \item determines causality by defining the speed of light as faster than which no signal can travel;
    \item replaces the traditional Euclidean three-dimensional dot product of Newtonian mechanics.
\end{enumerate}

As defined above, the metric is a symmetric tensor. By symmetric, we mean that for all $v_1, v_2 \in V_p$, we have $\mathbf{g}(v_1, v_2) = \mathbf{g}(v_2, v_1)$. In terms of its coordinates, we can write this symmetry property as
\begin{equation}
    g_{\mu \nu} = g_{\nu \mu} \implies g_{(\mu \nu)} \equiv \frac{1}{2} \left(g_{\mu \nu} + g_{\nu \mu} \right)\, . \label{eq: symmetric metric}
\end{equation}
The notation $g_{(\mu \nu)}$, where we put the indices between $()$, is a convenient way of indicating that a tensor is symmetric, and thus follows the property defined on the right-hand side of Eq. \eqref{eq: symmetric metric}.

We can define the inverse metric $g^{\mu \nu}$ as
\begin{equation}
    g^{\mu \nu} g_{\nu \sigma} = \delta^\mu_{\phantom{\mu}{\sigma}}\, ,
\end{equation}
where the symmetry of $g_{\mu \nu}$ implies that $g^{\mu \nu}$ is also symmetric. The metric is the tool we use to lower and raise indices on tensors. For example:
\begin{gather}
    g_{\mu \nu} A^\nu = A_\mu \, , \\
    g^{\mu \nu} A_\nu = A^\mu \, .
\end{gather}
What the lowering and raising of indices mean is that the metric is the object responsible for relating the components of vectors in $T_p \, \mathcal{M}$ and the components of one-forms in $T_p^* \, \mathcal{M}$. In the example above, $A^\mu \in T_p \, \mathcal{M}$, and $A_\mu \in T_p^* \, \mathcal{M}$. 

Oftentimes, the notation $ds^2$ replaces the $\mathbf{g}$ in Eq. \eqref{eq: definition of the metric tensor} to represent the metric tensor. In this case, we can write it as
\begin{equation}
    ds^2 = g_{\mu \nu} \, dx^\mu \, dx^\nu \, , \label{eq: definition of line element}
\end{equation}
where we already employ the Einstein summation convention over indices, and omitted the tensor product $\otimes$ in the basis elements $dx^\mu \otimes dx^\nu$. The term $ds^2$ in Eq. \eqref{eq: definition of line element} is what we call the line element, and it is the object that measures the length of a path in a manifold. The original notion of a metric is that it is supposed to tell the infinitesimal squared distance associated with an infinitesimal displacement, and the notation in \eqref{eq: definition of line element} conveys such a notion \cite{Wald:1984rg}.

Given a metric $\mathbf{g}$, we can always find an orthonormal basis of the tangent space at each point $p$, that is, a basis such that $\mathbf{g}(v_\mu, v_\nu) = 0$ if $\mu \neq \mu$ and $\mathbf{g}(v_\mu, v_\nu) = \pm 1$. There are many other orthonormal bases at $p$, but the number of basis vectors with $\mathbf{g}(v_\mu, v_\nu) = +1$ and the number of basis vectors with $\mathbf{g}(v_\mu, v_\nu) = -1$ are independent of the choice of the orthonormal basis. The number of $+$ and $-$ signs occurring is called the \emph{signature} of the metric. The metric of spacetime has signature $(-,+,+,+)$ (this is the signature we shall use throughout this work) and is called a Lorentzian metric \cite{Wald:1984rg}. 

\section{Covariant derivative and connection}

The idea of differentiation is central in physics and mathematics. By definition, the derivative of a vector field involves the difference between two vectors at two different points, in the limit where these two points come as close as possible. However, vectors defined at different points belong to different tangent spaces and therefore cannot be directly compared \cite{Schutz:1985jx}. This is reflected by the fact that the partial derivative operator cannot be classified as a tensor. The easiest way to prove this is to try to transform the partial derivative according to the transformation law \eqref{eq: tensor transformation law} and verify that it is not an invariant operator.

What we wish for is a \emph{covariant} derivative, that is, a derivative operator that reduces to the standard partial derivative in a flat spacetime, but transforms as a tensor on an arbitrary manifold. In other words, the covariant derivative must be coordinate independent \cite{carroll2019spacetime}. We define the covariant derivative operator $\nabla$, and postulate that it must be a map from $(k,l)$ tensor fields to $(k, l+1)$ tensor fields, which has these two properties:
\begin{itemize}
    \item linearity: $\nabla(T+S) = \nabla T + \nabla S$ ;
    \item obeys Leibniz rule: $\nabla(T \otimes S) = (\nabla T) \otimes S + T \otimes (\nabla S)$.
\end{itemize}

The fact that $\nabla$ obeys the Leibniz rule implies that it can be written as a partial derivative plus an extra term that accounts for a linear transformation. This extra term can be interpreted as a correction to the differentiation that makes the result covariant. Such correction terms are known as the \emph{connection coefficients}, and are denoted by $\Gamma^\rho_{\mu \sigma}$. The covariant derivative for each direction $\mu$, $\nabla_\mu$, of a vector $V^\nu$, can be given as \cite{carroll2019spacetime}
\begin{equation}
    \nabla_\mu V^\nu = \partial_\mu V^\nu + \Gamma^\nu_{\mu \lambda} V^\lambda \, . \label{eq: covariant derivative of a vector}
\end{equation}
An important aspect to highlight about the connection coefficients is that, even though they look like a tensor, they are not one. This can be verified by trying to write the transformation law for $\Gamma_{\mu \lambda}^{\nu}$. In the end, one checks that it is not the transformation law defined in \eqref{eq: tensor transformation law}, which is general for any tensor. This is not a problem, because the connection coefficients are simply the extra terms that make the covariant derivative of a vector in \eqref{eq: covariant derivative of a vector} a tensor \cite{carroll2019spacetime}.

It is important to define the covariant derivative of one-forms as well. It follows the same line of reasoning that was taken to formulate a general idea for a vector, and so we could try to write it as
\begin{equation}
    \nabla_\mu \, \omega_\nu = \partial_\mu \omega_\nu + \tilde \Gamma^\lambda_{\mu \nu} \omega_\lambda \,, \label{eq: trying to define a covariant derivative for one forms}
\end{equation}
where $\tilde \Gamma^\lambda_{\mu \nu}$ is a new set of matrices for each $\mu$. The transformation properties of $\tilde \Gamma$ must be the same as $\Gamma$, otherwise $\nabla_\mu \, \omega_\nu$ wouldn't transform as a tensor \cite{carroll2019spacetime}.

To guarantee that this happens, we must introduce two new properties that the covariant derivative operator must have:
\begin{itemize}
    \item commutes with contractions: $\nabla_\mu (T^\lambda_{\phantom{\lambda}{\lambda \rho}}) = (\nabla T)_{\mu \phantom{\lambda}{\lambda \rho}} ^{\phantom{\mu}{\lambda}}$ ;
    \item reduces to the partial derivatives on scalars: $\nabla_\mu \,\phi = \partial_\mu \, \phi$.
\end{itemize}
In particular, the condition that the covariant derivative reduces to the partial derivative when operating over a scalar field leads to an important result concerning the connection coefficients. Taking the covariant derivative of a scalar, say, $\omega_\lambda V^\lambda$, yields
\begin{equation}
    \tilde \Gamma^{\sigma}_{\mu \lambda} = - \Gamma^{\sigma}_{\mu \lambda} \, .
\end{equation}
The consequence of this result is that we can write Eq. \eqref{eq: trying to define a covariant derivative for one forms} in terms of the same connection $\Gamma$ as in Eq. \eqref{eq: covariant derivative of a vector}, and so the covariant derivative of a one-form becomes
\begin{equation}
    \nabla_\mu \, \omega_\nu = \partial_\mu \, \omega_\nu - \Gamma^\lambda_{\mu \nu} \, \omega_\lambda \, .
\end{equation}

We can now generalize the covariant derivative for a tensor of $(k,l)$ rank as
\begin{align}
    \nabla_\sigma T^{\mu_1 \mu_2 \dots \mu_k}_{\phantom{\mu_1 \mu_2 \dots \mu_k \, }{\nu_1 \nu_2 \dots \nu_l}} &= \partial_\sigma \, T^{\mu_1 \mu_2 \dots \mu_k}_{\phantom{\mu_1 \mu_2 \dots \mu_k \, }{\nu_1 \nu_2 \dots \nu_l}}  \\[8pt]
    &+ \Gamma^{\mu_1}_{\sigma \lambda} \, T^{\lambda \mu_2 \dots \mu_k}_{\phantom{\mu_1 \mu_2 \dots \mu_k \, }{\nu_1 \nu_2 \dots \nu_l}} + \Gamma^{\mu_2}_{\sigma \lambda} \, T^{\mu_1 \lambda \dots \mu_k}_{\phantom{\mu_1 \mu_2 \dots \mu_k \, }{\nu_1 \nu_2 \dots \nu_l}} + \dots \nonumber \\[8pt]
    & - \Gamma^{\lambda}_{\sigma \nu_1} \, T^{\mu_1 \mu_2 \dots \mu_k}_{\phantom{\mu_1 \mu_2 \dots \mu_k \, }{\lambda \, \nu_2 \dots \nu_l}} - \Gamma^{\lambda}_{\sigma \nu_2} \, T^{\mu_1 \mu_2 \dots \mu_k}_{\phantom{\mu_1 \mu_2 \dots \mu_k \, }{\nu_1 \lambda \dots \nu_l}} - \dots \, \nonumber .  
\end{align}

It is possible to show that the difference between two connections is a tensor. There is a specific tensor, called the \emph{torsion tensor} $T^\lambda_{\phantom{\lambda}{\mu \nu}}$, which is the antisymmetric part of the connection, and can be written as
\begin{equation}
    T^\lambda_{\phantom{\lambda}{\mu \nu}} = \Gamma^{\lambda}_{\mu \nu} - \Gamma^{\lambda}_{\nu \mu} = 2\Gamma^{\lambda}_{[\mu \nu]}\, ,
\end{equation}
where $\Gamma^{\lambda}_{[\mu \nu]}$ is the standard notation to define an antisymmetric tensor in the lower indices. From the definition of the covariant derivative given above, it is clear that it strongly depends on the connection, and one could define a large number of different connections on a manifold. However, in the framework of GR, the covariant derivative must follow the important condition of the connection being torsion-free \cite{carroll2019spacetime}:
\begin{equation}
    \Gamma^\lambda _{\mu \nu} = \Gamma^\lambda_{\nu \mu}\, .
\end{equation}

Another important aspect of GR, that we can explore to define a unique connection on a manifold with a metric $g_{\mu \nu}$, is that there must be a condition called \emph{metric compatibility}, that can be written mathematically as
\begin{equation}
    \nabla_\rho \, g_{\mu \nu} = 0 \, . \label{eq: covariant derivative of the metric}
\end{equation}
A connection is metric compatible if the covariant derivative of the metric with respect to that connection is zero everywhere. 

A nice physical and mathematical argument for the validity of Eq. \eqref{eq: covariant derivative of the metric} is given in \cite{Schutz:1985jx}. Let us recall that in a Riemannian manifold, the local flatness theorem is true, and so we can construct a coordinate system at any point that is as close to being flat as possible in the limit where two vectors come as close as possible. In a small region, the manifold looks flat, and so it is natural to say that the derivative of a vector whose components are constant in such a coordinate system is zero at that point. In particular, we say that the derivatives of the basis vectors of a locally inertial coordinate system are zero at $p$. More physically, we can say that the local inertial frame is a frame in which everything is locally like in Special Relativity (SR), and in SR, the derivatives of these basis vectors are zero, namely, the covariant derivative reduces to the partial derivative. This can be expressed as
\begin{equation}
    \nabla_\alpha V^\beta = \partial_\alpha V^\beta \, ,
\end{equation}
at $p$ in that frame. This must be true for any other tensor, including the metric tensor, and so we can write $\nabla_\rho \, g_{\mu \nu} = \partial_\rho \, g_{\mu \nu} = 0$ at $p$ in that frame. But if the Eq. \eqref{eq: covariant derivative of the metric} is true in one frame (the locally inertial one), and is a valid tensor equation, then it must be true in any basis \cite{Schutz:1985jx}.

With the condition that the connection must be torsion-free, we can state that there is a unique connection on a given manifold that is compatible with some given metric on that manifold. We can demonstrate both existence and uniqueness by deriving a unique expression for the connection coefficients in terms of the metric and its partial derivatives. Such an expression reads
\begin{equation}
    \Gamma^{\sigma}_{\mu \nu} = \frac{1}{2} \, g^{\sigma \rho} \left(\partial_\mu \, g_{\nu \rho} + \partial_\nu \,g_{\rho \mu} - \partial_{\rho} \, g_{\mu \nu}  \right) \, . \label{eq: Christoffel symbols definition}
\end{equation}

The connection defined in \eqref{eq: Christoffel symbols definition} is derived from the metric, and it is the one on which GR is based. It is known by the special name \emph{Levi--Civita connection}, and its coefficients are the Christoffel symbols \cite{carroll2019spacetime}. It is important to emphasize that Eq. \eqref{eq: Christoffel symbols definition} is only valid for the unique connection that is torsion-free and metric compatible.

\section{Curvature}

The first important step in formally defining the idea of curvature is to distinguish between intrinsic and extrinsic curvature. The \emph{extrinsic} curvature of an object is the curvature in relation to the space that the object is a part of. A classic example of this is a cylinder, which we intuitively think of as being a curved object due to its round exterior. This curve represents an extrinsic curvature because it is curved in relation to the three-dimensional space around it. On the other hand, the cylinder can be made by rolling a flat piece of paper without tearing or crumpling it, so we say that it has an \emph{intrinsic} flat geometry. A consequence of the intrinsic flat geometry is that the distance between two points in the surface of the cylinder is the same as it was in the original flat paper, and parallel lines remain parallel when continued \cite{Schutz:1985jx}.

Rigorously defining these concepts, an intrinsic geometry of an $n$-dimensional manifold considers only the relationship between points in paths that remain in the manifold, while extrinsic curvature relies on the notion of a higher-dimensional space. When talking about curvature in GR, we talk about the intrinsic curvature of the spacetime manifold \cite{Schutz:1985jx}.

The idea of covariant derivative that we constructed in the previous section is important because it is the tool we use to measure the rate of change of tensors. The covariant derivative quantifies the instantaneous rate of change of a tensor field in comparison to what the tensor would be if it were parallel transported, where parallel transport is the concept of moving a vector along a path, keeping it constant all the while. The crucial difference between flat and curved spaces is that in a curved space, the result of the parallel transport of a vector along a path will depend on the path taken between two points \cite{carroll2019spacetime}. 

It is precise to say then that the parallel transport of a vector around a closed loop in a curved space leads to a transformation of such a vector. And it is reasonable to say that such a transformation depends on the total curvature enclosed by the loop. Considering these ideas, one can think that it would be useful to have a local description of the curvature at each point to quantify these transformations. This local description of curvature is provided by the Riemann curvature tensor \cite{carroll2019spacetime}. 

\begin{figure}
    \centering
    \includegraphics[width=0.3\linewidth]{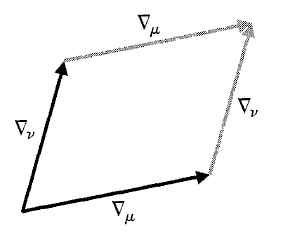}
    \caption{Visual representation of the commutator of two covariant derivatives. Figure taken from \cite{carroll2019spacetime}.}
    \label{fig:riemann commutator}
\end{figure}

The formula for the Riemann tensor is obtained through the commutator of two covariant derivatives. This is due to the relation that exists between this and the parallel transport of a vector around a loop. The covariant derivative of a tensor in a certain direction measures how much the tensor changes relative to what it would be if it had been parallel transported, since the covariant derivative of a tensor in a direction along which it is parallel transported is zero. The commutator of two covariant derivatives, then, measures the difference between parallel transporting the tensor first one way, then another, versus the opposite rendering \cite{carroll2019spacetime}. A good representation of this idea can be seen in Fig. \ref{fig:riemann commutator}.

The computation of the commutator is straightforward. Considering a vector $V^{\rho}$, we make
\begin{align}
    [\nabla_\mu, \nabla_\nu] \, V^\rho &= \nabla_\mu \nabla_\nu \, V^{\rho} - \nabla_\nu \nabla_\mu V^\rho \nonumber \\[4pt]
    &= \partial_\mu(\nabla_\nu \, V^\rho) - \Gamma^\lambda_{\mu \nu} \nabla_\lambda \, V^\rho + \Gamma^\rho_{\mu \sigma} \nabla_\nu \, V^\sigma - (\mu \longleftrightarrow \nu) \nonumber \\[4pt]
    & = (\partial_\mu \Gamma^\rho_{\nu \sigma} - \partial_\nu \Gamma^\rho_{\mu \sigma} + \Gamma^{\rho}_{\mu \lambda} \, \Gamma^{\lambda}_{\nu \sigma} - \Gamma^\rho_{\nu \lambda} \, \Gamma^{\lambda}_{\mu \sigma}) \, V^\sigma - 2 \Gamma^{\lambda}_{[\mu \nu]} \, \nabla_\lambda \, V^\rho \, . \label{eq: covariant derivative commutator}
\end{align}
The Riemann curvature tensor is identified as the term inside the parentheses in Eq. \eqref{eq: covariant derivative commutator}
\begin{equation}
    R ^{\rho}_{\phantom{\rho}{\sigma \mu \nu}} = \partial_\mu \Gamma^\rho_{\nu \sigma} - \partial_\nu \Gamma^\rho_{\mu \sigma} + \Gamma^{\rho}_{\mu \lambda} \, \Gamma^{\lambda}_{\nu \sigma} - \Gamma^\rho_{\nu \lambda} \, \Gamma^{\lambda}_{\mu \sigma} \, .
\end{equation}
The terms $R ^{\rho}_{\phantom{\rho}{\sigma \mu \nu}}$ are the components of a $(1,3)$ tensor, called the Riemann curvature tensor $\mathbf{R}$. It is interesting to notice that this construction of the curvature tensor is done entirely from the connection, and it is true for any connection, whether or not it is metric-compatible or torsion-free. So it is possible to say that the curvature tensor characterizes the connection \cite{carroll2019spacetime}.

In the context of GR, we established that the connection is derived from the metric as it is read in Eq. \eqref{eq: Christoffel symbols definition}. Because of that, we can say that the associated curvature may be thought of as that of the metric itself. This identification allows us to make sense of the informal notion that spaces which look like Euclidean or Minkowskian are flat. So we can safely say that for a coordinate system in which the metric components are constant, the Riemann tensor vanishes. The other way around is also true: If the Riemann tensor vanishes, we can always construct a coordinate system in which the metric components are constant \cite{carroll2019spacetime}.

Finally, we can establish the most precise and formal definition of a flat manifold, which has a vanishing Riemann tensor:
\begin{equation}
    R^{\rho}_{\phantom{\rho}{\sigma \mu \nu}} = 0 \iff \mathrm{flat \, manifold} .
\end{equation}

The Riemann tensor has some important properties that are most valuable in GR. Some of these properties are related to symmetries of the curvature tensor that significantly simplify many calculations for curved spacetimes. The simplest way to derive these symmetries is by lowering the upper index in the Riemann tensor 
\begin{equation}
    R_{\rho \sigma \mu \nu} = g_{\rho \alpha} R^{\alpha}_{\phantom{\alpha}{\sigma \mu \nu}} \, . \label{eq: Riemann tensor lower indices}
\end{equation}
The first three symmetry properties that we can find in the Riemann tensor \eqref{eq: Riemann tensor lower indices} are: It is antisymmetric in its first two indices,
\begin{equation}
    R_{\rho \sigma \mu \nu} = - R_{\sigma \rho \mu \nu}\, ,
\end{equation}
it is antisymmetric in the last two indices,
\begin{equation}
    R_{\rho \sigma \mu \nu} = - R_{\rho \sigma \nu \mu} \, ,
\end{equation}
and it is invariant under interchange of the first pair of indices with the second,
\begin{equation}
    R_{\rho \sigma \mu \nu} = R_{\mu \nu \rho \sigma} \, .
\end{equation}
Another relevant property is the fact that the sum of cyclic permutations of the last three indices vanishes:
\begin{equation}
    R_{\rho \sigma \mu \nu} + R_{\rho \mu \nu \sigma} + R_{\rho \nu \sigma \mu} = 0 \, .
\end{equation}
The most relevant aspect about these symmetries is that they significantly reduce the number of independent quantities in the curvature tensor. It is possible to show that in a four-dimensional manifold, which is the case for spacetime in GR, by accounting for all possible symmetries of the Riemann tensor, we end up with a total of 20 independent components \cite{carroll2019spacetime}.

In addition to the algebraic symmetries, the Riemann tensor obeys a differential identity that constrains its relative values at different points. Such identity is obtained by taking the covariant derivative of the Riemann tensor and summing the cyclic permutations of the first three indices of such term. This operation results in a vanishing relation, which can be written as
\begin{equation}
    \nabla_\lambda \, R_{\rho \sigma \mu \nu} + \nabla_\rho \, R_{\sigma \lambda \mu \nu} + \nabla_\sigma \, R_{\lambda \rho \mu \nu} = 0 \, .
\end{equation}
The antisymmetry $R_{\rho \sigma \mu \nu} = - R_{\sigma \rho \mu \nu}$ allows us to write this result as
\begin{equation}
    \nabla_{[\lambda} R_{\rho \sigma] \mu \nu} = 0\, , \label{eq: Bianchi identity in the riemann tensor}
\end{equation}
which is known as the \emph{Bianchi identity} \cite{carroll2019spacetime}. Now we start defining some important tensors for the context of GR, which are derived from the Riemann tensor. The first one is the \emph{Ricci tensor}, which is the contraction of $R^\lambda_{\phantom{\lambda}{\rho\mu\nu}}$ on the first and third index, being read as
\begin{equation}
    R_{\mu \nu} = R^{\lambda}_{\phantom{\lambda}{\mu \lambda\nu}} \, . \label{eq: Ricci tensor definition}
\end{equation}
Other contractions could be possible in principle, but due to the curvature tensor being antisymmetric on the first two indices and on the last two, all of these other contractions either vanish identically or reduce to $\pm R_{\mu \nu}$ as defined in \eqref{eq: Ricci tensor definition}. Therefore, the Ricci tensor is essentially the only contraction of the Riemann tensor \cite{Schutz:1985jx}. Also, due to the symmetries of the Riemann tensor, the Ricci tensor associated with the Christoffel connection is automatically symmetric:
\begin{equation}
    R_{\mu \nu} = R_{\nu \mu} \, .
\end{equation}
The trace of the Ricci tensor is the \emph{Ricci scalar} $R$. It is also known as the curvature scalar, and it reads as
\begin{equation}
    R = R^\mu_{\phantom{\mu}{\mu}} = g^{\mu \nu} R_{\mu \nu} \, .
\end{equation}
An especially useful form of the Bianchi identity comes from contracting twice on \eqref{eq: Bianchi identity in the riemann tensor}:
\begin{align}
    0 &= g^{\nu \sigma} \, g^{\mu \lambda} \left( \nabla_\lambda \, R_{\rho \sigma \mu \nu} + \nabla_\rho \, R_{\sigma \lambda \mu \nu} + \nabla_\sigma \, R_{\lambda \rho \mu \nu}\right) \\[4pt]
    &= \nabla^\mu R_{\rho \mu} - \nabla_\rho \, R + \nabla^\nu R_{\rho \nu} \, , \nonumber
\end{align}
or
\begin{equation}
    \nabla^\mu R_{\rho \mu} = \frac{1}{2} \nabla_\rho \, R \, .
\end{equation}
We define the \emph{Einstein tensor} as
\begin{equation}
    G_{\mu \nu} = R_{\mu \nu} - \frac{1}{2} R \, g_{\mu \nu} \, ,
\end{equation}
and the twice-contracted Bianchi identity is equivalent to
\begin{equation}
    \nabla^\mu G_{\mu \nu} = 0 \, . \label{eq: twice contracted bianchi identity}
\end{equation}

\section{Einstein's field equations}

After concluding the mathematical basis of Einstein's theory of GR, our objective now is to think about the physics of gravity in this geometrical fashion. To do that, we must understand how the curvature of spacetime acts on matter to manifest itself as gravity, and how energy and momentum influence the spacetime curvature. 

One of the main ideas of Einstein's GR is the Einstein Equivalence Principle (EEP), which can be stated as: "In small enough regions of spacetime, the laws of physics reduce to those of special relativity; it is impossible to detect the existence of a gravitational field by means of local experiments". The EEP arises from the understanding that gravity is universal, that is, it affects all particles in the same way. Such a universal idea is what led Einstein to propose that gravity is a manifestation of spacetime curvature \cite{carroll2019spacetime}.

Einstein's field equations are the equations that dictate how the metric of spacetime responds to energy and momentum. There are usually two different approaches one can adopt to derive them. The first one is a geometrical argument, which is the one Einstein himself followed when he first obtained his field equations, and it goes by relating the energy-momentum tensor to some other tensor that has second-order derivatives of the metric. The second route is to derive Einstein's equations from the principle of least action, which is the proper and most fundamental way of finding field equations for classical field theories (as it is the case for GR). In this work, we shall take the second route. Still, it is important to emphasize that both are physically correct and consistent with the ideas of relating gravity and the geometry of the spacetime.

In the field theory of GR, the dynamical variable is the metric $g_{\mu \nu}$. The classical solutions correspond to stationary points of the action $S$, generally expressed as an integral over space of a Lagrangian density $\mathcal{L}$. So the first thing to do is determine an action for GR. 

If we treat the metric as the dynamical variable, what scalars can we form from it to serve as a Lagrangian? Any nontrivial scalar must involve at least second derivatives of the metric, so the natural choice here is the Ricci scalar, since it is the simplest independent scalar we could construct from the Riemann tensor (which in turn is composed of second derivatives of the metric). So the simplest possible choice for a Lagrangian is read as
\begin{equation}
    S_H = \int \sqrt{-g} \, R \; \dd^4 x \, , \label{eq: Einstein Hilbert action}
\end{equation}
which is known as the \emph{Einstein--Hilbert action}, where we denote $g$ as the determinant of the metric $g_{\mu \nu}$. The minus sign under the square root arises due to the Lorentzian nature of the spacetime. 

The equation of motion comes from varying the action with respect to the inverse of the metric (this can be done through the metric itself, but it gets simpler this way). This is done by applying an infinitesimal change to the metric field, which reads as
\begin{equation}
    g^{\mu\nu} \mapsto g^{\mu \nu} + \delta g^{\mu \nu}\, .
\end{equation}

The variation of the Einstein--Hilbert action with respect to the inverse of the metric yields an expression that can be read as
\begin{equation}
    \delta S_H = \int \dd^4 x \sqrt{-g} \left[R_{\mu \nu} - \frac{1}{2} R \, g_{\mu \nu}\right] \, \delta g^{\mu \nu}\, .
\end{equation}
Requiring that the action be extremised, so $\delta S = 0$, we recover Einstein's equation in vacuum \cite{carroll2019spacetime}:
\begin{equation}
    \frac{1}{\sqrt{-g}} \frac{\delta S_H}{\delta g^{\mu \nu}} = R_{\mu \nu} - \frac{1}{2} R \, g_{\mu \nu} = 0 \, . \label{eq: Einstein equations in vacuum}
\end{equation}
In Eq. \eqref{eq: Einstein equations in vacuum}, we can identify the Einstein tensor $G_{\mu \nu}$ as being identically zero. These are the field equations in vacuum because we only considered the gravitational part of the action, with no additional terms for matter fields. To obtain the complete Einstein's equations in the presence of matter, we must improve the action by including an action for matter in the form:
\begin{equation}
    S = \frac{1}{16 \pi G_{\rm N}} S_H + S_M \, ,
\end{equation}
where $S_M$ is the action for matter. The coefficient in the gravitational action term is the normalization factor that we use to make GR compatible with Newtonian gravity in the weak-field limit. $G_{\rm N}$ is precisely Newton's gravitational constant.

Following the same procedure as for the vacuum equations, we are led to
\begin{equation}
    \frac{1}{\sqrt{-g}} \frac{\delta S}{\delta g^{\mu \nu}} = \frac{1}{16 \pi G_{\rm N}} \left(R_{\mu \nu} - \frac{1}{2} R \, g_{\mu \nu}\right) + \frac{1}{\sqrt{-g}} \frac{\delta S_M}{\delta g^{\mu \nu}} = 0 \, .
\end{equation}
The energy-momentum tensor in curved spacetime is defined as
\begin{equation}
    T_{\mu \nu} = -2 \frac{1}{\sqrt{-g}} \frac{\delta S_M}{\delta g^{\mu \nu}} \, ,
\end{equation}
and so the complete Einstein's equations read
\begin{equation}
    R_{\mu \nu} - \frac{1}{2} R \, g_{\mu \nu} = 8 \pi G_{\rm N} T_{\mu \nu} \, ,\label{eq: Einstein's field equations with matter}
\end{equation}
or equivalently,
\begin{equation}
    G_{\mu \nu} = 8 \pi G_{\rm N} T_{\mu \nu} \, . \label{eq: Einstein field equations with einstein tensor}
\end{equation}

Einstein's field equations, as seen in Eq. \eqref{eq: Einstein's field equations with matter}, offer a really intuitive view of how matter and geometry are related in GR. On the left-hand side, we see the definition of the Einstein tensor, a purely geometrical term derived from the Riemann curvature tensor, while the right-hand side contains information about the matter source. The equivalence between them can be interpreted as Wheeler once quoted: "Matter tells spacetime how to curve, and curved spacetime tells matter how to move" \footnote{Wheeler wrote in Geometrodynamics (1962) \cite{Wheeler:1962geo}: "The concept of geometrodynamics goes back to Clifford." Wheeler described Clifford as the first to suggest that matter might be nothing more than curvature in space, that the motion of matter could be explained by changes in geometry. \cite{Clifford:1870}}.

These equations are a set of second-order differential equations for the metric tensor field $g_{\mu \nu}$. There are ten independent equations for the ten unknown components of the metric. However, recalling the existence of the Bianchi identity $\nabla^\mu G_{\mu \nu} = 0$ \eqref{eq: twice contracted bianchi identity}, these unknown quantities are reduced to six, since the Bianchi identity represents four constraints on the functions $R_{\mu \nu}$ \cite{carroll2019spacetime}. In addition to this, the Bianchi identity \eqref{eq: twice contracted bianchi identity} also implies the conservation of energy-momentum in GR. It is straightforward to see this through Eq. \eqref{eq: Einstein field equations with einstein tensor}, where we can immediately write
\begin{equation}
    \nabla^\mu T_{\mu \nu} = 0 \, .
\end{equation}

Another important aspect of Einstein's equations is that they are nonlinear. So, at least in principle, it is not possible to directly superpose two known solutions to find a third one, which adds considerable difficulty to the task of finding solutions \cite{carroll2019spacetime}. This is partially true, since recently there was the development of the gravitational decoupling framework (which we detail in Chapter \ref{chap: GD}), which is a method that allows one to find new solutions to Einstein's equations from previously known ones, by means of geometrical deformations. 

This nonlinearity is because in GR, gravity couples to itself. This can be thought of as a consequence of the equivalence principle: If gravitation did not couple to itself, a gravitational atom (two particles bound by their mutual gravitational attraction) would have a different inertial mass than gravitational mass (due to the negative binding energy). The nonlinearity of Einstein's equations is a reflection of the backreaction of gravity on itself \cite{carroll2019spacetime}.

\chapter{Classical black holes}
\label{chap:BH}

Theoretical predictions of what we now understand as black holes were made many years before Einstein proposed his theory of gravitation. In the 18\textsuperscript{th} century, scientists like John Michell and Pierre--Simon Laplace published works where they calculated the necessary escape velocity of astronomical objects. One of the conclusions of their work was that if the gravitational pull was strong enough, the escape velocity would be greater than the speed of light, and so such an object could not radiate. Those objects were called dark stars \cite{Laplace1835, Michell1784}.

Black holes present the same property as the so-called dark stars of being objects whose escape velocity is larger than the speed of light. They were first predicted within the scope of GR when Karl Schwarzschild obtained the first solution to Einstein's field equations in 1916, for a spherically symmetric and static source \cite{Schwarzschild:1916uq}. When Schwarzschild proposed it, many considered it a purely theoretical solution of Einstein's equation that reflected no real physical object, mainly because it predicted the existence of singularities and an event horizon. Nowadays, black hole physics continues to be a field of intense theoretical research, not exclusively related to gravity, but it is also supported by observational and experimental evidence. The existence of black holes is supported by astronomical observations \cite{Reines:2016qun, Ghez:2008ms}, especially by the recent detection of gravitational waves from black hole binaries \cite{LIGOGW150914}.

The main objective of this chapter is to provide a formal definition of black holes, their general properties, and to detail the main aspects of the GR solutions. We start by defining the asymptotically flat black hole solutions within GR and then proceed to detail them. We shall give special attention to the Schwarzschild and Reissner--Nordström solutions, since these will be the main solutions we carry throughout this work. After reviewing their main characteristics, we delve into the no-hair conjecture, another central topic in this work's discussion over the next chapters. In this chapter, we employ units with $c=1$.

\section{Schwarzschild solution}

The Schwarzschild solution to Einstein's equations describes an exterior spherically symmetric and static gravitational field. Since this is primarily an exterior solution, it can be obtained by solving the Einstein equations in vacuum, namely $R_{\mu \nu} = 0$. We shall not present here the full derivation of Schwarzschild's solution, but we will discuss some important properties regarding the geometry of such a spacetime. We start by discussing what we mean by the static and spherical symmetry properties.

A spacetime is said to be stationary if there exists a one-parameter group of isometries whose orbits are timelike curves. This group of isometries expresses the time-translation symmetry of spacetime. In other words, a stationary spacetime possesses a timelike Killing vector field, $\xi^a$. A spacetime is said to be static if it is stationary and if, in addition, there is a spacelike hypersurface $\Sigma$ which is orthogonal to the orbits of the isometry \cite{Wald:1984rg}. The hypersurface orthogonality condition allows us to choose coordinates in which the metric has no mixed temporal-spatial components. Since the spacetime is stationary, its metric components are independent of the time parameter \(t\) when expressed in coordinates adapted to the Killing vector field. To better illustrate these properties, we introduce convenient coordinates for a static spacetime. Let $\{x^\mu\}$ be a set of coordinates on $\Sigma$; the metric components of a static spacetime shall be written generally as 
\begin{equation}
    ds^2 = -V^2 (x^1,x^2,x^3)dt^2 + \sum_{\mu,\nu=1}^3 h_{\mu \nu} (x^2,x^2,x^3) dx^\mu dx^\nu\, ,
\end{equation}
where $V^2 = \xi_a \xi^a$, and the absence of $dt\, dx^\mu$ cross terms expresses the orthogonality of $\xi^a$ with $\Sigma$. From the explicit form of a static metric, we can see that the diffeomorphism defined by $t \mapsto -t$ is an isometry. Thus, in addition to time-translation symmetry possessed by all stationary spacetimes, the static spacetimes also possess a time-reflection symmetry \cite{Wald:1984rg}.

A spacetime is said to be spherically symmetric if its isometry group contains a subgroup isomorphic to the group SO(3), and the orbits of this subgroup are two-dimensional spheres. The SO(3) isometries may be physically interpreted as rotations, and thus a spherically symmetric spacetime is one whose metric remains invariant under rotations \cite{Wald:1984rg}. The spacetime metric induces a metric on each orbit of the two-sphere, which, due to the rotational symmetry, must be a multiple of the metric of a unit two-sphere, and thus can be completely characterized by the total area $A$ of the two-sphere. In spherically symmetric spacetimes, it is convenient to introduce the function $r$, defined by \cite{Wald:1984rg}
\begin{equation}
    r = \sqrt{A/4\pi}\, . \label{eq: definition of r}
\end{equation}
This definition \eqref{eq: definition of r} is coordinate-independent in the sense that $r$ is determined geometrically by the area of the symmetry two-spheres, even if $r$ is not the proper radial distance. Hence the coordinate $r$ in the Schwarzschild metric is called the areal radius. In flat, three-dimensional Euclidean space, $r$ would also be the value of the radius of the sphere, i.e, the distance from the surface of the sphere to the center. However, in a curved space, a sphere need not have a center, and even if it does, $r$ does not need to bear any relation to the distance to the center \cite{Wald:1984rg}. In spherical coordinates $(\theta,\phi)$, the metric on each orbit two-sphere takes the form
\begin{equation}
    ds^2 = r^2 (d\theta^2 + \sin^2 \theta \, d\phi^2) = r^2 \, d\Omega^2\, .
\end{equation}

If a spacetime is both static and spherically symmetric, and if the static Killing field $\xi^a$ is unique, then $\xi^a$ must be orthogonal to the orbit two-spheres. Namely, if $\xi^a$ is unique, it must be invariant under all the rotational isometries. However, this requires its projection onto any orbit sphere to vanish, since a nonvanishing vector field on a sphere cannot be invariant under all rotations. Thus, the orbit spheres lie wholly within the hypersurfaces $\Sigma_t$, which are the hypersurfaces orthogonal to $\xi^a$ \cite{Wald:1984rg}. This enables us to choose the set of spherical coordinates $(t,r,\theta,\phi)$ as a convenient set of coordinates to represent such a spacetime. In these coordinates, the metric of an arbitrary static, spherically symmetric spacetime takes the form \cite{Wald:1984rg}
\begin{equation}
    ds^2 = -f(r) dt^2 + h(r) dr^2 + r^2(d\theta^2 + \sin^2 \theta\, d\phi^2)\, . \label{eq: general metric for a static and spherically symmetric spacetime}
\end{equation}
At this point, the problem of solving Einstein's equations in vacuum has been reduced from a general problem of determining 10 unknown functions of four variables (the metric components $g_{\mu \nu}$) to determining the one-variable functions $f(r)$ and $h(r)$. The remaining tasks are to compute the Ricci tensor $R_{\mu \nu}$ of the metric and solve the equation $R_{\mu \nu} = 0$ for $f$ and $h$. At the end of such a process, one finds that $f$ and $h$ can be expressed as \cite{Wald:1984rg}
\begin{equation}
    f = 1 + C/r\, , \qquad f = h^{-1}\, ,
\end{equation}
where $C$ is an integration constant. Thus, the line element \eqref{eq: general metric for a static and spherically symmetric spacetime} can be written as
\begin{equation}
    ds^2 = -\left(1 + \frac{C}{r}\right) dt^2 + \left(1 + \frac{C}{r}\right)^{-1} dr^2 + r^2 d\Omega^2\, . \label{eq: general solution of Schwarzschild with C}
\end{equation}

The first important aspect to notice about the Schwarzschild solution is that it is asymptotically flat, i.e, as $r \to \infty$, the metric components approach those of Minkowski spacetime in spherical coordinates \cite{Wald:1984rg}. This allows us to interpret the Schwarzschild metric as the exterior gravitational field of an isolated body, so that we may interpret the constant $C$ by comparing the behavior of a test body in the weak field regime ($r\to \infty$) with the behavior of a test body in the Newtonian theory \cite{Wald:1984rg}. Far from the center of gravity, when the spacetime approaches the flat Minkowski spacetime
\begin{equation}
    ds^2_{\rm Minkowski} = - dt^2 + dr^2 + r^2 d\Omega^2 \, ,
\end{equation}
the gravitational field can be described using the weak field approximation, through which we can write the time component as $-g_{tt} = 1 + 2V$, where
\begin{equation}
    V = - \frac{G_{\rm N} M}{r}\, ,
\end{equation}
is the Newtonian gravitational potential. By comparing this result with the metric \eqref{eq: general solution of Schwarzschild with C}, one immediately concludes that $C$ must be related to the mass of the gravitating system by $M = -C/2G_{\rm N}$ \cite{Frolov:1998wf}. Thus, we interpret $-C/2G_{\rm N}$ as the total mass of the Schwarzschild field, and we may write the Schwarzschild metric in its final form, 
\begin{equation}
    ds^2 = - \left(1 - \frac{2 G_{\rm N} M}{r}\right) \, dt^2 + \left(1 - \frac{2 G_{\rm N} M}{r}\right)^{-1} \, dr^2 + r^2 \, d\Omega^2\, . \label{eq: Schwarzschild metric}
\end{equation}

This solution is characterized as the relativistic generalization of the Newtonian potential and will describe the gravitational field in the exterior of a spherically symmetric, non-rotating body. Despite that, the Schwarzschild solution predicts tiny departures from Newtonian theory, a famous example being the motion of planets in our solar system, especially Mercury's perihelion shift. Other phenomena predicted in a Schwarzschild spacetime, such as gravitational lensing, the gravitational redshift of light, and the Shapiro time-delay, have been accurately measured and confirmed to be precisely as predicted by GR and the Schwarzschild geometry \cite{Wald:1984rg}.

The vacuum Einstein equations can also be solved for a general spherically symmetric spacetime, without the assumption of staticity. It was first shown by Birkhoff in 1923 that the Schwarzschild solution is the only existing solution to this more general system of equations. Thus, all spherically symmetric spacetimes with $R_{\mu \nu}=0$ are static. This result is known as \textit{Birkhoff's theorem}, and it is closely analogous to the fact that the Coulomb solution is the only spherically symmetric solution of Maxwell's equations in vacuum. It can be interpreted as saying that in gravity, as in electromagnetism, there exists no monopole radiation \cite{Wald:1984rg}. It also means that the Schwarzschild solution describes not only black holes, but any spacetime outside a non-rotating spherically symmetric object, like a star \cite{carroll2019spacetime}. The Schwarzschild solution itself naturally emerges throughout the theorem's proof.

\subsection{Singularities}

One of the main aspects of Schwarzschild's metric is the presence of singularities in the radial and temporal functions. Specifically, by inspecting Eq. \eqref{eq: Schwarzschild metric}, we can see clearly the presence of singularities at $r = 0$ and $r = 2G_{\rm N} M$. When one analyzes the Schwarzschild metric in the context of spherical stars, these singularities become irrelevant to the study of the gravitational field, since at $r \leq 2G_{\rm N}M$ any static equilibrium configuration will be within the matter-filled interior. However, sufficiently massive bodies will undergo complete gravitational collapse, and the region $r \leq 2G_{\rm N}M$ of the vacuum Schwarzschild is extremely relevant to the description of the endpoint of this collapse \cite{Wald:1984rg}.

Whenever the metric components in a coordinate basis exhibit singular behavior, there are two possible causes: (i) The spacetime geometry is, in fact, singular; or (ii) the spacetime geometry is nonsingular, but the coordinates fail to properly cover a region of spacetime. The first type of singularity is usually referred to as a physical (or curvature) singularity, while the second type is often called a coordinate singularity. In general, it is not an easy task to determine in a given geometry which of these two possibilities holds \cite{Wald:1984rg}. We will not get into the most intricate details of the study of spacetime singularities in this work, but we will rather emphasize one simple criterion for determining whether a singularity is physical or coordinate-related. The simplest way of verifying if a given singular point is, in fact, a curvature singularity is by analyzing the Riemann curvature tensor, since this is the object that measures curvature. However, it is hard to say when a tensor becomes infinite, since its components are coordinate-independent. But from the curvature, we can construct various scalar quantities which are coordinate-independent, and because of that, they represent a meaningful way of checking the presence of a singularity. The simplest scalar is the Ricci scalar, given as $R = g^{\mu \nu} R_{\mu \nu}$, but we can also construct higher-order scalars such as $R^{\mu \nu}R_{\mu \nu}$ and $R^{\mu \nu \rho \sigma}R_{\mu \nu \rho \sigma}$, and so on. If any of these scalars goes to infinity as we approach some point, we regard that point as a curvature singularity \cite{carroll2019spacetime}. Therefore, we have a sufficient condition for a point to be considered a singularity. A classical way of showing that the Schwarzschild geometry has a curvature singularity indeed is by calculating the Kretschmann scalar \cite{Carminati:1991ddy}, which is the scalar invariant given by $\mathcal{K} = R^{\mu \nu \rho \sigma}R_{\mu \nu \rho \sigma}$. In the case of the Schwarzschild metric, we obtain
\begin{equation}
    \mathcal{K} = R^{\mu \nu \rho \sigma}R_{\mu \nu \rho \sigma} = \frac{48 G_{\rm N}^2 M ^2}{r^6} \, .
\end{equation}
From the above result, we see clearly that when $r \to 0$, we have $\mathcal{K} \to \infty$, which characterizes the point $r = 0$ as a curvature singularity.

For the other potentially singular point $r = 2G_{\rm N} M$, however, it can be verified that there are no curvature invariants that go to infinity at that point. This suggests that $r = 2G_{\rm N} M$ is actually a coordinate singularity, that is, a singularity from the metric \eqref{eq: Schwarzschild metric} that can be eliminated by the choice of a different coordinate system. A certain point can be shown to be a coordinate singularity by explicitly displaying an extension of the nonsingular region of the original metric, i.e, a nonsingular spacetime $(\tilde{\mathcal{M}}, \tilde{g}_{\mu\nu})$ which includes the original spacetime $(\mathcal{M}, g_{\mu \nu})$ as a proper subset. Normally, this would be accomplished by finding a coordinate transformation that eliminates the singularities of the original metric components \cite{Wald:1984rg}.

\subsection{Eddington--Finkelstein coordinates}

One way to properly understand the geometry of a spacetime is to explore its causal structure, as defined by the light cones. If we look into the Schwarzschild metric \eqref{eq: Schwarzschild metric} and consider radial null curves, where $\theta$ and $\phi$ are constant and $ds^2 = 0$, we find
\begin{equation}
    \frac{dt}{dr} = \pm \left(1 - \frac{2G_{\rm N}M}{r}\right)^{-1}\, . \label{eq: radial null curve}
\end{equation}
Such a relation measures the slope of light cones on a spacetime diagram of the $t-r$ plane. For large $r$, the slope is $\pm 1$, as it would be in flat spacetime, while for $r \to 2G_{\rm N} M$ we get $dt/dr \to \pm \infty$. This means that a light ray approaching $r = 2G_{\rm N} M$ asymptotes to this radius, never reaching it in fact \cite{carroll2019spacetime}.

This apparent inability to reach $r = 2G_{\rm N} M$ is an illusion, and the light ray actually gets to this radius. However, an observer far away from that point would never be able to tell. The fact that an outside observer can never tell whether the infalling observer reaches $r = 2G_{\rm N}M$ or not is a meaningful statement, but the fact that their trajectory in the $t-r$ plane never reaches there is not, since this is highly dependent on the chosen coordinate system. The objective is to be able to represent such phenomena in a more proper coordinate system, where $r = 2G_{\rm N} M$ is well behaved \cite{carroll2019spacetime}.

To fix the current problem, we can try replacing the coordinate $t$ with a coordinate that moves more slowly along null geodesics, so that progress in the $r$ coordinate slows. We notice that when solving the condition for radial null curves, represented by Eq. \eqref{eq: radial null curve}, one obtains
\begin{equation}
    t = \pm r_\star + C\, ,
\end{equation}
where $r_\star$ is called the \textit{tortoise coordinate}, defined by
\begin{equation}
    r^* = r + 2 G_{\rm N}M \ln\left(\frac{r}{2G_{\rm N}M} - 1\right) \, .
\end{equation}
In terms of this coordinate, the Schwarzschild metric becomes
\begin{equation}
    ds^2 = \left(1 - \frac{2 G_{\rm N}M}{r}\right) (-dt^2 + dr_{\star}^2) + r^2 \, d\Omega^2 \, ,
\end{equation}
where $r$ is thought of as a function of $r_\star$. We immediately notice that $r = 2G_{\rm N} M$ is no longer a singularity within these coordinates, but this surface itself has been pushed to infinity \cite{carroll2019spacetime}. Next, we introduce coordinates that are naturally adapted to the null geodesics, namely
\begin{equation}
    v = t + r_\star \, , \qquad u = t - r_\star \, .
\end{equation}
The infalling null geodesics are characterized by $v =$ constant, while the outgoing ones satisfy $u = $ constant. Going back to the original coordinate $r$, but replacing the timelike coordinate $t$ with $v$, we obtain the Eddington--Finkelstein coordinates \cite{Finkelstein:1958zz}. In this system, the Schwarzschild metric reads \cite{carroll2019spacetime}
\begin{equation}
    ds^2 = - \left(1 - \frac{2 G_{\rm N}M}{r}\right) \, dv^2 + 2 \,dv\, dr+ r^2 \, d\Omega^2 \, .
\end{equation}
We see that even though the metric coefficient $g_{vv}$ vanishes at $r = 2G_{\rm N} M$, there is no real degeneracy of this geometry, characterizing a perfectly regular geometry at this point \cite{carroll2019spacetime}. This proves that $r = 2 G_{\rm N} M$ is indeed a coordinate singularity in the first form of the Schwarzschild metric \eqref{eq: Schwarzschild metric}.

\subsection{Horizons}

Even though we showed that the surface $r = 2G_{\rm N} M$ is regular, it can also be shown that it represents what we call an \emph{event horizon}. Physically, the event horizon acts as a causal boundary separating the region of spacetime from which signals can reach future null infinity from the region where this is no longer possible. The event horizon of a black hole is defined as a surface past which particles can never escape to infinity. In Schwarzschild, the event horizon is located at $r = 2G_{\rm N} M$ \cite{carroll2019spacetime}.

A more formal and precise definition can be made. An event horizon is a hypersurface separating those spacetime points that are connected to infinity by a timelike path from those that are not. Despite being located at a fixed radial coordinate, the event horizon is a null surface rather than a timelike one, so it is really the causal structure of spacetime that makes it impossible to cross the horizon in an outward-going direction. This means that one can enter a black hole, but never exit, and it makes the existence of event horizons the most important feature of black holes, since such an object can be defined as a region of spacetime separated from infinity by an event horizon \cite{carroll2019spacetime}. 

Event horizons are global concepts, and locating them in a general spacetime can be challenging. However, for the stationary, spherically symmetric, and asymptotically flat spacetimes considered here, we can employ a simpler criterion. In particular, since an event horizon is a null hypersurface, its normal vector must also be null. For a hypersurface defined by $r=r_H$, the normal vector is $n_a=\nabla_a r$, whose norm is $n_an^a=g^{rr}$. Therefore, the condition for such a hypersurface to be null is
\begin{equation}
    g^{rr}(r_H)=0 \, . \label{eq: standard horizon condition}
\end{equation}
This condition identifies candidate horizon locations, whose interpretation as event horizons must be consistent with the global causal structure of the spacetime. For instance, in the Schwarzschild solution, $g^{rr}=1-2G_{\rm N}M/r$, yielding the event horizon at $r_H=2G_{\rm N}M$ \cite{carroll2019spacetime}.

\section{Reissner--Nordström solution}

A few years after Schwarzschild found the static and spherically symmetric solution of Einstein's equations in vacuum, Reissner and Nordström generalized it by considering charged spherically symmetric objects, which could represent an electrically charged black hole. Even though such solutions are not extremely relevant to realistic astrophysical situations, since a charged black hole would be quickly neutralized by interactions with matter nearby, they are still interesting due to the causal structure that arises from its geometry. Also, Reissner--Nordström (RN) like solutions will be central in this work. 

Since the RN solution is spherically symmetric like Schwarzschild, the only difference between the two is the presence of a non-vanishing energy-momentum tensor that accounts for an electromagnetic field. Such an energy-momentum tensor is given in terms of the electromagnetic tensor $F_{\mu \nu}$
\begin{equation}
    T_{\mu \nu}^{EM} = F_{\mu \rho} F_\nu^{\phantom{\nu}{\rho}} - \frac{1}{4} g_{\mu \nu} F_{\rho \sigma} F^{\rho \sigma} \, .
\end{equation}
If one couples gravity to the electromagnetic field, they find the Einstein--Maxwell equations, which follow from the action
\begin{equation}
    S_{EM} = \int \dd^4 x \sqrt{-g} \left(\frac{R}{16 \pi G_{\rm N}} - \frac{1}{4} F_{\mu \nu} F^{\mu \nu}\right) \, .
\end{equation}
Considering the only non-zero component of the electromagnetic tensor $F_{rt} = Q/r^2$, we find the Reissner--Nordström solution
\begin{equation}
    ds^2 = - \left(1 - \frac{2G_{\rm N}M}{r} + \frac{G_{\rm N}\,Q^2}{r^2}\right)\, dt^2 + \left(1 - \frac{2G_{\rm N}M}{r} + \frac{G_{\rm N}\,Q^2}{r^2}\right)^{-1} \, dr^2 + r^2 \, d\Omega^2 \, ,
\end{equation}
where $M$ is again interpreted as the mass of the black hole, and $Q$ is its electric charge. It is straightforward to see that this solution also respects the asymptotically flat property when $M \to 0$ and $Q \to 0$, as well as when $r \to \infty$. 

Using the criterion for locating horizons defined in Eq. \eqref{eq: standard horizon condition}, we find that the RN black hole has in fact two horizons, which are located by:
\begin{equation}
    r_{\pm} = G_{\rm N} M \pm \sqrt{G_{\rm N}^2 M^2 - G_{\rm N}Q^2} \, . \label{eq: RN horizons}
\end{equation}
Assuming a realistic scenario in the gravitational collapse, the energy of the electromagnetic field must be lower than the total energy. This implies that $G_{\rm N} M^2 > Q^2$, and so, by Eq. \eqref{eq: RN horizons}, we conclude that the RN metric has two null hypersurfaces, and thus possesses two event horizons, given by
\begin{gather}
    r_+ = G_{\rm N} M + \sqrt{G_{\rm N}^2 M^2 - G_{\rm N}Q^2} \, ,\\[8pt]
    r_- = G_{\rm N} M - \sqrt{G_{\rm N}^2 M^2 - G_{\rm N}Q^2}\, .
\end{gather}
The event horizon defined by $r_+$ is the standard event horizon we have seen so far; on the other hand, $r_-$ is known as an inner horizon, or Cauchy horizon.

A Cauchy horizon is a feature of many black hole solutions and is known to imply an instability under perturbations via the mass-inflation phenomenon \cite{Poisson:1989zz, Poisson:1990eh}. This can be shown through a mathematical analysis of the evolution of small perturbations near $r_-$, where they become highly unstable. Beyond this horizon, the evolution can be affected by unknown boundary conditions at the singularity \cite{Frolov:1998wf}. 

When it comes to singularity analysis of the RN geometry, following the same procedure adopted in the analysis of the Schwarzschild black hole, we find through the curvature scalar $\mathcal{K} = R^{\mu \nu \rho \sigma} R_{\mu \nu \rho \sigma}$ that $r =0$ is again a curvature singularity.

\section{Kerr black holes}

Until this point, we have discussed only static and spherically symmetric black hole spacetimes, produced by the gravitational collapse of spherical non-rotating masses. However, it is plausible to consider situations where the collapsing bodies present deviations from spherical symmetry and/or their angular momentum is large \cite{Frolov:1998wf}. So one may be tempted to ask: What is the gravitational field of a stationary black hole with nonzero angular momentum $J$? Such a gravitational field can be successfully described by the Kerr metric, which we will present and use to describe the physical properties of the external space of a rotating black hole.

The first family of stationary, vacuum black hole solutions was obtained by Roy Kerr in 1963 \cite{Kerr:1963ud}. The Kerr solution describes stationary rotating black holes with axial symmetry around the axis of rotation. A convenient coordinate system to represent the Kerr spacetime is the Boyer--Lindquist frame, since it is time-independent and asymptotically tends to the Lorentz frame at infinity \cite{Frolov:1998wf}. The Kerr metric in these coordinates is given as
\begin{equation}
    ds^2 = -\left(1 - \frac{2G_{\rm N} M r}{\Sigma}\right) dt^2 - \frac{4 G_{\rm N}M r a \sin^2\theta}{\Sigma} \,dt \, d\phi + \frac{\Sigma}{\Delta} \,dr^2 + \Sigma \,d\theta^2 + \frac{A \sin^2\theta}{\Sigma} \, d\phi^2\, , \label{eq: Kerr metric}
\end{equation}
where
\begin{equation}
    \Sigma \equiv r^2 + a^2 \cos^2\theta\, , \qquad \Delta \equiv r^2 - 2G_{\rm N}M r + a^2 \, , \qquad A \equiv (r^2 + a^2)^2 - a^2 \Delta \sin^2 \theta\, .
\end{equation}
The Kerr metric depends on two parameters: $M$ and $a$, which are, respectively, the black hole's mass and its specific angular momentum $a = J/M$, where $J$ is the angular momentum. In the absence of rotation, that is, when $a = 0$, the Kerr metric reduces to the Schwarzschild metric \cite{Frolov:1998wf}.

Shortly after, in 1965, Newman et al. \cite{Newman:1965my} obtained a charged generalization of the Kerr solutions, known as the Kerr--Newman metric. The Kerr-Newman metric has the same Boyer-–Lindquist structure as the Kerr metric. The function $\Delta$ is modified to
\begin{equation}
    \Delta_Q \equiv r^2 - 2G_{\rm N}M r + a^2  + G_{\rm N}Q^2\, ,
\end{equation}
to accommodate the electric charge factor, and the metric \eqref{eq: Kerr metric} now represents the Kerr--Newman spacetime. These charged Kerr solutions form a three-parameter family, composed of the black hole mass $M$, the specific angular momentum $a$, and the electric charge $Q$. When $Q=0$, the spacetime reduces to the vacuum Kerr family of solutions. When $a=0$, we recover the Reissner--Nordström solutions; and when $a=Q=0$, we again recover the Schwarzschild solution. Thus, all known stationary black hole solutions are encompassed by the three-parameter family of the Kerr--Newman solution, and as we shall see further in this chapter, no other stationary black hole solutions exist \cite{Wald:1984rg}.

The coordinate basis components of the charged Kerr metrics are nonsingular and define a nondegenerate metric everywhere except where $\Sigma =0$, and where $\Delta_Q = 0$. By evaluating the curvature invariants, such as the Kretschmann scalar $\mathcal{K} = R_{\mu \nu \sigma \rho}R^{\mu \nu \sigma \rho}$, shows that the singularity at
\begin{equation}
    \Sigma = r^2 + a^2 \cos^2 \theta = 0\, ,
\end{equation}
is a true curvature singularity when $M \neq 0$ \cite{Wald:1984rg}. On the other hand, when $\Delta_Q = 0$, we locate the black hole's event horizon. In the case when $G_{\rm N}^2M^2 > a^2 + G_{\rm N}Q^2$, $\Delta_Q$ vanishes at the $r$--coordinate values
\begin{equation}
    r_\pm = G_{\rm N} M \pm \sqrt{G_{\rm N}^2 M^2 - a^2 - G_{\rm N}Q^2}\, ,
\end{equation}
so that both radii are null surfaces that are characterized as event horizons \cite{carroll2019spacetime}.

\section{General properties of black holes in GR}

So far, we have characterized each black hole solution predicted by GR and scrutinized some of its basic aspects. However, we have not provided a general definition of what exactly characterizes a black hole. In this section, we aim to provide such a definition and to highlight some of the most important features any GR black hole must have to be properly defined as a black hole.

\subsection{Event horizons and curvature singularities}

As previously mentioned, the most important characteristic of a black hole is its event horizon at the boundary, since black holes are defined as spacetime regions from which one can never exit, even though it is possible to enter. An event horizon is properly defined as a hypersurface separating spacetime points connected to infinity by a timelike path from those that are not. To understand this, we must offer a precise definition of infinity in GR. In the context of black hole physics, one is usually not concerned with what happens infinitely far away, but actually with what happens outside a black hole, sufficiently far away so that the spacetime can be approximated by Minkowski space, i.e, an asymptotically flat spacetime \cite{carroll2019spacetime}. 

\begin{figure}[h]
    \centering
    \includegraphics[width=0.5\linewidth]{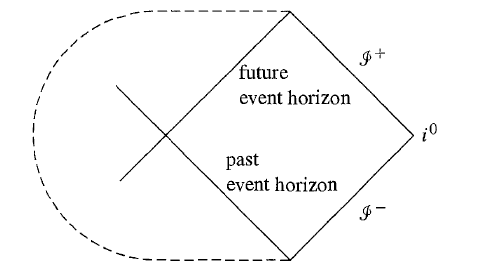}
    \caption{Conformal diagram of a Minkowski spacetime. Figure taken from \cite{carroll2019spacetime}.}
    \label{fig:conformal_diagram_Minkowski}
\end{figure}

The concept of asymptotic flatness can be understood with the use of a conformal diagram such as in Figure \ref{fig:conformal_diagram_Minkowski}. In the conformal compactification of Minkowski spacetime, infinity is represented by five distinct regions: Future and past timelike infinity $i^\pm$, future and past null infinity $\mathcal{I}^\pm$, and spatial infinity $i^0$. A spacetime is said to be asymptotically flat if its conformal boundary preserves the same structure of $\mathcal{I}^\pm$ and $i^0$ of Minkowski spacetime; the presence of $i^\pm$ is not required. In this framework, the future event horizon is defined as the boundary of the causal past of $\mathcal{I}^+$. Such spacetimes therefore possess the general conformal structure illustrated in Figure \ref{fig:conformal_diagram_Minkowski} \cite{carroll2019spacetime}.

The correct way of thinking about the future event horizon is that it is the surface beyond which timelike curves cannot escape to infinity. Defining the causal past $J^-$ of a region as the set of all points one can reach from that region by moving along past-directed timelike paths, the event horizon can be defined as the boundary of $J^-(\mathcal{I}^+)$, which is the causal past of future null infinity. More rigorously, the event horizon is defined as being the boundary of the closure of this set \cite{carroll2019spacetime}.

Such a precise notion of event horizons is essential to properly characterize a black hole in asymptotically flat spacetimes. What ultimately leads to the definition of a black hole is the idea that $\mathcal{J}^-(\mathcal{I}^+)$ is well-behaved, but does not include the entire spacetime. Let $(\mathcal{M}, g_{\mu \nu})$ be an asymptotically flat spacetime. A strongly asymptotically predictable spacetime is said to contain a black hole if $\mathcal{M}$ is not contained in $\mathcal{J}^-(\mathcal{I}^+)$ \cite{Wald:1984rg}.

\vspace{1em}

\noindent \textbf{Definition 3.1:} Consider an asymptotically flat spacetime $\mathcal{M}$. Given the null infinity future $\mathcal{I}^+$ and its causal past $J^-(\mathcal{I}^+)$, black holes are defined by
\begin{equation}
    \mathcal{B} \equiv \mathcal{M} - J^-(\mathcal{I}^+)\, ,
\end{equation}
where the boundary of $\mathcal{B}$ is defined as the event horizon.

\vspace{1em}

Event horizons are nearly inevitable in GR. This conclusion is reached by combining two distinct results: Singularities are nearly inevitable, and they are hidden behind event horizons. Both results hold under appropriate sets of assumptions, and it is not hard to find spacetimes that do not contain singularities (Minkowski, for example), nor is it hard to find singularities without horizons. However, generic solutions will have singularities hidden behind horizons \cite{carroll2019spacetime}.

The ubiquity of singularities is guaranteed by the singularity theorems of Hawking and Penrose. The Hawking--Penrose theorems demonstrate that once gravitational collapse reaches a certain point, evolution to a singularity is inevitable \cite{carroll2019spacetime}. In the context of GR, we identify singularities by the presence of incomplete geodesics, i.e, geodesics which are inextendible in at least one direction but have only a finite range of affine parameter. Thus, a spacetime is said to be singular if it contains at least one incomplete geodesic \cite{Wald:1984rg}. Furthermore, we know that collapse has reached a point of no return when a trapped surface appears. A compact, two-dimensional, smooth spacelike submanifold, $T$, having the property that the expansion of both sets (ingoing and outgoing) of future-directed null geodesics orthogonal to $T$ is everywhere negative is called a trapped surface \cite{Wald:1984rg}. With these definitions in hand, we can present an example of a singularity theorem \cite{carroll2019spacetime}:

\vspace{1em}

\noindent \textbf{Theorem 3.2:} (Hawking--Penrose) Let $\mathcal{M}$ be a manifold with a generic metric $g_{\mu \nu}$, satisfying Einstein's equation with the strong energy condition imposed. If there is a trapped surface in $\mathcal{M}$, there must be either a closed timelike curve or a singularity (as manifested by an incomplete timelike or null geodesic).

\vspace{1em}

Apart from the fact that trapped surfaces imply geodesic incompleteness, GR also predicts that, in a strongly asymptotically predictable spacetime, all observers outside the black hole or on the event horizon cannot see any singularities develop at a finite time. In contrast, an asymptotically flat spacetime that fails to be strongly asymptotically predictable is said to possess a naked singularity \cite{Wald:1984rg}. It is generally believed that gravitational collapse always produces a black hole rather than a naked singularity. This has led to the cosmic censor conjecture:

\vspace{1em}

\noindent \textbf{Conjecture 3.3:} (Cosmic censorship) All physically reasonable spacetimes are globally hyperbolic, i.e., apart from a possible initial singularity, no singularity is ever visible to any observer.

\vspace{1em}

A consequence of the cosmic censorship conjecture is that classical black holes never shrink; they only grow bigger. The size of a black hole is measured by the area of the event horizon, by which we mean the spatial area of the intersection of the event horizon with a spacelike slice. This is stated in Hawking's area theorem:

\vspace{1em}

\noindent \textbf{Theorem 3.4:} (Hawking) Assuming the weak energy condition and cosmic censorship, the area of a future event horizon in an asymptotically flat spacetime is nondecreasing.

\subsection{Black holes have no hair}

Perturbation theory in GR supports the idea that a black hole, whose geometry slightly deviates from spherical symmetry, formed through gravitational collapse, eventually reaches a stationary state. Wheeler conjectured that such a stationary black hole formed from the collapse of a neutral astrophysical body, whose matter interacts only gravitationally, could be described by a metric having only two free parameters: The mass $M$ and the angular momentum $J$. If the collapsing matter were electrically charged, the stationary metric that finally emerges is described by fixing three parameters: The mass $M$, the angular momentum $J$, and the electric charge $Q$. Wheeler's conjecture is equivalent to saying that, regardless of the specific details of the collapse or the structure and properties of the collapsing body, the resulting stationary black hole is described by a geometry specified by the parameters $M$, $J$, and $Q$ \cite{Ruffini:1971bza}. This is ultimately known as the \textit{no-hair conjecture} of black holes \cite{Frolov:1998wf}. 

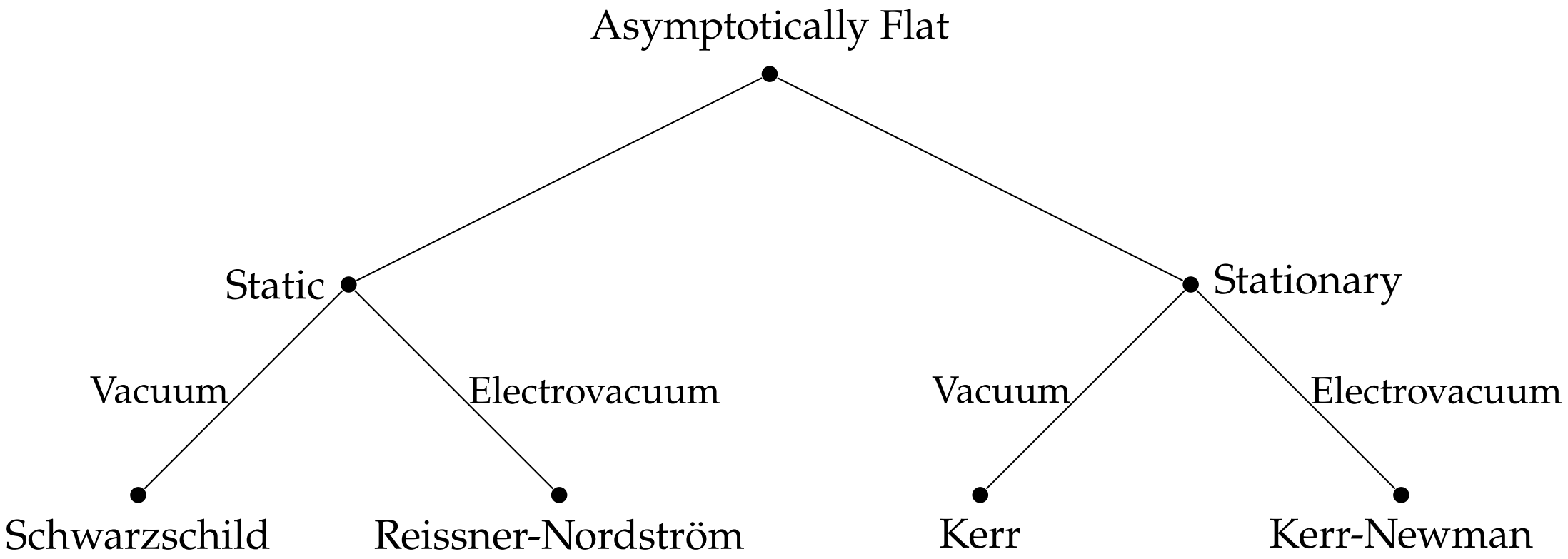
\begin{figure}[h!]
    \centering
    \begin{tikzpicture}[scale=1.3,
        % Configurações da árvore
        edge from parent/.style={draw, -},
        level 1/.style={sibling distance=6cm, level distance=1.5cm},
        level 2/.style={sibling distance=3cm, level distance=1.5cm},
        % Estilo dos pontos (nós)
        dot/.style={circle, fill=black, inner sep=1.5pt},
        % Estilo do texto explicativo nas arestas
        edge label/.style={font=\small, midway, auto}
    ]

    % Início da árvore (Raiz)
    \node [dot, label=above:{Asymptotically Flat}] {}
        child { 
            node [dot, label=left:{Static}] {}
            child { 
                node [dot, label=below:{Schwarzschild}] {} 
                edge from parent node[edge label, left] {Vacuum}
            }
            child { 
                node [dot, label=below:{Reissner-Nordström}] {} 
                edge from parent node[edge label, right] {Electrovacuum}
            }
            edge from parent % Conexão da raiz para Static
        }
        child { 
            node [dot, label=right:{Stationary}] {}
            child { 
                node [dot, label=below:{Kerr}] {} 
                edge from parent node[edge label, left] {Vacuum}
            }
            child { 
                node [dot, label=below:{Kerr-Newman}] {} 
                edge from parent node[edge label, right] {Electrovacuum}
            }
            edge from parent % Conexão da raiz para Stationary
        };

    \end{tikzpicture}
    \caption{Asymptotically flat black hole solutions of GR.}
    \label{fig: black hole solutions}
\end{figure}

Wheeler formulated the no-hair conjecture by summarizing the results of a large number of papers devoted to the final states of black holes, which eventually led to a series of uniqueness solutions theorems. Birkhoff's theorem, for example, ensures that the Schwarzschild metric is the only spherically symmetric vacuum solution to GR. Such a result can be extended to the Einstein--Maxwell equations: The only spherically symmetric solution to the Einstein--Maxwell system is the Reissner--Nordström metric. When it comes to stationary black holes, all solutions are encompassed by the Kerr--Newman metric, which already accounts for the Einstein--Maxwell equations, and is composed of the three-parameter family $M$, $J$, and $Q$. No other stationary black hole solutions exist within the scope of GR \cite{Israel:1967za, Robinson:1975bv, Mazur:1982db}. In that sense, Wheeler's no-hair conjecture is equivalent to the uniqueness theorem, that is, the statement that the only stationary black hole solutions of the Einstein--Maxwell equations are given by the Kerr--Newman metric \cite{Wald:1984rg, Frolov:1998wf}. All possible asymptotically flat solutions are summarized in Figure \ref{fig: black hole solutions}.

The no-hair conjecture leads to a puzzling situation. In most physical theories, we expect that the initial state of a system provides information that can be used to predict the information about such a system at any moment in time. As a consequence, any two states that are connected by a solution of the system's equations of motion should require the same amount of information to be specified. However, in GR, it seems, it is possible to start with an extremely complex distribution of matter, collapse it into a black hole, and by the end of gravitational collapse, such a system is entirely described by only three parameters: Mass, angular momentum, and electric charge. In a classical picture, this does not represent an issue, since information can be thought of as hidden inside the horizon and not properly lost. But when quantum field theory is taken into account, it leads us to the phenomenon of Hawking radiation, which eventually leads to the evaporation of black holes. In this scenario, information about the system appears to be lost, and so we are faced with the \textit{information loss paradox} of black holes. The most common argument to circumvent this apparent paradox is that the outgoing Hawking radiation responsible for the evaporation somehow encodes the information about what state was originally used to make the black hole, but the mechanism that allows that to happen is unclear. A more precise understanding of the information loss paradox is considered to be a crucial step in building a quantum theory of gravity \cite{carroll2019spacetime}.

It should be emphasized that the no-hair conjecture is often interpreted in a more general way. Namely, one defines black hole hair as any field (not of gravitational or electromagnetic nature) associated with a black hole. Despite that, it can be shown that the no-hair conjecture is not valid for more general classes of theories. For example, it can be shown that if one includes non-Abelian gauge fields, the conjecture is violated. The existence of non-Abelian gauge field hair on black holes was proven in the early 1980's, and since then, a variety of known black hole solutions have exhibited different types of hair \cite{Luckock:1986tr, Heusler:1992av, Bartnik:1988am, Bizon:1990sr}. Some of these black holes are characterized by additional new charges that determine characteristics of the hair; these are called \textit{primary hair}. For other black holes, the number of parameters specifying the solution does not increase, and the hair is uniquely determined by the old parameters; these are called \textit{secondary hair}. More recently, the GD method (which shall be detailed in Chapter \ref{chap: GD}) has proven capable of generating a new class of hairy black hole solutions \cite{ovalle2021hairy}. 

\chapter{Hairy black holes by gravitational decoupling} \label{chap: GD}

Einstein's field equations are known to be famously difficult to solve. They are a set of ten independent second-order differential equations for the metric tensor field (if we consider the four constraints imposed by Bianchi's identity on the Ricci tensor, the ten independent equations are reduced to only six). Aside from that, the equations themselves are nonlinear, and because of that, it was thought impossible to superpose two solutions to find a third one \cite{carroll2019spacetime}. Usually, one has to assume the existence of significant symmetries in a spacetime in a way that isometries simplify the problem.

This chapter is dedicated to developing the ideas behind the Gravitational Decoupling (GD) method, a powerful tool for generating new solutions to the Einstein field equations. Using GD, we show how to obtain a hairy black hole solution that consistently evades the no-hair conjecture. Within the scope of this hairy black hole solution, we impose the Dominant Energy Condition (DEC) to make it a physically significant solution, and briefly discuss how the hairy charges change the geometry of our spacetime when compared to a non-hairy Reissner--Nordström solution.

\section{Spacetime deformations}

Gravitational Decoupling (GD) is a recently developed method that allows one to solve Einstein's field equations for a gravitational source whose energy-momentum tensor is expressed as

\begin{equation}
    \tilde{T}_{\mu \nu} = T_{\mu \nu} + \theta_{\mu \nu}, \label{eq: total energy momentum tensor}
\end{equation}
where $T_{\mu \nu}$ is the standard energy-momentum tensor for a perfect fluid, and $\theta_{\mu \nu}$ is an extra source. The GD method can be used to solve the field equations for each component $\{T_{\mu \nu}, \theta_{\mu \nu}\}$ separately, and then superpose both solutions to find the complete solution corresponding to the source $\tilde T_{\mu \nu}$ \cite{Ovalle2017a, ovalle2019decoupling}. It stems from the Minimal Geometric Deformation (MGD) approach, which is a method originally proposed \cite{ovalle2008a, ovalle2010braneworld} in the context of the Randall--Sundrum brane-world scenario \cite{randall1999large, randall1999alternative} and extended to investigate new black hole solutions \cite{ovalle2016extending, ovalle2009nonuniform, Casadio:2013uma}.

The Minimal Geometric Deformation decoupling is based on the original MGD and has several features that make it particularly attractive in the search for new solutions of the Einstein field equations. The two main characteristics of this approach are \cite{ovalle2019decoupling, ovalle2018black}:

\begin{itemize}
    \item It is possible to extend simple solutions of the Einstein equations into more complex domains. In other words, one can start from a simple, standard gravitational source, described as a perfect fluid $T_{\mu \nu}$, and add it to a more complex additional source, like in Eq. \eqref{eq: total energy momentum tensor}. The process can be replicated with as many required sources, extending solutions of the field equations from a simple to a more intricate one.
    \item It is also possible to develop the converse of the process described previously, that is, to find a solution to Einstein's equations with a complex energy-momentum tensor $\tilde T_{\mu \nu}$; we can split it into simpler components, namely
    \begin{equation}
        \tilde T_{\mu \nu} \mapsto \{T_{\mu \nu}, T^{(i)}_{\mu\nu}\},
    \end{equation}
    and solve the Einstein equations for each of these components. At the end, by a simple combination of all the obtained solutions, we obtain the solution to the Einstein equations associated with the energy-momentum tensor $\tilde T_{\mu \nu}$. It is important to notice that the MGD-decoupling operates under the condition that the sources only have a purely gravitational interaction, that is, they do not exchange energy-momentum among them, namely
    \begin{equation}
        \nabla_{\mu} T^{\mu \nu} = \nabla_{\mu} T^{(1)\mu \nu} =\; ... \;= \nabla_{\mu} T^{(n)\mu \nu} = 0.
    \end{equation}
\end{itemize}

While the MGD-decoupling is surely a powerful method to obtain solutions to Einstein's equations and investigate self-gravitating systems, it has relevant limitations. The main disadvantage of the method is the fact that the deformation undergone by the metric tensor is minimal, that is, only the radial metric component $g_{rr}$ is deformed, while the temporal component $g_{tt}$ remains invariant \cite{ovalle2019decoupling}. It has been shown that this can lead to certain drawbacks when we study, for instance, the existence of stable black holes with a well-defined horizon \cite{ovalle2018black}. 

Due to these limitations, the MGD-decoupling method was successfully extended when both metric functions are deformed \cite{Casadio:2015gea, ovalle2016extending, fernandes2018extended}. However, this extension only works in the vacuum and fails for regions where matter is present, such as the interior of stellar distributions, since the Bianchi identities are no longer satisfied \cite{ovalle2019decoupling}. Since the development of a correct extension for the MGD-decoupling method for regions where $T_{\mu \nu} \neq 0$ is a highly non-trivial task \cite{Casadio_2015}, an extension of the MGD-decoupling approach has been developed in \cite{ovalle2019decoupling}, named the Extended Geometric Deformation (EGD) approach.  

The EGD stands out as a more general approach to the MGD because it applies a geometrical deformation over both metric components, $g_{rr}$ and $g_{tt}$, making it an appropriate method for the decoupling of two gravitational sources $\{T_{\mu \nu}, \theta_{\mu \nu}\}$ for all regions of spacetime, regardless of wether there is matter or not \cite{ovalle2019decoupling}. An important feature of the EGD approach, that differentiates it from the MGD-decoupling, is that the sources $T_{\mu \nu}$ and $\theta_{\mu \nu}$ can only be successfully decoupled as long as there is exchange of energy between the sources \cite{ovalle2019decoupling}.

In Ref. \cite{ovalle2019decoupling}, Ovalle introduces the EGD approach and tests its consistency by decoupling the Einstein--Maxwell system, successfully reproducing the Reissner--Nordström solution. In Ref. \cite{ovalle2021hairy}, the authors apply the EGD decoupling to generate a hairy black hole solution for both the Strong Energy Condition (SEC) and the Dominant Energy Condition (DEC).

The following sections are dedicated to reproducing the calculations done in \cite{ovalle2021hairy} to obtain a gravitationally decoupled hairy black hole through the EGD approach. We start by outlining the general procedure of the Extended Geometric Deformation and the effective decoupling of both gravitational sources. In the next step, we impose the geometrical and physical conditions to ensure that our solution is a properly black hole solution, with a well-defined horizon structure. The final step is to impose the Dominant Energy Conditions, which shall yield us the hairy black hole solution that will be used throughout the entirety of this work.

\section{Gravitational decoupling}

This section is dedicated to scrutinizing the method of gravitational decoupling, specifically for the case of a spherically symmetric spacetime. To see the method applied to an axially symmetric system, see Ref. \cite{contreras2021gravitational}. We start from a modified version of the Einstein--Hilbert action:

\begin{equation}
    S = \int \left[\frac{R}{16 \pi G_{\rm N}} + \mathcal{L}_{\rm M} + \mathcal{L}_{\Theta}\right] \sqrt{-g} \;  d^4x \; ,\label{eq: einstein hilbert action for gd}
\end{equation}
where $R$ is the Ricci scalar, $\mathcal{L}_{\rm M}$ is the Lagrangian density for standard matter fields, and $\mathcal{L}_{\Theta}$ is the Lagrangian density that may describe matter or be related to new gravitational sectors beyond GR \cite{ovalle2019decoupling, ovalle2023regular}. For both sources, the energy-momentum tensors are defined as usual by
\begin{gather}
    T_{\mu \nu} = - \frac{2}{\sqrt{-g}} \frac{\delta (\sqrt{-g} \; \mathcal{L}_{\rm M})}{\delta g^{\mu \nu}} = - 2\frac{\delta  \mathcal{L}_{\rm M}}{\delta g^{\mu \nu}} + g_{\mu \nu} \mathcal{L}_{\rm M} , \\[8pt]
    \theta_{\mu \nu} = - \frac{2}{\sqrt{-g}} \frac{\delta (\sqrt{-g} \; \mathcal{L}_{\rm \Theta})}{\delta g^{\mu \nu}} = - 2\frac{\delta  \mathcal{L}_{\rm \Theta}}{\delta g^{\mu \nu}} + g_{\mu \nu} \mathcal{L}_{\rm \Theta}\; .
\end{gather}

The action in Eq. \eqref{eq: einstein hilbert action for gd} yields the Einstein field equations \footnote{We use $c=1$ and $\kappa^2 \equiv 8 \pi G_{\rm N}$, where $G_{\rm N}$ is Newton's gravitational constant, and metric signature (-,+,+,+).}
\begin{equation}
    G_{\mu \nu} \equiv R_{\mu \nu} - \frac{1}{2} R \,  g_{\mu \nu} = \kappa^2 \, \tilde T_{\mu \nu} \; , \label{eq: Einstein equations GD}
\end{equation}
where $\tilde T_{\mu \nu}$ is the total energy-momentum tensor for our currently coupled system, which is composed of two sources, $T_{\mu \nu}$ and $\theta_{\mu \nu}$, as given in Eq. \eqref{eq: total energy momentum tensor}. In this context, $T_{\mu \nu}$ represents a perfect fluid (baryonic matter), and $\theta_{\mu \nu}$ accounts for the secondary source representing a second gravitational sector containing an arbitrary number of fields, which in general will produce anisotropies in self-gravitating systems \cite{Ovalle2017a, ovalle2019decoupling, ovalle2018black, ovalle2021hairy, ovalle2018anisotropic}. 

Since the Einstein tensor satisfies the Bianchi identity, the total energy-momentum tensor in Eq. \eqref{eq: total energy momentum tensor} must satisfy the conservation equation
\begin{equation}
    \nabla_\mu \tilde T^{\mu \nu} = \nabla_\mu (T^{\mu \nu} + \theta^{\mu \nu}) = 0 \; . \label{eq: Bianchi identity for the GD total source}
\end{equation}

We work under the assumption of a spherically symmetric and static spacetime, so the metric $g_{\mu \nu}$ has a line element given by

\begin{equation}
    ds^2 = - e^{\nu(r)} dt^2 + e^{\lambda(r)} dr^2 + r^2 d\Omega^2 \; , \label{eq: deformed metric GD}
\end{equation}
where $d\Omega^2 = d\theta^2 + \sin^2 \theta \, d\phi^2$ and $\nu = \nu(r)$ and $\lambda = \lambda(r)$ are functions of the areal radius $r$ only. The first step in the process of gravitational decoupling is to start the procedure of solving the Einstein equations in the usual way, by taking the generic form of the metric components $g_{\mu \nu}$ in the line element, and comparing it to the energy-momentum term $\tilde T_{\mu \nu}$ in the equations. The Einstein equations \eqref{eq: Einstein equations GD} then read
\begin{gather}
    \kappa^2 \left(T_0^{\phantom{0}0} + \theta_0^{\phantom{0}0}\right) = - \frac{1}{r^2} + e^{-\lambda} \left(\frac{1}{r^2} - \frac{\lambda'}{r}\right)\, , \label{eq: component 0 einstein solutions GD} \\[8pt]
    \kappa^2 \left(T_1^{\phantom{1}1} + \theta_1^{\phantom{1}1}\right) = - \frac{1}{r^2} + e^{-\lambda} \left(\frac{1}{r^2} + \frac{\nu'}{r}\right)\, , \label{eq: component 1 einstein solutions GD}\\[8pt]
    \kappa^2 \left(T_2^{\phantom{2}2} + \theta_2^{\phantom{2}2}\right) = \frac{e^{-\lambda}}{4} \left(2 \nu'' + \nu'^2 - \lambda' \nu' + 2 \frac{\nu ' - \lambda'}{r}\right) \; \label{eq: component 2 einstein solutions GD} ,
\end{gather}
where $f' \equiv \partial_r f$, and $\tilde T_3^{\phantom{3}3} = \tilde T_2^{\phantom{2}2}$ due to the spherical symmetry. By simple inspection, it is possible to identify in Eqs. \eqref{eq: component 0 einstein solutions GD} -- \eqref{eq: component 2 einstein solutions GD} an effective energy density
\begin{equation}
    \tilde \rho = -T_0^{\phantom{0}0} - \theta_{0}^{\phantom{0}0} \; \label{eq: effective energy density GD},
\end{equation}
an effective radial pressure
\begin{equation}
    \tilde p_r = T_1^{\phantom{1}1} + \theta_{1}^{\phantom{1}1} \; \label{eq: effective radial pressure GD},
\end{equation}
and an effective tangential pressure 
\begin{equation}
    \tilde p_t = T_2^{\phantom{2}2} + \theta_{2}^{\phantom{2}2} \; . \label{eq: effective tangential pressure GD}
\end{equation}
In general, the anisotropy given by
\begin{equation}
    \Pi \equiv \tilde p_t - \tilde p_r\, ,
\end{equation}
does not vanish in the system of Eqs. \eqref{eq: component 0 einstein solutions GD} -- \eqref{eq: component 2 einstein solutions GD}, and because of that, we can treat it as an anisotropic fluid \cite{ovalle2018anisotropic, ovalle2021hairy}.

As previously mentioned, one of the most attractive aspects of gravitational decoupling as an effective method of solving Einstein's equations is the fact that we can use already known solutions of GR to find new ones. These are known, in the context of GD, as the seed solutions of our system, and correspond to the case when $\theta_{\mu \nu} = 0$ in Eq. \eqref{eq: total energy momentum tensor}, and the energy-momentum tensor $T_{\mu \nu}$ is known as the seed source. The next step towards the decoupling of our gravitational sources is to consider a solution to Eq. \eqref{eq: Einstein equations GD} exclusively for the seed source, that is, considering $\theta_{\mu \nu} = 0$. We can write the line element for this seed metric as
\begin{equation}
    ds^2_{\rm seed} = -e^{\xi(r)} dt^2 + e^{\mu (r)} dr^2 + r^2 d\Omega^2 \; \label{eq: line element for the seed source in GD},
\end{equation}
where
\begin{equation}
    e^{-\mu(r)} \equiv 1 + \frac{\kappa^2}{r} \int_0^r x^2 \, T_0^{\phantom{0}0}(x) \; dx = 1 - \frac{2 \, m(r)}{r}\, ,
\end{equation}
is the standard expression for the Misner--Sharp mass function $m = m(r)$ in GR.

This is the point where the EGD is applied to effectively decouple the gravitational sources. As the name suggests, the procedure here consists of applying a geometric deformation over the seed metric, whose components are written in the line element at Eq. \eqref{eq: line element for the seed source in GD}. The main idea is that the effects of the source $\theta_{\mu \nu}$ on the source $T_{\mu \nu}$ can be encoded in the geometric deformation undergone by the $T_{\mu \nu}$ geometry $\{\xi, \mu\}$ in Eq. \eqref{eq: line element for the seed source in GD}, namely \cite{ovalle2019decoupling}
\begin{gather}
    \xi(r) \mapsto \nu(r) = \xi(r) + \alpha g (r)\;  \label{eq: EGD over the temporal component},\\[8pt]
    e^{-\mu(r)} \mapsto e^{-\lambda(r)} = e^{-\mu(r)} + \alpha f(r)\; \label{eq: EGD over the radial component},
\end{gather}
where $f$ and $g$ are respectively the geometric deformations undergone by the radial and temporal metric components, and $\alpha$ is a free parameter, introduced to keep track of the deformations \cite{ovalle2019decoupling, ovalle2021hairy}. For our spherically symmetric seed solution, described by the metric given in Eq. \eqref{eq: line element for the seed source in GD}, the above deformation yields:
\begin{equation}
    ds^2 = - e^{[\xi(r) + \alpha g(r)]} \, dt^2 + \frac{dr^2}{\left[e^{-\mu(r)} + \alpha f(r)\right]} + r^2 \, d\Omega^2 \,. \label{eq: seed metric under the EGD deformations}
\end{equation}
Note that for $\alpha \to 0$, we recover the seed geometry of Eq. \eqref{eq: line element for the seed source in GD}. It is also important to emphasize that Eqs. \eqref{eq: EGD over the temporal component} and \eqref{eq: EGD over the radial component} do not represent a coordinate transformation \cite{ovalle2023regular}. 

The MGD-decoupling method is done through the same set of transformations over the seed geometry, but works under the condition that the metric is \textit{minimally} deformed by $\theta_{\mu \nu}$. To be minimally deformed means that $g \to 0$, and the deformation happens only over the radial component \cite{Ovalle2017a, Casadio_2015, ovalle2020beyond}. Notice that when $g \to 0$ in the deformed line element in Eq. \eqref{eq: seed metric under the EGD deformations}, the temporal metric component remains undeformed. 

Plugging the deformations described in Eqs. \eqref{eq: EGD over the temporal component} and \eqref{eq: EGD over the radial component} into the Einstein equations \eqref{eq: component 0 einstein solutions GD} -- \eqref{eq: component 2 einstein solutions GD}, we can separate the system of equations into two sets:
\begin{enumerate}[label=\roman*)]
    \item a set of standard Einstein equations for an energy-momentum tensor $T_{\mu \nu}$, whose metric is the seed metric represented in Eq. \eqref{eq: line element for the seed source in GD}
    \begin{gather}
        \kappa^2 \, T_0^{\phantom{0}0} = - \frac{1}{r^2} + e^{-\mu} \left(\frac{1}{r^2} - \frac{\mu'}{r}\right) \label{eq: decoupled einstein equations for the seed 0} \; ,\\[8pt]
        \kappa^2 \, T_1^{\phantom{1}1} = - \frac{1}{r^2} + e^{-\mu} \left(\frac{1}{r^2} + \frac{\xi'}{r}\right) \label{eq: decoupled einstein equations for the seed 1} \; ,\\[8pt]
        \kappa^2 \, T_2^{\phantom{2}2} = \frac{e^{-\mu}}{4} \left(2 \xi'' + \xi'^2 - \mu' \xi' + 2 \frac{\xi ' - \mu'}{r}\right) \; \label{eq: decoupled einstein equations for the seed 2} ,
    \end{gather}

    \item a set containing the equations of motion for the source $\theta_{\mu \nu}$, which reads
    \begin{gather}
        \kappa^2 \, \theta_0^{\phantom{0}0} =  \frac{\alpha \, f}{r^2} + \frac{\alpha \, f'}{r} \;  \label{eq: decoupled equations for the extra source 0} ,\\[8pt]
        \kappa^2 \, \theta_1^{\phantom{1}1} - \alpha Z_1 = \alpha \, f \left(\frac{1}{r^2} + \frac{\nu '}{r}\right) \; \label{eq: decoupled equations for the extra source 1}, \\[8pt]
        \kappa^2 \, \theta_2^{\phantom{2}2} - \alpha Z_2 = \frac{\alpha \, f}{4} \left(2 \nu'' + \nu'^2 + 2\frac{\nu'}{r}\right) + \frac{\alpha \, f'}{4} \left(\nu ' + \frac{2}{r}\right)\; , \label{eq: decoupled equations for the extra source 2}
    \end{gather}
\end{enumerate}

where $Z_1$ and $Z_2$ are defined as
\begin{gather}
    Z_1 = \frac{e^{-\mu} \, g'}{r} \; ,\\[8pt]
    4 Z_2 = e^{-\mu} \left(2g'' + \alpha \, g'^2 + \frac{2\,g'}{r} + 2g' \xi' - \mu' g'   \right).
\end{gather}

From Eqs. \eqref{eq: decoupled equations for the extra source 0} - \eqref{eq: decoupled equations for the extra source 2}, we can clearly see that the tensor $\theta_{\mu \nu}$ vanishes when the deformations vanish ($f = g = 0$, or $\alpha=0$). Moreover, taking the MGD-decoupling condition of $g=0$, Eqs. \eqref{eq: decoupled equations for the extra source 0} - \eqref{eq: decoupled equations for the extra source 2} reduce to the quasi-Einstein set of equations of Ref. \cite{Ovalle2017a}.

To guarantee physical coherence to the decoupling of both sources, it is important to discuss the conservation equation \eqref{eq: Bianchi identity for the GD total source} for the total source. Taking the covariant derivative of the Einstein tensor $\tilde G^{\mu \nu}$, we can verify that the divergence free condition yields
\begin{equation}
    \left(\tilde T_1^{\phantom{1}1}\right)' - \frac{\nu'}{2} \left(\tilde T_0^{\phantom{0}0} - \tilde T_1^{\phantom{1}1}\right) - \frac{2}{r} \left(\tilde T_2^{\phantom{2}2} - \tilde T_1^{\phantom{1}1}\right) = 0 \; ,
\end{equation}
which is a linear combination of Eqs. \eqref{eq: component 0 einstein solutions GD} - \eqref{eq: component 2 einstein solutions GD}. If we input the geometric deformations into the conservation equation, it becomes
\begin{align}
    \left[\left(T_1^{\phantom{1}1}\right)' - \frac{\xi'}{2} \left(T_0^{\phantom{0}0} - T_1^{\phantom{1}1}\right) - \frac{2}{r} \left(T_2^{\phantom{2}2} - T_1^{\phantom{1}1}\right)\right] - \frac{\alpha \, g'}{2} \left(T_0^{\phantom{0}0} - T_1^{\phantom{1}1}\right) + \nonumber \\[8pt] +\left(\theta_1^{\phantom{1}1}\right)' - \frac{\nu'}{2} \left(\theta_0^{\phantom{0}0} - \theta_1^{\phantom{1}1}\right) - \frac{2}{r} \left(\theta_2^{\phantom{2}2} - \theta_1^{\phantom{1}1}\right) = 0 \, .\label{eq: conservation equation for the deformed metric}
\end{align}

The energy-momentum conservation equation was given in Eq. \eqref{eq: conservation equation for the deformed metric}. However, this equation hides an important physical consequence of the decoupling process, which we shall discuss. To understand it, it is important to emphasize that the covariant derivatives are defined with respect to a given metric. When we take the covariant derivative of $\tilde T^{\mu \nu}$, this derivative corresponds to the deformed metric $\{\nu, \lambda\}$, given in Eq. \eqref{eq: deformed metric GD}. To make it explicit, we can write it as:
\begin{equation}
    \nabla^{\rm (def)}_\mu \;  \tilde T^\mu_{\phantom{\mu}\nu} = \nabla^{\rm (def)}_\mu (T^\mu_{\phantom{\mu}\nu} + \theta^\mu_{\phantom{\mu}\nu}) = \nabla^{\rm (def)}_\mu \; T^\mu_{\phantom{\mu}\nu} + \nabla^{\rm (def)}_\mu \; \theta^\mu_{\phantom{\mu}\nu}\; , \label{eq: Bianchi identity for the total source}
\end{equation}
which says that the deformed Einstein tensor must satisfy its own Bianchi identity. On the other hand, the seed source $T_{\mu \nu}$ must also respect its Bianchi identity. This means that, for the seed metric $\{\xi, \mu\}$, given in Eq. \eqref{eq: line element for the seed source in GD}, its corresponding covariant derivative of the seed energy-momentum tensor must vanish, that is
\begin{equation}
    \nabla^{\rm (seed)}_\mu T^{\mu}_{\phantom{\mu}\nu} = 0\, . \label{eq: bianchi identity for the seed source}
\end{equation}
Working explicitly on Eq. \eqref{eq: bianchi identity for the seed source}, we derive the conservation equation for $T_{\mu \nu}$:
\begin{equation}
    \left(T_1^{\phantom{1}1}\right)' - \frac{\xi'}{2} \left(T_0^{\phantom{0}0} - T_1^{\phantom{1}1}\right) - \frac{2}{r} \left(T_2^{\phantom{2}2} - T_1^{\phantom{1}1}\right) = 0 \; ,
\end{equation}
which is precisely the term inside the brackets of Eq. \eqref{eq: conservation equation for the deformed metric}, and is a linear combination of Eqs. \eqref{eq: decoupled einstein equations for the seed 0} - \eqref{eq: decoupled einstein equations for the seed 2}. Thus, we can assure that the source $T_{\mu \nu}$ has been successfully decoupled \cite{ovalle2019decoupling}. If we now calculate the covariant derivative, corresponding to the deformed metric, of the same energy-momentum tensor $T_{\mu \nu}$ (which is the first term on the right-hand side of Eq. \eqref{eq: Bianchi identity for the total source}), we get \cite{ovalle2021hairy}:
\begin{align}
    \nabla^{\rm (def)}_{\mu} T^{\mu}_{\phantom{\mu}\nu} &= \left(T_1^{\phantom{1}1}\right)' - \frac{\xi'}{2} \left(T_0^{\phantom{0}0} - T_1^{\phantom{1}1}\right) - \frac{2}{r} \left(T_2^{\phantom{2}2} - T_1^{\phantom{1}1}\right) - \frac{\alpha \, g'}{2} \left(T_0^{\phantom{0}0} - T_1^{\phantom{1}1}\right) \delta^1_{\phantom{1}\nu} \\[8pt]
    &= \nabla^{(\rm seed)}_\mu \; T^\mu_{\phantom{\mu}\nu} - \frac{\alpha \, g'}{2} \left(T_0^{\phantom{0}0} - T_1^{\phantom{1}1}\right) \delta^1_{\phantom{1}\nu} \; \\[8pt]
    &= -\frac{\alpha \, g'}{2} \left(T_0^{\phantom{0}0} - T_1^{\phantom{1}1}\right) \delta^1_{\phantom{1}\nu} \, ,\label{eq: divergence for the seed source}
\end{align}
which explains the origin of the term containing $g'$ in Eq. \eqref{eq: conservation equation for the deformed metric}. Finally, we can rewrite Eq. \eqref{eq: Bianchi identity for the GD total source} as
\begin{equation}
    \nabla^{(\rm def)}_\mu \; \theta^\mu_{\phantom{\mu}\nu} = \frac{\alpha \, g'}{2} \left(T_0^{\phantom{0}0} - T_1^{\phantom{1}1}\right) \delta^1_{\phantom{1}\nu} \; . \label{eq: divergence for the extra source}
\end{equation}
The expression in Eq. \eqref{eq: divergence for the extra source} can be explicitly written as
\begin{equation}
    \left(\theta_1^{\phantom{1}1}\right)' - \frac{\nu'}{2} \left(\theta_0^{\phantom{0}0} - \theta_1^{\phantom{1}1}\right) - \frac{2}{r} \left(\theta_2^{\phantom{2}2} - \theta_1^{\phantom{1}1}\right) = \frac{\alpha \, g'}{2} \left(T_0^{\phantom{0}0} - T_1^{\phantom{1}1}\right) \; ,
\end{equation}
which is a linear combination of the equations of motion for the source $\theta_{\mu \nu}$ displayed in Eqs. \eqref{eq: decoupled equations for the extra source 0} - \eqref{eq: decoupled equations for the extra source 2}. Therefore, we can conclude that both sources $T_{\mu \nu}$ and $\theta_{\mu \nu}$ can be properly decoupled, as long as there is energy exchange between them, as it is expressed in Eqs. \eqref{eq: divergence for the seed source} and \eqref{eq: divergence for the extra source}. In the particular case when $g=0$, the EGD reduces to the MGD-decoupling, which allows for a decoupling without exchange of energy between the sources \cite{ovalle2019decoupling}.

It is also relevant to note that for a barotropic fluid whose equation of state is $T_0^{\phantom{0}0} = T_1^{\phantom{1}1}$, or for regions when $T_{\mu \nu} = 0$, it is also possible to decouple sources through the EGD method when there is no exchange of energy between the sources, as can be seen clearly from Eq. \eqref{eq: divergence for the extra source}.

The final aspect of the gravitational decoupling procedure that must be addressed is the nature of the set of equations of motion for the source $\theta_{\mu \nu}$, in Eqs. \eqref{eq: decoupled equations for the extra source 0} - \eqref{eq: decoupled equations for the extra source 2}. As remarked in \cite{Ovalle2017a, ovalle2019decoupling, ovalle2018anisotropic, ovalle2018black}, this set of equations look really similar to the standard spherically symmetric Einstein field equations for an anisotropic fluid, with energy-momentum tensor $\theta_{\mu \nu}$, that is, $\{\rho = -\theta_0^{\phantom{0}0}; \; p_r = \theta_1^{\phantom{1}1}; \; p_t =\theta_2^{\phantom{2}2}\}$. However, the right hand side of equations \eqref{eq: decoupled equations for the extra source 0} - \eqref{eq: decoupled equations for the extra source 2} do not match the standard expressions for the Einstein tensor components $G_0^{\phantom{0}0}$, $G_1^{\phantom{1}1}$ and $G_2^{\phantom{2}2}$ (for the sake of comparison, check the Einstein equations for the perfect fluid on \eqref{eq: decoupled einstein equations for the seed 0} - \eqref{eq: decoupled einstein equations for the seed 2}).

Despite the described inconsistency, the system \eqref{eq: decoupled equations for the extra source 0} - \eqref{eq: decoupled equations for the extra source 2} may be formally identified as Einstein equations for an anisotropic fluid by defining an energy-momentum tensor $\theta_{\mu \nu}^*$ as \cite{ovalle2019decoupling}
\begin{equation}
    \kappa^2 \, \theta_\mu^{* \phantom{\mu}\nu} = -\kappa^2 \theta_\mu^{\phantom{\mu}\nu} - \frac{1}{r^2} \delta_\mu^{\phantom{\mu}0} \delta_0^{\phantom{0}\nu} - \left(\alpha Z_1 + \frac{1}{r^2}\right) \delta_\mu^{\phantom{\mu}1} \delta_1^{\phantom{\mu}\nu} - \alpha Z_2 (\delta_\mu^{\phantom{\mu}2} \delta_2^{\phantom{\mu}\nu} + \delta_\mu^{\phantom{\mu}3} \delta_3^{\phantom{\mu}\nu}) \; , \label{eq: modified extra source}
\end{equation}
and conservation equation
\begin{equation}
    \left(\theta_1^{*1}\right)' - \frac{\nu'}{2} \left(\theta_0^{*0} - \theta_1^{*1}\right) - \frac{2}{r} \left(\theta_2^{*2} - \theta_1^{*1}\right) = 0 \; ,
\end{equation}
and therefore the interpretation of Eqs. \eqref{eq: decoupled equations for the extra source 0} - \eqref{eq: decoupled equations for the extra source 2} as standard spherically symmetric Einstein equations for the source $\theta_{\mu \nu}^*$ in Eq. \eqref{eq: modified extra source} is complete.

At this point, we can say we have successfully decoupled the Einstein equations in Eqs. \eqref{eq: component 0 einstein solutions GD} - \eqref{eq: component 2 einstein solutions GD} into two systems, namely \cite{ovalle2019decoupling}: 

\begin{enumerate}[label=\roman*)]
    \item Einstein field equations for a source $T_{\mu \nu}$ in Eqs. \eqref{eq: decoupled einstein equations for the seed 0} - \eqref{eq: decoupled einstein equations for the seed 2}, to determine $\{T_{\mu \nu}, \xi, \mu\}$, and
    \item field equations for the source $\theta_{\mu \nu}$ in Eqs. \eqref{eq: decoupled equations for the extra source 0} - \eqref{eq: decoupled equations for the extra source 2}, to determine $\{\theta_{\mu \nu}, g, f\}$; or, equivalently, Einstein field equations for a conserved source $\theta_{\mu \nu}^*$, defined in Eq. \eqref{eq: modified extra source}, to determine $\{\theta_{\mu \nu}^*, g, f\}$. 
\end{enumerate}

\section{Hairy black holes}

GR predicts the existence of black holes as a result of gravitational collapse, and describes them as rather simple objects, characterized by only three fundamental parameters: mass $M$, angular momentum $J$, and charge $Q$ \cite{HawkingBH}. The no-hair conjecture states that black holes, predicted within the scope of GR, can be described at most by these three parameters; that is, they should not carry any other extra charges \cite{Ruffini:1971bza}. Despite this, there have been recent investigations that revealed that there could exist other charges associated with inner gauge symmetries and fields within GR black holes, which could lead to the existence of soft quantum hair \cite{hawking2016soft}.

Possible conditions for evading the no-hair conjecture have been investigated thoroughly for a long time in different scenarios and under different versions of modifications to GR. For a brief list of these studies, see Refs. \cite{sotiriou2012black, babichev2014dressing, sotiriou2014black, herdeiro2015asymptotically, canate2016spherically, benkel2017black, antoniou2018evasion, anabalon2014asymptotically, cisterna2014asymptotically}. In this work, we take a different route from the aforementioned investigations. Instead of considering specific fundamental fields to generate hairy black hole solutions, we assume the presence of an additional generic source \cite{ovalle2018black}, given by the $\theta_{\mu \nu}$ energy-momentum tensor in Eq. \eqref{eq: total energy momentum tensor}, and decouple it through the EGD approach \cite{ovalle2021hairy}.

In Ref. \cite{ovalle2018black}, the authors obtained for the first time a decoupled black hole solution, generated through the MGD-decoupling method. They assumed that the Schwarzschild vacuum for $T_{\mu \nu} = 0$ should be filled with a generic static and spherically symmetric source of energy-momentum $\theta_{\mu \nu}$, namely a tensor-vacuum. Even though it led to a hairy black hole solution with a rich geometry and a discrete set of charges that generated primary hair, since the MGD method leaves the temporal component of the metric undeformed, the temporal component of the solution remained exactly equal to the Schwarzschild one,
\begin{equation}
    e^{\nu} = e^{\xi} = 1 - \frac{2G_{\rm N} M}{r}\; ,
\end{equation}
which hindered the existence of a stable black hole with a well-defined horizon \cite{ovalle2018black, ovalle2021hairy}. The reason for this is that in the Schwarzschild solution, $r = 2G_{\rm N} M$ is both a Killing horizon (determined by $e^{\nu} = 0$) and a causal horizon (determined by $e^{-\lambda}$) \cite{ovalle2018black, carroll2019spacetime}. The metric generated by the MGD-decoupling can be read as
\begin{equation}
    ds^2 = -\left(1 - \frac{2 G_{\rm N} M}{r}\right) \, dt^2 + \frac{1}{1 - \dfrac{2G_{\rm N}M}{r} + \alpha f} \, dr^2 + r^2 d\Omega^2  \; ,
\end{equation}
and from the above expression is clear that $r_H = 2G_{\rm N} M$ is still a Killing horizon, but the causal horizon should be one such as $r_h \geq 2G_{\rm N}M$, so that the surface $r = r_H$ is hidden behind, or coincides, with the causal horizon. Nevertheless, if $r_h > r_H$, the metric signature becomes $(- - + +)$ for $r_H < r < r_h$, which represents a pathological spacetime \cite{ovalle2018black}.

In the context of hairy black hole solutions through gravitational decoupling, the EGD method offers an advantage over the MGD since the temporal coordinate is also deformed, thus yielding a potentially larger number of hairy black hole solutions, with horizons other than $r_H = 2G_{\rm N} M$ \cite{ovalle2021hairy}. To apply the previously described process of gravitational decoupling through the EGD to find a hairy black hole solution, we must start assuming that our seed metric \eqref{eq: seed metric under the EGD deformations} is a black hole solution, such as the Schwarzschild spacetime, in the particular case when $T_{\mu \nu} = 0$ in Eq. \eqref{eq: total energy momentum tensor}. Then we can say that the seed metric components read:
\begin{equation}
    e^{\xi} = e^{-\mu} = 1 - \frac{2G_{\rm N}M}{r}\; , \label{eq: Schwarzschild solution for the GD metric}
\end{equation}
which is a solution that satisfies Einstein's equations for $T_{\mu \nu} = 0$ in Eqs. \eqref{eq: decoupled einstein equations for the seed 0} - \eqref{eq: decoupled einstein equations for the seed 2}.

The next step is to solve the set of quasi-Einstein equations \eqref{eq: decoupled equations for the extra source 0} - \eqref{eq: decoupled equations for the extra source 2}, which contain five unknown variables: the three components of $\theta_{\mu \nu}$, and the geometric deformation parameters $f$ and $g$. Note that we have a set of only three equations and five variables, so we must impose additional conditions to be able to solve them \cite{ovalle2021hairy, ovalle2023regular}.

The first of them is the condition that our black hole solution must have a well-defined horizon structure. To achieve this, we demand that the deformed metric satisfies
\begin{equation}
    e^{\nu(r)} = e^{-\lambda(r)}\,. \label{eq: horizon condition}
\end{equation}
The condition \eqref{eq: horizon condition} ensures that the radius $r = r_H$, such that
\begin{equation}
    e^{\nu(r_H)} = e^{-\lambda(r_H)} = 0\, , \label{eq: horizon condition equals zero}
\end{equation}
is both a Killing and a causal horizon. An important remark is that Eq. \eqref{eq: horizon condition} implies the condition \eqref{eq: horizon condition equals zero}, but it is not necessary for it to hold, since one could also consider cases when $e^{\nu} \neq e^{-\lambda}$ for $r \neq r_H$. A direct consequence of condition \eqref{eq: horizon condition} over the Einstein equations \eqref{eq: component 0 einstein solutions GD} and \eqref{eq: component 1 einstein solutions GD}, is the following equation of state:
\begin{equation}
    \theta_0^{\phantom{0}0} = - \theta_1^{\phantom{1}1} \Rightarrow \tilde \rho = - \tilde p_r \; . \label{eq: eos for the horizon condition}
\end{equation}
Condition \eqref{eq: horizon condition} ensures that the solution we shall find below is a Kerr--Schild spacetime \cite{Kerr:1965vyg}, that is, a class of spacetimes where $g_{tt} g_{rr} = -1$, like most known black holes \cite{ovalle2023regular}.

With the condition \eqref{eq: horizon condition}, along with the Schwarzschild solution \eqref{eq: Schwarzschild solution for the GD metric}, we can find an expression relating the deformations $f$ and $g$ that reads
\begin{equation}
    \alpha f(r) = \left(1 - \frac{2G_{\rm N} M}{r}\right) \left(e^{\alpha g(r)} - 1\right) \, ,
\end{equation}
so that the line element \eqref{eq: deformed metric GD} becomes
\begin{equation}
    ds^2 = -\left(1 - \frac{2 G_{\rm N} M}{r}\right) \, e^{\alpha g(r)} \; dt^2 + \left(1 - \frac{2 G_{\rm N} M}{r}\right)^{-1} \, e^{-\alpha g(r)} \; dr^2 + r^2 \; d\Omega^2 \; . \label{eq: line element of the GD hairy black hole}
\end{equation}

At this point, we have reduced the number of unknown variables from five to four, which are given in the set $\{g, \theta_0^{\phantom{0}0}, \theta_1^{\phantom{1}1}, \theta_2^{\phantom{2}2} \}$. The next step for solving the system \eqref{eq: decoupled equations for the extra source 0} - \eqref{eq: decoupled equations for the extra source 2} is to impose physically motivated restrictions on the deformation $g$, or a constraint on the source $\theta_{\mu \nu}$, like an equation of state. In Ref. \cite{ovalle2021hairy}, the authors start by considering that for $r \geq
2G_{\rm N}M$, the tensor-vacuum satisfies an equation of state of the type
\begin{equation}
    \theta_0^{\phantom{0}0} = a \theta_{1}^{\phantom{1}1} + b \theta_2^{\phantom{2}2} \, ,\label{eq: eos for the kiselev black hole}
\end{equation}
with $a$ and $b$ constants. The resulting spacetime obtained from this constraint is a Kiselev black hole \cite{kiselev2003quintessence}, which has been extensively analyzed by Visser in Ref. \cite{visser2020kiselev}. The authors then abandon Eq. \eqref{eq: eos for the kiselev black hole} and proceed to analyze the metric \eqref{eq: line element of the GD hairy black hole} based on energy conditions \cite{ovalle2021hairy}.

As Carroll mentions \cite{carroll2019spacetime}, sometimes in GR we want to find solutions to Einstein's equations without specifying the theory of matter from which the energy-momentum tensor is derived. Such an approach can become quite arbitrary, and this could become an issue, since in the context of physical theories we are always concerned with the existence of solutions to the field equations in the presence of realistic sources of energy and momentum. At the same time, we also wish to understand the properties of Einstein's equations that hold for a variety of different sources. In this circumstance, it is convenient to impose energy conditions that limit the arbitrariness of our source \cite{carroll2019spacetime}, avoiding exotic matter sources and classically unphysical configurations \cite{Visser:1995cc, curiel2017primer}. In particular, we shall impose the Dominant Energy Condition (DEC) over the source $\theta_{\mu \nu}$ in the region of spacetime accessible to an outer observer \cite{ovalle2021hairy}. If we impose the DEC over our total source $\tilde T_{\mu \nu}$, it requires
\begin{gather}
    \tilde \rho \geq |\tilde p_r|\,  \label{eq: DEC pr}, \\[2pt]
    \tilde \rho \geq |\tilde p_t| \, \label{eq: DEC pt}.
\end{gather}
The inequality \eqref{eq: DEC pr} is saturated as a consequence of Eq. \eqref{eq: eos for the horizon condition}, for a positive energy density, which yields the nontrivial condition of Eq. \eqref{eq: DEC pt}
\begin{equation}
    - \tilde \rho \leq \tilde p_t \leq \tilde \rho \, .
\end{equation}
Moreover, using the definitions given in Eqs. \eqref{eq: effective energy density GD} and \eqref{eq: effective tangential pressure GD}, the condition \eqref{eq: DEC pt} can be reformulated in terms of the $\theta_{\mu \nu}$ components as
\begin{gather}
    \theta_{0}^{\phantom{0}0} + \theta_{2}^{\phantom{2}2} \geq 0 \, \label{eq: desigualdade soma}, \\[2pt]
    \theta_{0}^{\phantom{0}0} - \theta_{2}^{\phantom{2}2} \geq 0 \label{eq: desigualdade subtração}\, .
\end{gather}
Next, we define the radial function
\begin{equation}
    k(r) \equiv e^{\alpha g(r)} \, ,
\end{equation}
and applying the conditions \eqref{eq: desigualdade soma} and \eqref{eq: desigualdade subtração} over Eqs. \eqref{eq: decoupled equations for the extra source 0} and \eqref{eq: decoupled equations for the extra source 2}, we can write two differential inequalities that read
\begin{align}
    H_1(r) &\equiv -r(r - 2G_{\rm N}M) \,  k'' - 4(r - G_{\rm N}M) \, k' - 2k + 2 \geq 0 \label{eq: H1 inequality}\, ,\\[8pt]
    H_2(r) &\equiv r(r - 2G_{\rm N} M) \, k'' + (4G_{\rm N}M) \, k' - 2k + 2 \geq 0 \label{eq: H2 inequality} \, .
\end{align}

If we take the saturated form of Eqs. \eqref{eq: H1 inequality} and \eqref{eq: H2 inequality}, we obtain the differential equation arising from the equation-of-state constraints \eqref{eq: eos for the kiselev black hole}. $H_1 = 0$ is obtained when $a = 0$ and $b = -1$, and $H_2 = 0$ when we do $a = 0$ and $b = 1$. Hence, the bounding solution for the extremal case $H_1 = 0$ leads to a Reissner--Nordström solution, while the bounding solution for the extremal case $H_2 = 0$ leads to a Schwarzschild--de Sitter solution. Moreover, saturating both inequalities $H_1(r) = H_2(r)=0$ corresponds to a vanishing $\theta_{\mu \nu}$, the same way it is obtained by imposing the Strong Energy Condition (SEC), and it trivially leads to the seed Schwarzschild solution \cite{ovalle2021hairy}.

With that in mind, we proceed to investigate the non-saturated cases of inequalities \eqref{eq: H1 inequality} and \eqref{eq: H2 inequality} to try and find non-trivial solutions to the hairy black hole geometry. This is done by considering positive functions $H_1(r)$ and $H_2(r)$ which saturate the inequalities only near the boundaries of the outer region, that is, as close as possible to the event horizon and far away from the source. Mathematically, this leads us to
\begin{equation}
    H_1(r) = 0 \qquad \mathrm{for} \qquad \begin{cases}
r \sim 2G_{\rm N}M\, ,\\
\\
r \gg G_{\rm N} M\, .
\end{cases}
\end{equation}
Inequality \eqref{eq: H1 inequality} admits a family of possible deformations compatible with DEC, and to proceed analytically, one possible solution that also satisfies the boundary conditions is given by
\begin{equation}
    H_1(r) = \frac{\alpha}{G_{\rm N} M} \, (r - 2G_{\rm N} M) \, e^{-r/(G_{\rm N} M)} \, .
\end{equation}
Upon solving \eqref{eq: H1 inequality} for the corresponding $k$, we obtain
\begin{equation}
    k(r) = 1 - \frac{1}{r - 2G_{\rm N} M} \left(\alpha \ell + \alpha G_{\rm N} M e^{-r/(G_{\rm N} M)} - \frac{G_{\rm N} Q^2}{r}\right)\, , \label{eq: deformation k}
\end{equation}
where $\ell$ and $Q$ are constants with dimensions of length, and encode the black hole hair proportional to $\alpha$. Notice that when $\alpha \to 0$ (and considering $Q \sim \alpha$) we recover the Schwarzschild limit. The deformation \eqref{eq: deformation k} must also satisfy the inequality \eqref{eq: H2 inequality}, which reads then
\begin{equation}
    \frac{4 G_{\rm N} Q^2}{r^2} \geq \frac{\alpha}{G_{\rm N}M} \, (r + 2 G_{\rm N}M) \, e^{-r/(G_{\rm N}M)} \, .
\end{equation}
Finally, using \eqref{eq: deformation k} in the line element \eqref{eq: line element of the GD hairy black hole}, we can determine the metric functions as
\begin{equation}
    e^\nu = e^{-\lambda} = 1 - \frac{2 G_{\rm N} M + \alpha G_{\rm N} \ell}{r} + \frac{G_{\rm N}Q^2}{r^2} - \frac{\alpha G_{\rm N} M }{r} \, e^{-r/(G_{\rm N}M)} \, . \label{eq: GD hairy black hole solution}
\end{equation}
For this solution, we can now find the components of the energy-momentum tensor $\theta_{\mu \nu}$. The effective density, radial pressure, and tangential pressure read
\begin{gather}
    \tilde \rho = -\tilde p_r = \theta_0^{\phantom{0}0} = \frac{G_{\rm N} Q^2}{\kappa^2 \, r^4} - \frac{\alpha \, e^{-r/(G_{\rm N}M)}}{\kappa^2 \, r^2} \, , \label{eq: energy density of the GD hairy black hole}\\[8pt]
    \tilde p_t = \frac{G_{\rm N} Q^2}{\kappa^2 \, r^4} - \frac{\alpha \, e^{-r/(G_{\rm N}M)}}{2 \kappa^2 \, G_{\rm N} M r} \, \label{eq: tangential pressure of the GD hairy black hole} .
\end{gather}
We can also see that using the DEC constraint \eqref{eq: DEC pt}, we obtain that this condition is satisfied for
\begin{equation}
    r \geq 2G_{\rm N} M \, , \label{eq: r maior que 2GM}
\end{equation}
as originally required. Hence, we can say that the DEC ultimately means to satisfy the condition \eqref{eq: r maior que 2GM}. It is also possible to notice that the curvature singularity at $r=0$ persists for the solution \eqref{eq: GD hairy black hole solution}. The horizon radii $r_{\rm H}$ are given by the solutions of
\begin{equation}
    \alpha  G_{\rm N} \ell = r_{\rm H} - 2G_{\rm N}M + \frac{G_{\rm N} Q^2}{r_{\rm H}} - \alpha \, G_{\rm N} M \, e^{-r/(G_{\rm N}M)} \,  \label{eq: horizon radii equation},
\end{equation}
which allows us to write the metric functions \eqref{eq: GD hairy black hole solution} as
\begin{equation}
    e^\nu = e^{-\lambda} = 1 - \frac{r_{\rm H}}{r} \left(1 + \frac{G_{\rm N}Q^2}{r^2_{\rm H}} - \frac{\alpha G_{\rm N}M}{r_{\rm H}}\, e^{-r_{\rm H}/(G_{\rm N}M)}\right) + \frac{G_{\rm N}Q^2}{r^2} - \frac{\alpha G_{\rm N}M}{r} e^{-r/(G_{\rm N}M)} \, .
\end{equation}

In principle, we should be able to choose any suitable value for the hair charges $\alpha$, $\ell$, and $Q$ to find analytical solutions to the horizon radii equation. However, since the DEC requires $r \geq 2 G_{\rm N}M$, the choice of these values cannot be arbitrary. By evaluating the energy density \eqref{eq: energy density of the GD hairy black hole} at the horizon $r = r_{\rm H}$, along with the horizon radii equation \eqref{eq: horizon radii equation}, we find two inequalities that constrain the allowed values for $Q$ and $\ell$, that is
\begin{gather}
    Q^2 \geq \frac{4\alpha G_{\rm N} M^2}{e^2} \label{eq: bounding condition for Q}\, ,\\[8pt]
    \ell \geq \frac{M}{e^2} \label{eq: bounding condition for ell} \, .
\end{gather}

At this point, it is important to remark that $Q$ is not necessarily an electrical charge. The metric \eqref{eq: line element of the GD hairy black hole} represents a hairy black hole, endowed with the parameters $M$, $Q$, $\alpha$ and $\ell$, where $\{\alpha, Q, \ell\}$ represent a potential set of charges that generate primary hair \cite{ovalle2018black, ovalle2021hairy}. However, in the case when $Q$ is in fact an electric charge, we can say that the electrovacuum of the Reissner-- Nordström geometry also contains a tensor-vacuum whose components are those explicitly proportional to $\alpha$ in Eqs. \eqref{eq: energy density of the GD hairy black hole} and \eqref{eq: tangential pressure of the GD hairy black hole} \cite{ovalle2021hairy}. 

In Ref. \cite{ovalle2021hairy} the authors identify three cases for which the event horizon $r_{\rm H}$ has analytical solutions, and that the DEC \eqref{eq: DEC pr} and \eqref{eq: DEC pt} are satisfied, and as in the RN metric, all of these have an internal Cauchy horizon $r_{\rm CH} < r_{\rm H}$. Let us recall that in the RN geometry, the event and internal Cauchy horizons are given respectively by
\begin{gather}
    r_{\rm H} = G_{\rm N} M + \sqrt{G_{\rm N}^2 M^2 - G_{\rm N} Q^2} < 2G_{\rm N}M \, , \\[8pt]
    r_{\rm CH} = G_{\rm N} M - \sqrt{G_{\rm N}^2 M^2 - G_{\rm N} Q^2} < r_{\rm H} \, .
\end{gather}

Now we shall briefly refer to one of the three analytical cases referred to in Ref. \cite{ovalle2021hairy}. This case considers the saturated versions of inequalities \eqref{eq: bounding condition for Q} and \eqref{eq: bounding condition for ell}, for which the metric components \eqref{eq: line element of the GD hairy black hole} can be recast as
\begin{equation}
    e^{\nu} = e^{-\lambda} = 1 - \frac{2G_{\rm N}M}{r} \left(1 + \frac{\alpha}{2e^2}\right) + \frac{4\alpha G_{\rm N}^2 M^2}{r^2\,e^2} - \frac{\alpha G_{\rm N} M}{r} \, e^{-r/(G_{\rm N} M)} \label{eq: GD hairy event horizon case 1}\, .
\end{equation}
In this configuration, the event horizon is located precisely at $r_{\rm H1} = 2 G_{\rm N} M$, and we can rewrite it as
\begin{equation}
    r_{\rm H1} = e\,Q \,\sqrt{\frac{G_{\rm N}}{\alpha}}\, . \label{eq: GD rh1}
\end{equation}
Furthermore, defining
\begin{equation}
    \mathcal{M} = M\left(1 + \frac{\alpha}{2e^2}\right)\, ,
\end{equation}
the metric functions can be written in a more suggestive form \cite{ovalle2021hairy}:
\begin{equation}
    e^{\nu} = e^{-\lambda} = 1 - \frac{2G_{\rm N} \mathcal{M}}{r} + \frac{G_{\rm N} Q^2}{r^2} - \frac{\sqrt{\alpha G_{\rm N}} \, Q}{2r}\, e^{1 - 2\sqrt{\alpha}r/e\sqrt{G_{\rm N}} Q}\, ,
\end{equation}
that can be interpreted as a nonlinear electrodynamics. It is important to once again emphasize that the expression \eqref{eq: GD rh1} for the horizon radius comes from rewriting $r_{\rm H} = 2G_{\rm N}M$ using the saturated condition \eqref{eq: bounding condition for Q}, and there is no additional relation between $\alpha$ and $Q$. This particular case shall also be explored in a further context throughout this work. 

\begin{figure}[h!]
    \centering
    \includegraphics[width=0.8\linewidth]{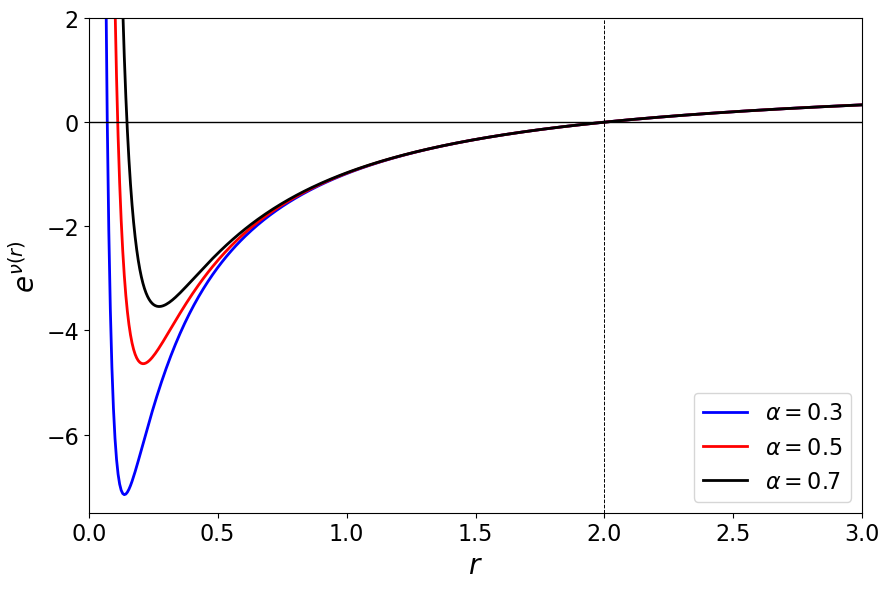}
    \caption{Behavior of the GD hairy black hole metric component \eqref{eq: GD hairy event horizon case 1} with respect to the radial coordinate $r$.}
    \label{fig:gd_plot}
\end{figure}

 Figure \ref{fig:gd_plot} shows the behavior of the metric function \eqref{eq: GD hairy event horizon case 1} with respect to the coordinate $r$. We can see that, in fact, the horizon radius is located at $r_{\rm H} = 2G_{\rm N}M$ for every $\alpha$. The hair parameter appears to affect only the inner structure of the GD hairy black hole, and we can notice that the divergence at $r \to 0$ persists. This illustrates that GD does not provide a way to regularize the black hole's geometry through the addition of hair charges.

The additional two cases identified in \cite{ovalle2021hairy} that represent analytical solutions to the horizon radii of the GD hairy black hole can also be interpreted as a nonlinear electrodynamics coupled to gravity, whose charges are $M$, $Q$, and the parameter $\alpha \ell = \ell_0$. The authors mention that the parameter $\ell_0$ is associated with gauge transformations of the seed Schwarzschild metric, and it seems to always push the horizon radii larger than the Schwarzschild radius. Because of that, a possible interpretation of such a parameter is that it measures how much the entropy of the black hole increases from its minimum Schwarzschild value $S = 4 \pi M^2$ when hair is added to the geometry \cite{ovalle2021hairy}.

\chapter{Coherent quantum GD hairy black holes}
\label{chap:coherent}

This chapter aims to address the \textit{coherent state approach to quantum black holes} \cite{casadio2016matter, casadio2022quantum, casadio2022geometry}, and how it can be implemented in the GD hairy black hole model that was developed in Chapter \ref{chap: GD}. The main objective of this approach is to provide a simple and formal implementation of the \textit{quantum N-portrait of black holes}, formulated by Dvali and Gomez in \cite{Dvali:2011aa}, to address the issue of curvature singularities through simple quantum-mechanical considerations \cite{Antonelli:2025mcv}.

We start by providing an introduction to the coherent states formalism and proceed to apply it to the GD hairy black hole metric \eqref{eq: GD hairy black hole solution}, building what we call a coherent quantum GD hairy black hole metric. We then proceed to analyze the resulting modified geometry and related results such as the effective stress-energy tensor and the Misner-Sharp mass of such a black hole. We end by investigating the geodesics of light in the coherent quantum GD hairy black hole spacetime, comparing it to a classical RN spacetime. These results have been compiled into Ref. \cite{navarro2026coherent}.

\section{An overview of the coherent states framework}

Penrose's singularity theorem states that the gravitational collapse of sufficiently compact objects leads to geodesically incomplete spacetimes if a trapping surface appears \cite{PenroseCollapse}. The consequence is that all matter eventually shrinks into a spacetime singularity of infinite density, indicating the existence of a curvature singularity \cite{Hawking:1970zqf}. Such singular behavior signals the breakdown of the classical theory of gravity and puts matter under incompatible conditions with the basic principles of quantum mechanics. This is one of the main motivations for the search for a quantum description of the gravitational interaction, which is believed to be the way of resolving the curvature singularities present in black hole spacetimes \cite{casadio2016matter}.

The resolution of the singularity problem has led to the development of many regular black hole spacetime models (see, e.g., \cite{bambi2023regular} and references therein), which are supposed to describe effective geometries that could emerge from a quantum theory of gravity \cite{Antonelli:2025mcv}. Even though such models avoid the curvature singularity at the origin, they usually contain inner Cauchy horizons. This could still be an issue, since Cauchy horizons are known to imply instabilities under perturbations \cite{Poisson:1989zz, Poisson:1990eh} via the mass-inflation phenomenon.

Among the proposals to incorporate quantum aspects into black hole physics, the so-called \emph{corpuscular picture} of gravity provides an effective description in which classical geometries emerge from an underlying quantum many-body system of gravitons \cite{Dvali:2011aa, casadio2022geometry}. The main idea of this framework is that the black hole should be composed of a large number of soft gravitons in the same quantum state, marginally bound in their own gravitational potential well, and forming a condensate at the critical point \cite{flassig2013black} whose collective behavior reproduces the classical gravitational field at macroscopic scales \cite{casadio2022geometry}. The gravitons in the condensate have a characteristic Compton--de Broglie wavelength of the order of the gravitational radius $\lambda_{\rm G} \sim R_{\rm H}$ \cite{Dvali:2011aa}, where $R_{\rm H}$ is the gravitational Schwarzschild radius given by \cite{casadio2022geometry, Casadio:2017cdv}
\begin{equation}
    R_{\rm H} = 2 G_{\rm N} M\, .
\end{equation}
The energy scale of gravitons is given by $\epsilon_{\rm G} \sim \hbar/\lambda_{\rm G}$, and assuming the black hole mass to be the sum of the energies of the individual quanta, $M \sim N_{\rm G} \epsilon_{\rm G}$, it follows that the scaling relation for the total number of gravitons is \cite{casadio2022geometry}
\begin{equation}
    N_{\rm G} \sim \frac{M^2}{m_p^2} \sim \frac{R_{\rm H}^2}{\ell_p^2}\, , \label{eq: number os gravitons}
\end{equation}
where we defined Newton's gravitational constant in terms of the Planck length $\ell_p$ and the Planck mass $m_p$ as $G_{\rm N} = \ell_p/m_p$, so that $\hbar = \ell_p m_p$. The relation obtained in \eqref{eq: number os gravitons} reproduces Bekenstein's conjecture for the horizon area quantization \cite{Bekenstein1973}, and shows the proportionality of the black hole's mass to the number $N_{\rm G}$ of soft quanta in the condensate.

It is also possible to see how the gravitational self-interaction plays a crucial role in the corpuscular picture. Consider that inside a sphere of radius $R_{\rm s}$ there is a gravitational source of mass $M$, which is composed of $N$ baryons of rest mass $\mu$, and we can say that $M = \mu N$ is the total ADM energy of the source. As these baryons fall towards each other, there is a negative Newtonian binding energy generated, given by \cite{casadio2022geometry, Casadio:2017cdv}
\begin{equation}
    U_{\rm N} \sim M \,  V_{\rm N} \sim N \, \mu \, V_{\rm N} \sim \frac{\ell _p \, M^2}{m_p \, R_{\rm s}} \, ,
\end{equation}
where $V_{\rm N}$ is the classical Newtonian potential that reads
\begin{equation}
    V_{\rm N} = -\frac{G_{\rm N} \, M}{r} \, .
\end{equation}
The potential $V_{\rm N}$ can be obtained as the expectation value of a scalar field $\hat \Phi$ over a coherent state $\ket{g}$, 
\begin{equation}
    \ev{\hat \Phi}{g} \sim V_{\rm N} \, , \label{eq: expectation value of the scalar field}
\end{equation}
whose normalization yields the graviton number \eqref{eq: number os gravitons} for any values $R_{\rm s} \gtrsim R_{\rm H}$ \cite{casadio2016matter, Casadio:2017cdv}. This correspondence provides a bridge between the quantum description of the graviton condensate and the effective classical geometry experienced at large scales. Moreover, assuming most gravitons have the same wavelength $\lambda_{\rm G}$, the binding energy of each graviton is given by \cite{casadio2022geometry}
\begin{equation}
    \epsilon_{\rm G} \sim \frac{U_{\rm N}}{N_{\rm G}} \sim - \frac{\ell_p \, m_p}{R_{\rm s}} \, ,
\end{equation}
which yields the Compton--de Broglie length $\lambda_{\rm G} \sim R_{\rm s}$. Thus, the self-interaction energy of the gravitons reproduces the positive post-Newtonian energy
\begin{equation}
    U_{\rm G G} \sim N_{\rm G} \, \epsilon_{\rm G} \, V_{\rm N}(R_{\rm s}) \sim \frac{G_{\rm N}^2 \,  M^3}{R_{\rm s}^2} \, , 
\end{equation}
and since gravitons in a black hole are marginally bound \cite{Dvali:2011aa}, that is, $U_{\rm N} + U_{\rm GG} \simeq 0$, we obtain the scaling $\lambda_{\rm G} \sim R_{\rm s} \simeq R_{\rm H}$ \cite{casadio2022geometry}.

In the framework of \emph{coherent quantum black holes}, the classical gravitational field should emerge as an effective description of the underlying quantum state of gravitons. Since in this work we are interested in a static, spherically symmetric, and asymptotically flat configuration representing a black hole, we require that the relevant quantum state of gravity reproduces the potential function $V(r)$ contained in
\begin{equation}
    ds^2 = -f(r) \; dt^2 + \frac{dr^2}{f(r)} + r^2 \; d\Omega^2\, , \label{eq: line element with f(r)}
\end{equation}
where $f(r)$ is defined as
\begin{equation}
    f(r) = 1 + 2 \, V(r) \, .
\end{equation}
The location of the horizons belong to the zeroes of $f(r)$, and within this formalism, we expect that the classical potential $V(r)$ to be described as the expectation value of a free massless scalar field $\hat \Phi$, as put in Eq. \eqref{eq: expectation value of the scalar field}, evaluated on a suitable coherent state built upon the Minkowski vacuum \cite{casadio2016matter, Casadio:2017cdv}. The scalar field $\hat \Phi$ does not represent a fundamental matter degree of freedom, but provides an effective description of the collective, non-perturbative quantum degrees of freedom underlying the classical geometry \cite{casadio2022geometry}.

Ref. \cite{casadio2022geometry} shows how to apply the \emph{coherent states} formalism to build a quantum Schwarzschild black hole, starting from a static and spherically symmetric Schwarzschild geometry in terms of the coherent state of a massless scalar field on a reference flat spacetime. In this model, the expectation value of the gravitational potential displays oscillations around the classical potential $V_{\rm N}$, whose amplitudes decrease for a shrinking matter core radius $R_{\rm s}$. The author shows that the quantum corrected geometry does not contain an inner Cauchy horizon and is consistent with an inner matter source that does not collapse to a singularity and keeps the tidal forces everywhere finite \cite{casadio2022geometry, casadio2022bound}.

Ref. \cite{Urmanov:2024qai}, the authors consider the quantum Schwarzschild black hole model of \cite{casadio2022geometry, casadio2021universe, casadio2022bound} and analyze their astrophysical observational properties. They show that the classicalization of such quantum black holes has macroscopic effects and produces distinct features in the observational properties of the object's accretion disk. Such effects may be used as a means of testing the model \cite{Urmanov:2024qai}.

The authors in \cite{casadio2022quantum} present a quantum description, within the \emph{coherent states} framework, of an electrically charged spherically symmetric black hole, where neither the central singularity nor the Cauchy horizon is realized. They use the approach employed in \cite{casadio2022geometry} for the Reissner--Nordström metric, whose potential is described by Eq. \eqref{eq:VRN_classical} (see below). In \cite{Antonelli:2025mcv}, the authors modify the quantum-corrected RN solution of \cite{casadio2022quantum} by implementing a regularization procedure presented in \cite{feng2025horizon} that removes the spurious oscillations present in the quantum-corrected geometries.

In the present work, we shall use the \emph{coherent states} framework to implement quantum corrections over the hairy GD black hole obtained in Chapter \ref{chap: GD}. Since the hairy GD black hole geometry is Reissner--Nordström-like, we follow the Refs. \cite{casadio2022quantum, Antonelli:2025mcv} closely, and apply the same regularization procedure done in \cite{Antonelli:2025mcv} for a non-hairy RN geometry to eliminate spurious oscillations. We then proceed to analyze the resulting geometry and to investigate some of the observational properties of our model.

\section{Coherent quantum GD hairy black holes}

The GD hairy black hole solution obtained in \eqref{eq: GD hairy black hole solution} configures a static, spherically symmetric, and asymptotically flat geometry, whose line element can be written as in Eq. \eqref{eq: line element with f(r)}, with $f(r) \equiv 1 + 2V(r)$. We will show that the GD hairy solution \eqref{eq: GD hairy black hole solution} represents a classical spacetime geometry that can be interpreted as the expectation value of a coherent quantum GD hairy metric operator evaluated on a suitable coherent state built upon the Minkowski vacuum \cite{casadio2016matter,Casadio:2017cdv}. 
This approach allows one to encode the gravitational field in an effective potential that appears in the metric. 

A static and spherically symmetric gravitational potential $V(r)$ can be identified with the expectation
value of a canonically normalized free massless scalar field operator
$\Phi$ evaluated over a coherent state $|\,g\,\rangle$ \cite{casadio2022geometry},
\begin{equation}
\langle\, g\, | \Phi(t,r) | \,g\, \rangle = V(r) .
\label{eq:Phi_expectation}
\end{equation}
The scalar field $\Phi$ does not represent a fundamental matter degree of freedom, but provides an effective description of the collective, non-perturbative quantum degrees of freedom underlying the classical geometry. The quantization of the scalar field can be implemented by first rescaling the dimensionless potential $V$ as
\begin{equation}
V(r)\mapsto \sqrt{\frac{m_\textsc{p}}{\ell_\textsc{p}}}\, V(r) ,
\end{equation}
so that $\Phi$ satisfies the free massless Klein--Gordon equation,
\begin{equation}
\left( -\partial_t^2 + \nabla^2 \right)\Phi(t,r) = 0,
\label{eq:KG}
\end{equation} whose complete set of solutions is given by 
$
\mathsf{u}_k(t,r) = e^{- i k t} j_0(kr),
$ 
where $j_0(kr) = \displaystyle\frac{\sin(kr)}{kr}$ is the zeroth order spherical Bessel function, 
with $k>0$.
The field operator and its conjugate momentum, respectively, read
\begin{subequations}
\begin{align}\label{gphi}
\Phi(t,r)
&=
\frac{1}{2\pi^2}\int_0^\infty {k^2 \, dk}
\sqrt{\frac{\hbar}{2k}}
\left[
 a_k \mathsf{u}_k(t,r) +  a_k^\dagger \mathsf{u}_k^*(t,r)
\right], \\
\Pi(t,r)
&=
\frac{i}{2\pi^2} \int_0^\infty {k^2 \, dk}
\sqrt{\frac{\hbar k}{2}}
\left[
 a_k \mathsf{u}_k(t,r) -  a_k^\dagger \mathsf{u}_k^*(t,r)
\right],
\end{align}
\end{subequations}
where the creation and annihilation operators satisfy
\begin{equation}
[a_k ,  a_p^\dagger] = \frac{2\pi^2}{k^2} \delta(k-p) \, .
\end{equation}
Classical field configurations are reproduced by coherent states $|\,g\,\rangle$
defined as eigenstates of the annihilation operators,
\begin{equation}\label{gkk}
 a_k |\,g\,\rangle = g_k e^{ikt} |\,g\,\rangle,
\end{equation}
removing explicit time
dependence on the expectation value, for static potentials.
Writing the Fourier--Bessel decomposition
\begin{equation}
V(r)
=
\frac{1}{2\pi^2}\int_0^\infty k^2 
\tilde V(k)\, j_0(kr)\, dk  ,
\label{eq:VBessel}
\end{equation}
one finds in Eq. (\ref{gkk})
\begin{equation}
g_k
=
\sqrt{\frac{k}{2}}\,
\frac{\tilde V(k)}{\ell_\textsc{p}} .
\label{eq:gk}
\end{equation}
The coherent state then reads
\begin{equation}
|\,g\,\rangle
=
\frac{e^{-N_\textsc{g}/2}}{2\pi^2}
\exp\!\left[
\int_0^\infty {k^2 }
g_k \, dk a_k^\dagger\,
\right]
|0\rangle ,
\end{equation}
with the total occupation number
\begin{equation}
N_\textsc{g}
=
\frac{1}{2\pi^2}\int_0^\infty k^2 \,g_k^2\, dk .
\label{eq:NG}
\end{equation}
When applied to the RN geometry with $\alpha=0$ in the metric \eqref{eq: GD hairy black hole solution}, the classical potential cannot be exactly reproduced by a normalizable coherent state due to ultraviolet (UV) divergences associated with high-momentum modes \cite{casadio2022quantum}. This obstruction is resolved by introducing a finite smearing scale $R_{\rm s}$, interpreted as the size of the quantum core, and implementing a Gaussian regulator. The resulting quantum-corrected GD hairy potential remains asymptotically RN at large distances while yielding a regular geometry at short scales, providing a consistent effective description of charged black holes within the coherent-state formalism \cite{Antonelli:2025mcv}.

The scalar field $\Phi$ in Eq.~(\ref{gphi}) effectively describes the quantum constituents that make classical geometry emerge. For the RN geometry, the classical gravitational potential reads
\begin{equation}
V_\textsc{rn}(r)
= -\frac{G_\textsc{n} M}{r} + \frac{G_\textsc{n} Q^2}{2r^2},
\label{eq:VRN_classical}
\end{equation}
where $M$ and $Q$ denote the ADM mass and electric charge. Within the coherent-state setup, the potential (\ref{eq:VRN_classical}) cannot be exactly reproduced by a normalizable coherent state of a free massless scalar field due to UV divergences in the occupation number from arbitrarily large-momentum modes \cite{casadio2016matter,Casadio:2017cdv}. In particular, the $r^{-2}$ term yields a slow decay of the Fourier--Bessel transform at large $k$, making the total occupation number divergent and the coherent state non-normalizable \cite{casadio2022quantum}.

To cure this issue, one introduces a finite smearing scale $R_{\rm s}$, interpreted as the characteristic size of the quantum core, and adopts a Gaussian regulator rather than a sharp UV cutoff to avoid spurious oscillations in position space. This smoothly suppresses high-momentum modes while preserving the large-distance behavior of the classical solution. For a spherically symmetric configuration, the Gaussian-regularized quantum expectation value of the potential reads
\begin{equation}
V_\textsc{rn}^{q}(r)
= \frac1{2\pi^2}\int_0^\infty {k^2}\,
\tilde V_\textsc{rn}(k)\,
e^{-k^2 R_{\rm s}^2/4}\,
j_0(kr)\,dk,
\label{eq:VRNq_def}
\end{equation}
where the Fourier--Bessel transform of the classical RN potential \eqref{eq:VRN_classical} is given by 
\begin{equation}
\tilde V_\textsc{rn}(k)
= -\frac{4\pi G_\textsc{n} M}{k^2}
+ \frac{\pi^2 G_\textsc{n} Q^2}{k}.
\label{eq:VRN_FT}
\end{equation}
The Gaussian factor $e^{-k^2 R_{\rm s}^2/4}$ in Eq. \eqref{eq:VRNq_def} suppresses large-momentum modes, implementing a minimal-length smearing of width $R_{\rm s}$ in position space. Physically, this replaces point-like mass and charge distributions with Gaussian profiles, removing the UV modes responsible for the classical curvature singularity.

The Gaussian regulator should not be interpreted as an ad hoc regularization prescription, but rather as the momentum-space representation of the underlying coherent graviton state. In the coherent-state framework, the classical gravitational field is reconstructed as the expectation value of a field operator evaluated over a macroscopic condensate of soft gravitons. Consequently, the resulting effective potential is determined by the momentum-space profile of the coherent state itself. Within the corpuscular picture of black holes, the geometry is generated by a bound state containing a large number of weakly interacting gravitons whose collective wavefunction possesses a finite spatial extent. Since such a condensate cannot be localized with arbitrary precision, the source is intrinsically delocalized below a characteristic length scale determined by the finite occupation number $N$, leading to an unavoidable momentum uncertainty. The Gaussian profile naturally encodes this physical dispersion and provides the simplest minimal-uncertainty distribution compatible with a normalizable coherent state. As a result, UV modes are smoothly suppressed due to the finite resolution of the quantum state, rather than by the introduction of an external cutoff.

From a phenomenological perspective, the smearing scale $R_{\rm s}$ can be interpreted as the effective size of the quantum core of the black hole, determined by the collective binding and coherence properties of the graviton condensate. It plays a role analogous to a coherence length, below which the classical notion of spacetime as a sharply localized geometry ceases to be meaningful. In this sense, the Gaussian profile reflects the loss of localizability of spacetime events at scales comparable to the characteristic wavelength distribution of the constituent gravitons. The regularity of the geometry at short distances therefore emerges as a direct consequence of the underlying quantum state of the gravitational field. Thus, the Gaussian smearing in Eq.~(\ref{eq:VRNq_def}) should be viewed as the effective momentum-space profile of the graviton condensate and as a manifestation of the intrinsic nonlocality associated with the coherent quantum state, rather than as an externally imposed regularization prescription.

In addition, in the coherent-state framework, the classical gravitational field is reconstructed as the expectation value of a field operator over a macroscopic graviton condensate, whose momentum-space profile determines the resulting effective potential. In this sense, the smearing function should be understood as encoding the wavepacket structure of the underlying coherent state rather than being an external assumption. The Gaussian profile adopted in this work corresponds to a minimal-uncertainty,  UV-regular distribution, consistent with previous implementations of coherent-state black hole geometries. It ensures a well-defined occupation number and provides a smooth interpolation between the classical regime and the quantum-corrected core.

Computing the integral (\ref{eq:VRNq_def}) yields
\begin{equation}
V_\textsc{rn}^{q}(r)
= -\frac{G_\textsc{n} M}{r}\,
\erf\!\left(\frac{r}{R_{\rm s}}\right)
+ \frac{G_\textsc{n} Q^2}{r\,R_{\rm s}}\,
\F\!\left(\frac{r}{R_{\rm s}}\right),
\label{eq:VRNq_final}
\end{equation}
where $\erf(x)$ is the error function and
$\displaystyle \F(x)=e^{-x^2}\!\int_0^x e^{t^2}dt$ is the Dawson function.
The Gaussian smearing modifies only the short-distance sector, while
leaving the IR behavior intact. For $r\gg R_{\rm s}$,  the classical RN potential can be recovered.
On the other hand, near the origin, one can expand Eq. (\ref{eq:VRNq_final}), yielding 
\begin{equation}
V_\textsc{rn}^{q}(r)
=
-\frac{2G_\textsc{n}M}{\sqrt{\pi}R_{\rm s}}
+\frac{G_\textsc{n}Q^2}{R_{\rm s}^2}
+\mathcal{O}(r^2).
\end{equation}
The singular $r^{-1}$ and $r^{-2}$ behaviors are therefore replaced by a
finite constant core, implying that the effective gravitational field
vanishes linearly as $r\to0$. The central RN geometry is thus regular,
with curvature invariants remaining finite, and the classical
RN singularity is resolved by the Gaussian smearing \cite{Antonelli:2025mcv}. 
Introducing the definitions 
\begin{equation}
R_{\rm M} \equiv 2G_\textsc{n}M,
\qquad
R_{\rm Q} \equiv \sqrt{G_\textsc{n}}\,Q,
\end{equation}
the quantum-corrected RN metric function becomes \cite{Antonelli:2025mcv}
\begin{equation}
f(r)
= 1
- \frac{R_{\rm M}}{r}\,
\erf\!\left(\frac{r}{R_{\rm s}}\right)
+ \frac{2R_{\rm Q}^2}{r \, R_{}s}\,
\F\!\left(\frac{r}{R_{\rm s}}\right).
\label{eq:f_RN_quantum}
\end{equation}
In Section \ref{sec: A.1} of Appendix \ref{Appendix_A}, we show the detailed procedure for obtaining the quantum-corrected regularized RN potential \eqref{eq:f_RN_quantum}. Expanding around the origin, one finds
\begin{equation}
f(r)
=
1
-\frac{2R_{\rm M}}{\sqrt{\pi}R_{\rm s}}
+\frac{2R_{\rm Q}^2}{R_{\rm s}^2}
+\mathcal{O}(r^2),
\end{equation}
so that $\displaystyle\lim_{r\to0} f(r)$ is finite and the quantum RN spacetime is
regular at the origin. The Gaussian width $R_{\rm s}$ acts moreover as a fundamental scale controlling the transition between
a classical exterior geometry and a nonsingular quantum core. Now let us consider the GD hairy black hole solution \eqref{eq: GD hairy black hole solution}, whose potential can be split as the sum of an RN part and a hairy component, as 
\begin{equation}
V(r)=V_\textsc{rn}(r)+V_{\rm H}(r), \label{eq: sum of both potentials}
\end{equation}
with
\begin{equation}
V_{\rm H}(r)
=-\frac{\alpha G_\textsc{n}}{2r}
\left(
M e^{-r/(G_\textsc{n}M)}+\ell
\right). \label{eq: GD hairy potential}
\end{equation}
The exponential term introduces a Yukawa-type correction
characterized by the scale $G_\textsc{n}M$, while the parameter
$\ell$ renormalizes the effective mass, as given in the classical GD hairy metric \eqref{eq: GD hairy black hole solution}. Classically, these terms alter the near-horizon structure but retain the short-distance divergence. 

The quantum deformation of the GD hairy black hole is implemented within the coherent-state framework by modeling the gravitational source as a finite-width graviton condensate. In practice, this amounts to replacing the classical point-source mass distribution with a Gaussian-smeared profile characterized by a minimal length scale, which encodes leading finite-$N$ effects of the underlying quantum state. 
The GD deformation sector is then consistently incorporated at the level of the metric function, ensuring that both the standard gravitational contributions and the additional hair terms are modified by the same smearing prescription. This procedure yields a quantum-corrected GD hairy geometry that reduces to the classical solution in the limit when the finite smearing scale,  interpreted as the size of the quantum core, goes to zero, while remaining regular at the origin due to the nonlocal structure induced by the coherent-state construction.

Applying the Gaussian regularization to the quantum hairy part of the potential yields 
\begin{align}
 V_{\rm H}^{\rm q} (r) = \frac{\alpha R_{\rm M}}{8r} e^{R_{\rm s}^2/R_{\rm M}^2} &\left[e^{2r/R_{\rm M}} \, \operatorname{erfc}\left(\frac{R_{\rm s}}{R_{\rm M}} + \frac{r}{R_{\rm s}}\right) - e^{-2r/R_{\rm M}} \, \operatorname{erfc}\left(\frac{R_{\rm s}}{R_{\rm M}} - \frac{r}{R_{\rm s}}\right)\right]\nonumber \\
    &- \frac{\alpha G_{\rm N} \ell}{2r} \, \operatorname{erf} \left(\frac{r}{R_{\rm s}}\right),
\label{eq:VHq_final}
\end{align}
which remains finite as $r\to0$, ensuring that the additional GD hair does not reintroduce a curvature singularity. The detailed calculations for obtaining the quantum-corrected regularized potential $V^{\rm q}_{\rm H}$ shown in \eqref{eq:VHq_final} can be found in Section \ref{sec: A.2} of Appendix \ref{Appendix_A}. The complete quantum-corrected GD hairy potential can be expressed as 
\begin{equation}\label{mf0}
V_\textsc{gdh}^{q}(r)
= V_\textsc{rn}^{q}(r) + V_{\rm H}^{q}(r),
\end{equation}
and the metric function \eqref{eq: GD hairy black hole solution} takes the form
\begin{equation}
f(r)=1+2V_\textsc{gdh}^{q}(r).
\label{mf}
\end{equation}
For $\alpha\to0$, the quantum RN geometry can be recovered.
For a nonvanishing hairy parameter $\alpha$, the regular quantum core persists.
The Gaussian smearing simultaneously resolves the central singularity and regularizes the additional hair contributions, without modifying the asymptotic RN behavior.

\begin{figure}[h!]
    \includegraphics[width=0.48\linewidth]{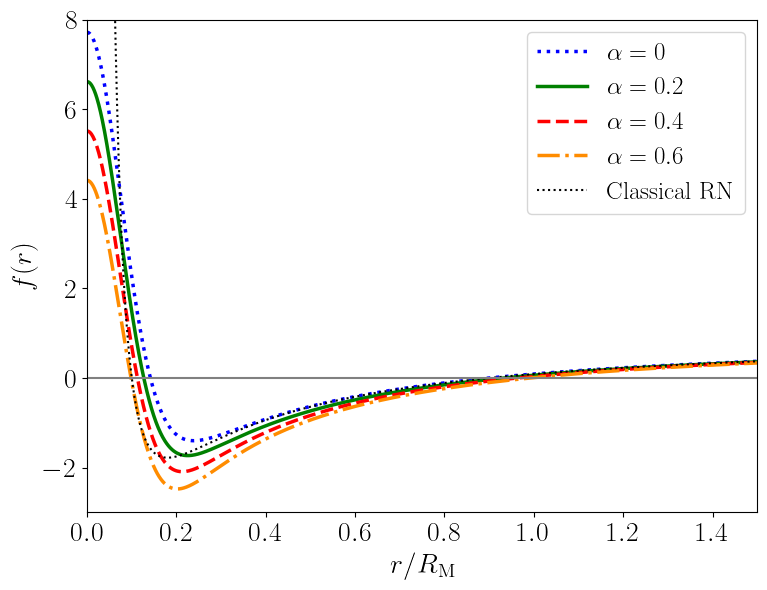}
    \includegraphics[width=0.48\linewidth]{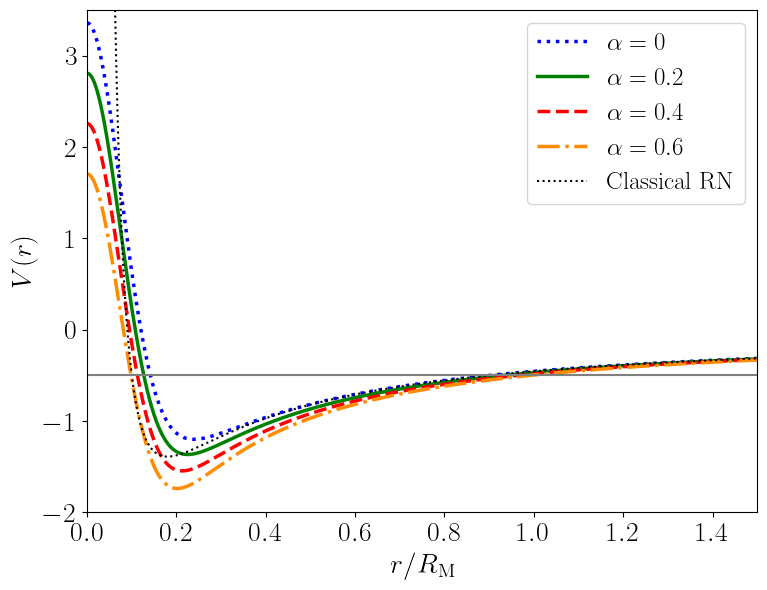}
    \caption{\small Metric function $f(r)$ (left) and potential function $V_\textsc{gdh}(r)$ (right) for the coherent quantum GD hairy black hole, with $R_{\rm s}/R_{\rm M} = 0.1$ and $R_{\rm Q}/R_{\rm M} = 0.3$.}
    \label{fig: metric and potential functions for RS=0.05 and RQ=0.1}
\end{figure}

\begin{figure}[h!]    \includegraphics[width=0.48\linewidth]{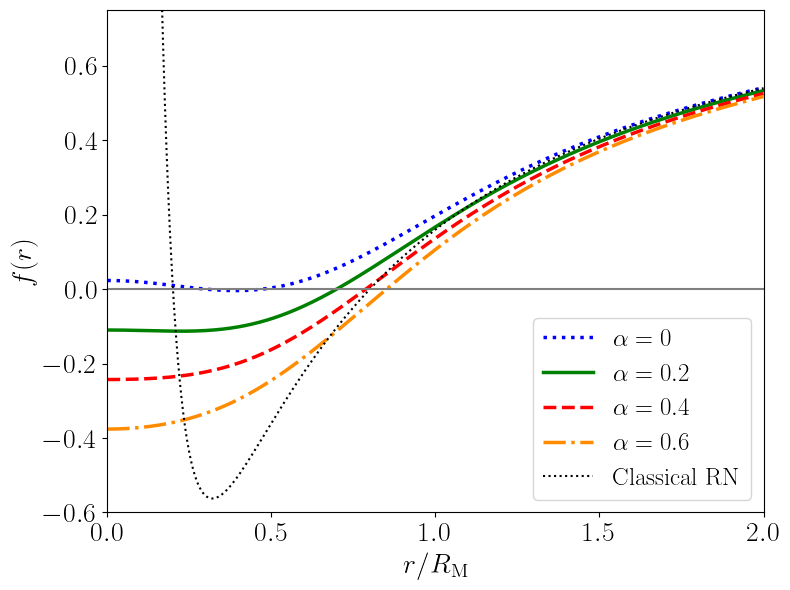}
    \includegraphics[width=0.48\linewidth]{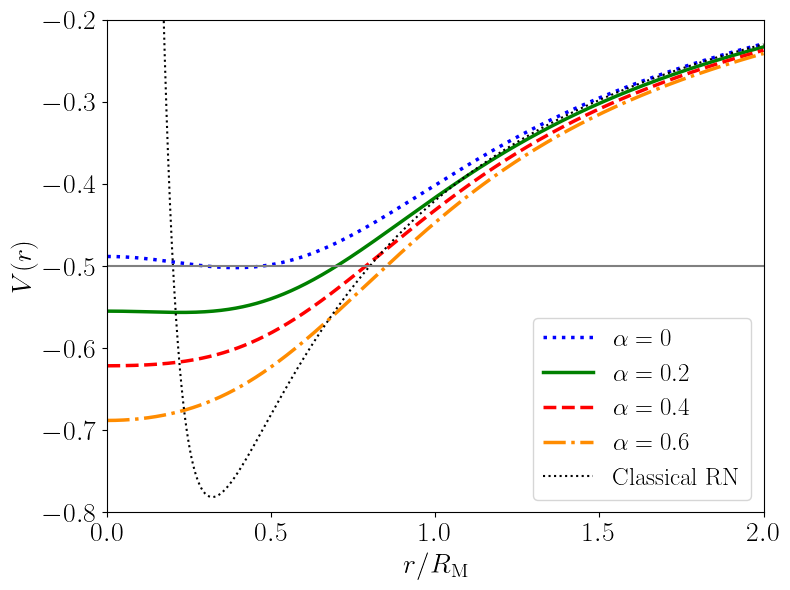}
    \caption{\small Metric function (left) and potential function (right) for the coherent quantum GD hairy black hole, with $R_{\rm s}/R_{\rm M} = 0.5$ and $R_{\rm Q}/R_{\rm M} = 0.4$.}
    \label{fig: metric and potential functions for RS=0.5 and RQ=0.4}
\end{figure}

Figs. \ref{fig: metric and potential functions for RS=0.05 and RQ=0.1} and  \ref{fig: metric and potential functions for RS=0.5 and RQ=0.4} present the radial profile of the coherent quantum GD metric function $f(r)$ and their corresponding potential $V^q_\textsc{gdh}(r)$ for different values of the hairy parameter $\alpha$ and representative choices of $R_{\rm s}/R_{\rm M}$ and $R_{\rm Q}/R_{\rm M}$. For both cases depicted, we can see that the metric functions $f(r)$, as well as the associated potential $V(r)$, remain finite at $r=0$ in contrast with the representative Classical RN case. This is a consequence of the quantum regularization procedure that introduces the quantum core of finite size $R_{\rm s}$, and it is independent of the hairy charge $\alpha$, as can be seen by the blue dotted lines in Figs \ref{fig: metric and potential functions for RS=0.05 and RQ=0.1} and \ref{fig: metric and potential functions for RS=0.5 and RQ=0.4}, which represent the purely quantum-corrected hairless geometry. As for the $\alpha \neq 0$ configurations, when $\alpha$ increases, the value of $f(r)$ in the inner region decreases. For the $R_{\rm s}/R_{\rm M} = 0.1$ and $R_{\rm Q}/R_{\rm M} = 0.3$ configuration (Fig. \ref{fig: metric and potential functions for RS=0.05 and RQ=0.1}), the qualitative decay pattern at small $r/R_{\rm M}$ is preserved, while for the $R_{\rm s}/R_{\rm M} = 0.5$ and $R_{\rm Q}/R_{\rm M} = 0.4$ configuration (Fig. \ref{fig: metric and potential functions for RS=0.5 and RQ=0.4}), the $f(r)$ behavior in the inner region is significantly altered in comparison with the classical configuration. This shows that the introduction of the quantum core and the hair charges can provide physically meaningful modifications to the black hole geometry. In all cases, the solutions converge to a common asymptotic behavior at large radii, indicating that variations in $\alpha$, $R_{\rm s}$, and $R_{\rm Q}$ predominantly affect the near-core structure of the geometry, while the classical GR solutions are recovered for larger $r$.

A more illustrative view of our results is depicted in Fig. \ref{fig:f(r, alpha)}, for some values of $R_{\rm s}/R_{\rm M}$ and $R_{\rm Q}/R_{\rm M}$.
\begin{figure}[h!]
    \centering
    % --- PRIMEIRA LINHA ---
    % Note que aqui usamos o comando \subfigure e não um ambiente
    \subfigure[$\;\;R_{\rm s}/R_{\rm M} = 0.2$ and $R_{\rm Q}/R_{\rm M}=0.4.$]{
        \includegraphics[width=0.45\textwidth]{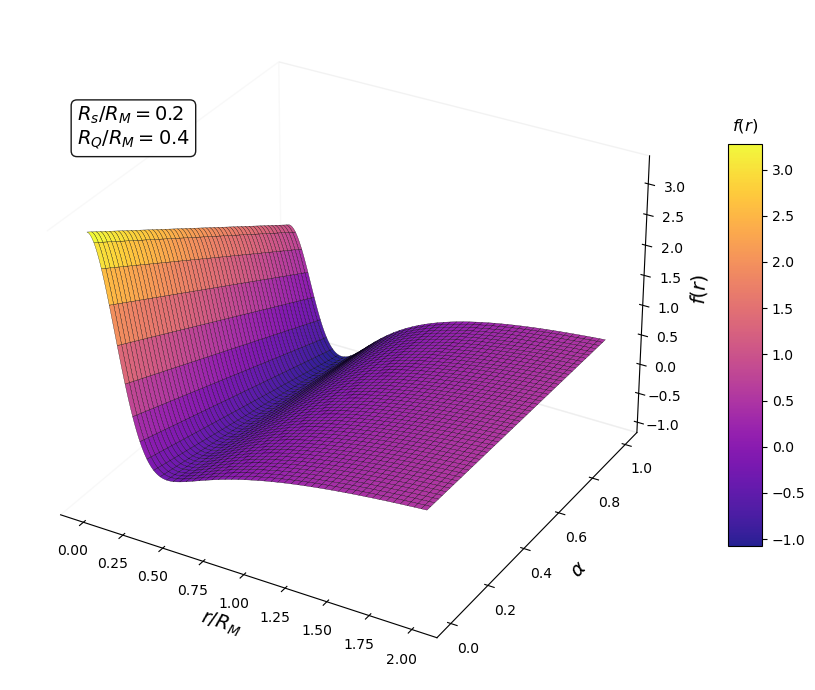}
        \label{fig:a0.2}
    }
    \hfill
    \subfigure[$\;\;R_{\rm s}/R_{\rm M} = 0.3$ and $R_{\rm Q}/R_{\rm M}=0.45.$]{
        \includegraphics[width=0.45\textwidth]{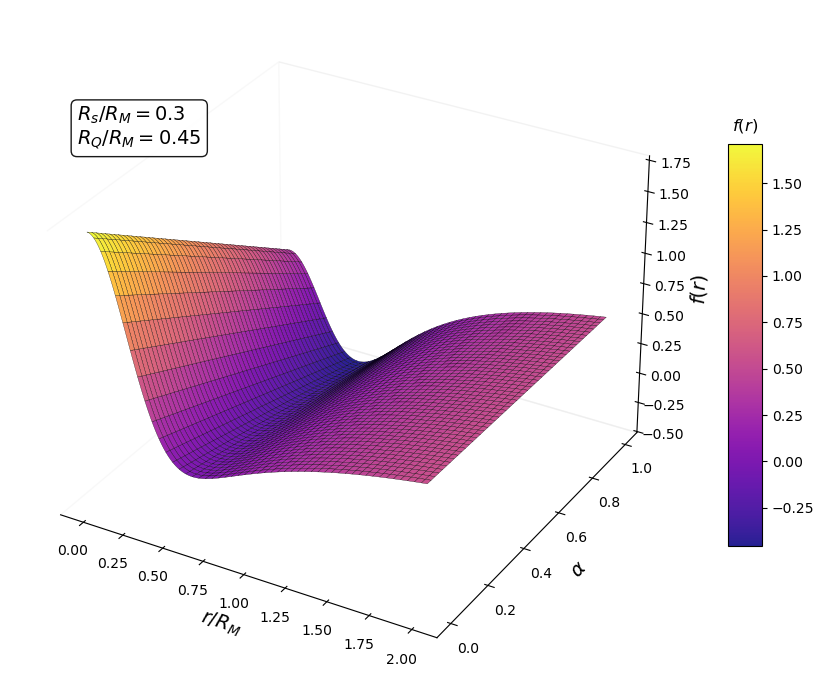}
        \label{fig:a0.3}
    }
    
    \vspace{0.5cm} % Espaço entre as linhas
    
    % --- SEGUNDA LINHA ---
    \subfigure[$\;\;R_{\rm s}/R_{\rm M} = 0.5$ and $R_{\rm Q}/R_{\rm M}=0.1.$]{
        \includegraphics[width=0.45\textwidth]{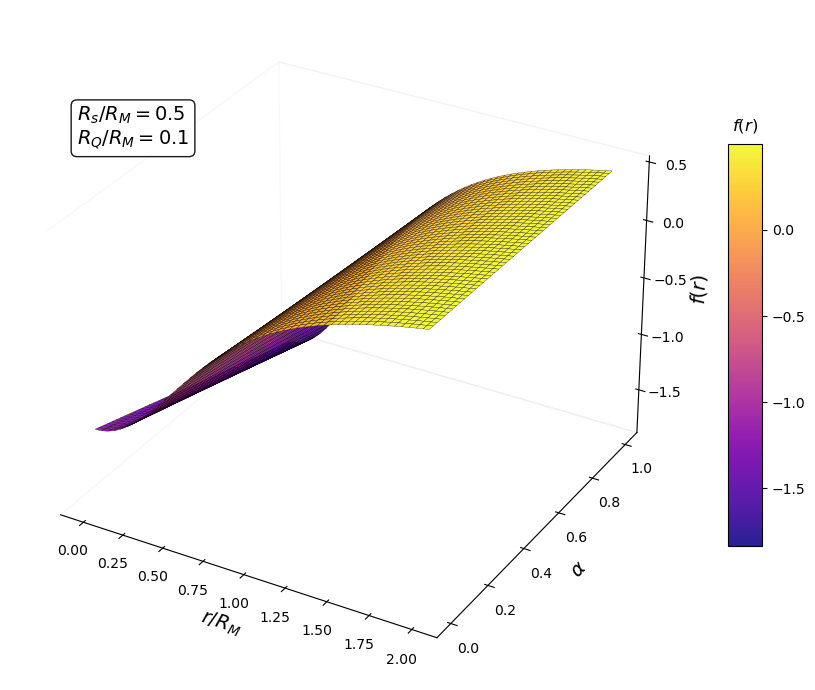}
        \label{fig:a0.5}
    }
    \hfill
    \subfigure[$\;\;R_{\rm s}/R_{\rm M} = 0.7$ and $R_{\rm Q}/R_{\rm M}=0.5.$]{
        \includegraphics[width=0.45\textwidth]{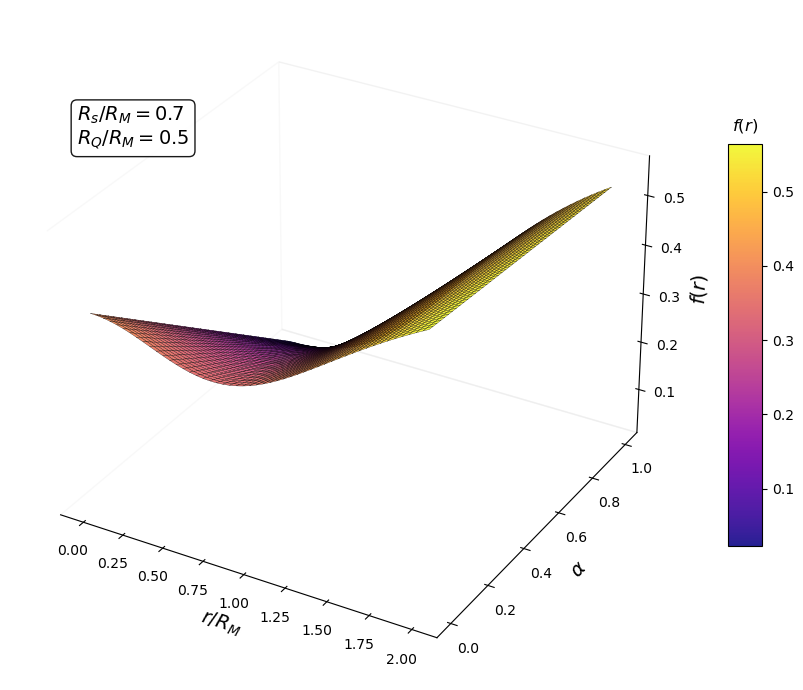}
        \label{fig:a0.7}
    }
    
    \caption{\small Metric function $f(r, \alpha)$ for different values of the ratios $R_{\rm s}/R_{\rm M}$ and $R_{\rm Q}/R_{\rm M}$.}
    \label{fig:f(r, alpha)}
\end{figure}
Fig. \ref{fig:f(r, alpha)} shows the three-dimensional profile of the the coherent quantum GD hairy metric function  $f(r,\alpha)$ as a function of the radial coordinate and the hairy parameter, for different choices of the ratios $R_{\rm s}/R_{\rm M}$ and $R_{\rm Q}/R_{\rm M}$. For the parameter sets shown in panels (a) and (b), the metric function exhibits a pronounced non-monotonic radial profile, characterized by a sharp decrease in the inner core region followed by a smooth increase towards an asymptotic value far from the core. The panels (c) and (d), as the parameters vary, reveal a qualitative transition to smoother and predominantly monotonic profiles for the metric function, as well as lower values of $f(r, \alpha)$ in comparison with the other two panels. In all four panels, the metric function exhibits a milder dependence on the hairy parameter $\alpha$, indicating that the near-core structure of the solution is primarily controlled by the combined effect of $R_{\rm s}$ and $R_{\rm Q}$.

For completeness, let us regard the coherent quantum GD hairy metric \eqref {eq: line element with f(r)}, whose components (\ref{mf}) 
are associated with the potential (\ref{mf0}) as 
\begin{align}
    V_\textsc{gdh}^{q}(r)
    =&
    -\frac{R_{\rm M}}{2r}
    \erf\!\left(\frac{r}{R_{\rm s}}\right)
    +\frac{R_{\rm Q}^2}{rR_{\rm s}}
    \F\!\left(\frac{r}{R_{\rm s}}\right) \!-\!\frac{\alpha G_\textsc{n}\ell}{2r}
    \erf\!\left(\frac{r}{R_{\rm s}}\right)
   \nonumber\\&+\frac{\alpha}{8r} R_{\rm M}e^{R_{\rm s}^2/R_{\rm M}^2}
    \left[
    e^{2r/R_{\rm M}}
    \erfc\!\left(\frac{R_{\rm s}}{R_{\rm M}}\!+\!\frac{r}{R_{\rm s}}\right)
    \!-\!e^{-2r/R_{\rm M}}
    \erfc\!\left(\frac{R_{\rm s}}{R_{\rm M}}\!-\!\frac{r}{R_{\rm s}}\right)
    \right].
\end{align}
Since the event horizon  $\mathring{r}$ is determined by the equation $f(\mathring{r})=0$, the coherent quantum GD hairy black hole metric (\ref{mf}) makes it correspond to 
\begin{equation}
    V_\textsc{gdh}^{q}(\mathring{r}_\pm)=-\frac{1}{2}\, ,
\end{equation}
whose solutions are not algebraic. Nevertheless, the qualitative structure of horizons can be inferred from the behavior of the potential. First,   $\displaystyle\lim_{r\to\infty}\erf(r/R_{\rm s})=1$ and the exponentially suppressed erfc terms vanish in this limit, yielding 
\begin{equation}
    \lim_{r\to\infty}V_\textsc{gdh}^{q}(r)=0\, .
\end{equation}
Hence, the coherent quantum GD hairy spacetime remains asymptotically flat. Depending on the combination of parameters $(R_{\rm M}, R_{\rm Q}, R_{\rm s}, \alpha)$, three scenarios arise. The first one comprises two distinct horizons (non-extremal), the second possibility regards a degenerate horizon (extremal or multiplicity-two solution), and the third case lacks an event horizon, in which case the singularity is naked in the classical sense, although resolved in the quantum-mechanical setup.

Near the origin, the Gaussian regularization and the quantum hair smooth the classical singularity, with 
\begin{equation}
    \lim_{r\to0^+}V_\textsc{gdh}^{q}(r)
    = \frac{R_{\rm Q}^2}{R_{\rm s}^2}
    - \frac{R_{\rm M}}{\sqrt{\pi}R_{\rm s}}-
    \frac{\alpha}{2} \left[\frac{R_{\rm M}}{\sqrt{\pi} R_{\rm s}} \left(\frac{2 G_{\textsc{n}}\ell}{R_{\rm M}}+1\right)
    - e^{R_{\rm s}^2/R_{\rm M}^2}\erfc\!\left(\frac{R_{\rm s}}{R_{\rm M}}\right)\right].\label{rto0}
\end{equation}

Physically, this limit quantifies the strength of the quantum core and the hair near the origin. The classical ${r^{-1}}$ divergence is replaced by a finite value determined by $R_{\rm s}$ and $\alpha$, reflecting the resolution of the central singularity. If this central value reaches $-1/2$, a horizon emerges at or near the core. Otherwise, the quantum GD  hairy geometry may be horizonless, representing a compact quantum object where the would-be singularity is softened. The competition between the mass, charge, quantum core size, and hair amplitude $\alpha$ thus dictates the causal structure of the coherent quantum GD hairy spacetime, specifying how quantum effects and the additional GD source alter horizon formation and the inner geometry relative to classical RN black holes.

\section{Effective source in the coherent quantum GD hairy solution}\label{sec:effective_source}

The quantum-corrected GD hairy black hole metric (\ref{mf}) can be written as
\begin{equation}
    f(r) = f^{(q)}(r) + f^{(H)}(r),
    \label{eq: quantum + hairy metric}
\end{equation}
where
\begin{equation}\label{qp}
    f^{(q)}(r) =
    1
    - \frac{R_{\rm M}}{r}\,
    \erf\!\left(\frac{r}{R_{\rm s}}\right)
    + \frac{R_{\rm Q}^{2}}{r^{2}}\,
    \frac{2r}{R_{\rm s}}\,
    \F\!\left(\frac{r}{R_{\rm s}}\right),
\end{equation}
represents the Gaussian-regularized quantum correction to the
RN geometry \cite{Antonelli:2025mcv}, while the GD hairy contribution reads
\begin{align}\label{hp}
f^{H}(r)
&=
\frac{\alpha R_{\rm M} e^{R_{\rm s}^2/R_{\rm M}^2}}{4r}
\Bigg[
e^{2r/R_{\rm M}}
\erfc\!\left(\frac{R_{\rm s}}{R_{\rm M}} + \frac{r}{R_{\rm s}}\right)
-
e^{-2r/R_{\rm M}}
\erfc\!\left(\frac{R_{\rm s}}{R_{\rm M}} - \frac{r}{R_{\rm s}}\right)
\Bigg]
\nonumber\\
&\quad
- \frac{\alpha G_\textsc{n}\ell}{r}
\erf\!\left(\frac{r}{R_{\rm s}}\right).
\end{align}
The coherent quantum GD hairy metric function \eqref{eq: quantum + hairy metric} does not correspond to any known vacuum solution of the Einstein field equations. Nevertheless, the presence of the quantum core scale $R_{\rm s}$ suggests that the coherent quantum GD hairy geometry
is sourced by an effective matter distribution describing a
quantum-corrected extended object rather than a point singularity.
It is therefore natural to reconstruct the stress-energy tensor
directly from the Einstein field equations,
\begin{equation}\label{tmunu1}
    T^\mu_{\ \nu}
    =
    \frac{1}{8\pi G_\textsc{n}}
    \left(R^\mu_{\ \nu}-\frac12 Rg^\mu_{\ \nu}\right)
    =
    \mathrm{diag}(T^0_{\phantom{0}0}, T^1_{\phantom{1}1}, T^2_{\phantom{2}2}, T^3_{\phantom{3}3}),
\end{equation}
in terms of the energy-momentum tensor components that usually correspond to the observables of energy density, radial pressure, and tangential pressure associated with the coherent quantum GD hairy black hole metric
(\ref{eq: quantum + hairy metric}). Rather than identifying these components directly with the physical observables of energy density and pressures, we shall refer to them simply as the diagonal components of the stress-energy tensor, as done in Eq. \eqref{tmunu1}. This distinction is necessary because the physical interpretation of these quantities depends on the choice of observer, and the usual identification of the diagonal components with energy density and pressures relies on a static orthonormal frame, which cannot be defined inside the event horizon. Using the lower bound condition over the hairy parameter $\ell = M/e^2$, defined in Eq. \eqref{eq: bounding condition for ell}, these quantities read
\begin{align}
    T^0_{\phantom{0}0}(r) &= -T^1_{\phantom{1}1}(r)
    = \frac{1 - f(r) - r f'(r)}{8 \pi G_\textsc{n} r^2}\nonumber\\[8pt]
    &= \rho_{\rm M} \,\frac{R_{\rm s}^2}{r^2} \, e^{-r^2/R_{\rm s}^2} \left[1 + \frac{\alpha}{2} \left(1 + \frac{1}{e^2}\right)\right] - 2 \rho_Q(r) \frac{r^2}{R_{\rm s}^2} \left(1 - \frac{2r}{R_{\rm s}} \operatorname{F}\left(\frac{r}{R_{\rm s}}\right)\right) \nonumber \\[8pt]
    &\;\;\;\;\; - \frac{\alpha \, e^{R_{\rm s}^2/R_{\rm M}^2}}{16 \pi \, G_{\textsc{n}} \, r^2} \left[e^{2r/R_{\rm M}} \operatorname{erfc}\left(\frac{R_{\rm s}}{R_{\rm M} } + \frac{r}{R_{\rm s}}\right) + e^{-2r/R_{\rm M}} \operatorname{erfc}\left(\frac{R_{\rm s}}{R_{\rm M} } - \frac{r}{R_{\rm s}}\right)\right],
    \label{eq: total energy density}
\end{align}
where
\begin{equation}
    \rho_M \equiv \frac{M}{2 \pi^{3/2} R_{\rm s}^3}\, ,
    \qquad
    \rho_Q(r) \equiv \frac{Q^2}{8 \pi r^4}\,. \label{eq: mass and charge densities}
\end{equation} 
The relation $T^0_{\phantom{0}0}=-T^1_{\phantom{1}1}$ implies that the effective source reconstructed from Einstein's equations possesses a radial equation-of-state parameter
\begin{equation}
\omega_r \equiv \frac{T^1_{\phantom{1}1}}{T^0_{\phantom{0}0}}=-1\, .
\end{equation}
This vacuum-like behavior is a characteristic feature of several regular black hole geometries and is often associated with the emergence of an effective de Sitter core at short distances. In the present framework, however, it does not arise from the introduction of an additional matter sector. Instead, it follows directly from the coherent-state description of the gravitational field and from the Gaussian smearing encoded by the scale $R_{\rm s}$. The suppression of high-momentum modes softens the  UV  concentration of energy that would otherwise generate the classical central singularity, replacing it with an extended quantum core. 
The corresponding negative radial component provides an effective repulsive contribution in the deep interior, counterbalancing the gravitational attraction that drives the classical collapse toward divergent curvature. As a result, the central region behaves as an anisotropic quantum vacuum whose properties are determined by the coherent-state structure of the geometry. This interpretation is further supported by the fact that, when the regularity condition \eqref{eq30} is satisfied, both the curvature invariants and the time component $T^0_{\phantom{0}0}$ remain finite at the origin. Therefore, the regular core may be viewed as a self-consistent manifestation of the underlying quantum gravitational condensate encoded in the coherent-state formalism rather than as the consequence of an externally prescribed exotic matter source.

The first term on the right-hand side of Eq. (\ref{eq: total energy density}) corresponds to a Gaussian mass distribution of width $R_{\rm s}$, the second one reproduces the regularized electromagnetic contribution, and the remaining terms encode the nontrivial hairy corrections. The Gaussian factor ensures that the mass density is exponentially suppressed at large distances and finite at the origin, while the charge contribution is softened relative to the classical $r^{-4}$ behavior due to the Dawson function term. The hairy parameter $\alpha$ controls the strength of deviations from the pure coherent quantum RN core.

Besides, the angular component $T^2_{\phantom{2}2}$ takes the form
\begin{align}
    T^2_{\phantom{2}2}(r) &=
    \frac{2 f'(r) + r f''(r)}{16 \pi G_\textsc{n} r}\nonumber\\[8pt]
    &=
    \rho_{\rm M} \, e^{-r^2/R_{\rm s}^2} \left[1 + \frac{\alpha}{2} \left(1 + \frac{1}{e^2}\right)\right] - 2 \rho_{\rm Q}(r)\frac{r^5}{R_{\rm s}^5} \left[\frac{R_{\rm s}}{r} - \left(2 - \frac{R_{\rm s}^2}{r^2}\right) \operatorname{F}\left(\frac{r}{R_{\rm s}}\right)\right] \nonumber \\[8pt]
    &+ \frac{\alpha \, e^{R_{\rm s}^2/R_{\rm M}^2}}{16 \pi \, G_{\textsc{n}}\, R_{\rm M} \, r} \left[e^{2r/R_{\rm M}} \operatorname{erfc}\left(\frac{R_{\rm s}}{R_{\rm M} } + \frac{r}{R_{\rm s}}\right) - e^{-2r/R_{\rm M}} \operatorname{erfc}\left(\frac{R_{\rm s}}{R_{\rm M} } - \frac{r}{R_{\rm s}}\right)\right].
    \label{eq: total tangential pressure}
\end{align}
Conversely to the classical RN case, all components of the
effective stress-energy tensor \eqref{tmunu1} remain finite as $r \to 0$.
In particular, the corresponding angular component \eqref{eq: total tangential pressure} approaches a constant
value at the origin, evincing the presence of a regular
anisotropic fluid core rather than a curvature singularity.
The difference between $T^1_{\phantom{1}1}$ and $T^2_{\phantom{2}2}$
in Eqs. \eqref{eq: total energy density} and \eqref{eq: total tangential pressure} encodes the intrinsic anisotropy induced by the combined
quantum smearing and hair contributions.
The quantum-corrected GD hairy solution  may therefore be interpreted as sourced by
a self-gravitating anisotropic quantum fluid whose characteristic
length scale is set by $R_{\rm s}$ and whose deviations from the quantum RN case are governed by the hairy parameter $\alpha$.

\begin{figure}[h!]
    \includegraphics[scale=0.45]{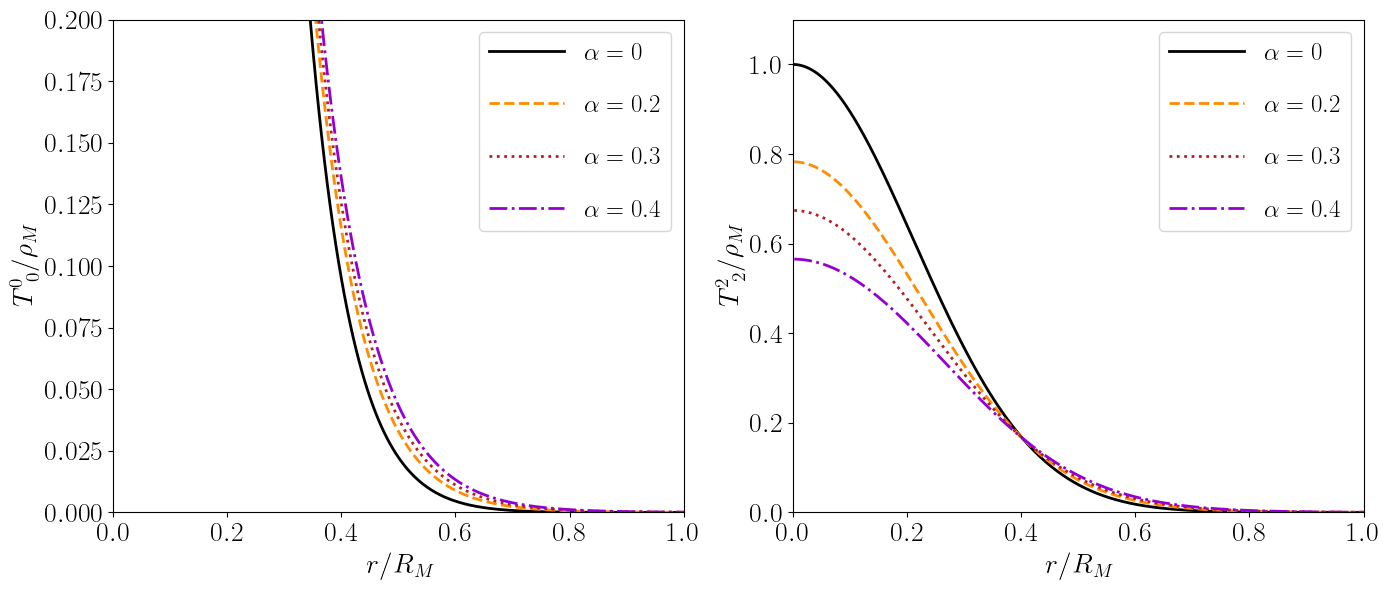}
    \caption{\small Normalized effective energy density component (left) and normalized tangential pressure component (right) for $R_{\rm s}/R_{\rm M} = 0.3$, $R_{\rm Q}/R_{\rm M} = 0.1$ and $\ell = M/e^2$.}
    \label{fig: density and tangential pressure plots}
\end{figure}
Fig. \ref{fig: density and tangential pressure plots} displays the normalized effective temporal component $T^0_{\phantom{0}0}/\rho_M$ (left panel) and the normalized angular component $T^2_{\phantom{2}2}/\rho_M$ (right panel) as functions of $r/R_{\rm M}$ for different values of the hairy parameter $\alpha$ and an arbitrary pair of $R_{\rm s}/R_{\rm M}$ and $R_{\rm Q}/R_{\rm M}$. As $\alpha$ increases, both quantities are suppressed in the inner region, while their radial profiles remain monotonic and rapidly decay toward zero at large radii. This behavior indicates that increasing $\alpha$ weakens the effective matter content near the quantum core of the coherent quantum GD hairy distribution, without altering the asymptotic structure of the configuration.

We can now scrutinize the behavior of the energy-momentum tensor components in Eqs. \eqref{eq: total energy density} and \eqref{eq: total tangential pressure}, respectively, for two important regimes. The first one regards  $r/R_{\rm s} \gg 1$, corresponding to a large distance from the quantum core, whereas the second relevant regime consists of $r \to 0^+$, as close as possible to the center.  
For the coherent quantum GD hairy black hole, the quantum part of both the temporal and angular components, $T^{0 \phantom{0}q}_{\phantom{0}0}(r)$ and $T^{2 \phantom{2}q}_{\phantom{2}2}(r)$,  respectively, are known to asymptotically approach $\rho_{\rm Q}(r)$ for $r/R_{\rm s}\gg 1$, emulating the results obtained for the quantum RN part for the whole coherent quantum GD hairy black hole  \cite{Antonelli:2025mcv}. In addition,  since the Dawson function can be expanded as 
\begin{equation}
    \lim_{{r}/{R_{\rm s}} \gg 1}\operatorname{F}\left(\frac{r}{R_{\rm s}}\right) = \frac{{R_{\rm s}}}{2r} + \frac{{R^3_{\rm s}}}{4r^3} + \cdots\, .
\end{equation}
 The quantum energy density can be reduced to
\begin{eqnarray}
    T^{0 \phantom{0}(q)}_{\phantom{0}0}(r) \approx 2 \rho_Q(r) \frac{r^2}{R_{\rm s}^2}\left[1 - 2 \frac{r}{R_{\rm s}} \left(\frac{R_{\rm s}}{2r} + \frac{R_{\rm s}^3}{4r^3}\right)\right] =  \rho_Q(r),
\end{eqnarray}
and using the fact that the complementary error function has the following asymptotic behavior $\displaystyle\lim_{x\to\infty}\operatorname{erfc}(x)=0$, whereas $\displaystyle\lim_{x\to -\infty}\operatorname{erfc}(x)=2$, the total energy density component in the limit of $r/R_{\rm s} \gg 1$ becomes 
\begin{equation}
    T^0_{\phantom{0}0}(r) = \rho_{\rm Q}(r) - \frac{\alpha \, e^{R_{\rm s}^2/R_{\rm M}^2}}{8 \pi G_{\textsc{n}}} \; \frac{e^{-2r/R_{\rm M}}}{r^2}. 
    \label{eq: density function far from the quantum core}
\end{equation}
Similarly, the total tangential pressure at large distances from the quantum core is given by
\begin{equation}
    T^2_{\phantom{2}2}(r) = \rho_{\rm Q}(r) - \frac{\alpha \, e^{R_{\rm s}^2/R_{\rm M}^2}}{8 \pi G_{\rm N} R_{\rm M}}\, \frac{e^{-2r/R_{\rm M}}}{r}. \label{eq: tangential pressure far from the quantum core}
\end{equation}
Eq. \eqref{eq: density function far from the quantum core} shows that the temporal component decays exponentially and with a $r^{-2}$ rate, while still carrying the hair charge $\alpha$ effects for long distances. The angular component in Eq. \eqref{eq: tangential pressure far from the quantum core} presents a Yukawa-like decaying behavior, while also carrying the hair charge $\alpha$ along. If we substitute the explicit form of $\rho_{\rm Q}(r)$ defined in Eq. \eqref{eq: mass and charge densities} into the expressions for the temporal and angular components, the energy-momentum tensor components for the hairy black hole solution outside the event horizon are recovered \cite{ovalle2021hairy}. This emphasizes that the coherent quantum hairy black hole model is consistent with the classical geometry, which is recovered far from the quantum core.

In the limit for $r \to 0^+$, the purely quantum temporal and angular components are reduced to \cite{Antonelli:2025mcv}
\begin{eqnarray}
    T^{0 \phantom{0}(q)}_{\phantom{0}0}(r) = -T^{1 \phantom{1}(q)}_{\phantom{1}1}(r) &=& \left[\rho_{\rm M} - 2\rho_{\rm Q}(R_{\rm s})\right]\frac{R_{\rm s}^2}{r^2} + \mathcal{O}(1), \label{eq: density function near zero for the quantum part}\\
    T^{2 \phantom{2}(q)}_{\phantom{2}2}(r) &=& \rho_{\rm M} - 4 \rho_{\rm Q}(R_{\rm s}) + \mathcal{O}(r^2).
\end{eqnarray}
The expansion of the hairy term of the total temporal component \eqref{eq: total energy density} around $r = 0$ yields
\begin{equation}
    \lim_{r\to 0^+} T^{0 \phantom{0}(H)}_{\phantom{0}0}(r) = \left[-\frac{e^{R_{\rm s}^2/R_{\rm M}^2}}{4 \pi G_{\rm N} R_{\rm s}^2} \, \operatorname{erfc}\left(\frac{R_{\rm s}}{R_{\rm M}}\right) + \rho_{\rm M} \left(1 + \frac{1}{e^2}\right) \right] \frac{\alpha}{2} \, \frac{R_{\rm s}^2}{r^2} + \mathcal{O}(1) \label{eq: hairy part of the density function near zero}.
\end{equation}
The total temporal component when $r \to 0^+$ corresponds to the combination of Eqs. \eqref{eq: density function near zero for the quantum part} and \eqref{eq: hairy part of the density function near zero}, so that it becomes
\begin{equation}
\lim_{r \to 0^+} T^0_{\phantom{0}0}(r) \simeq \left[\rho_{\rm M}\left(1 + \frac{\alpha}{2}\left(1 + \frac{1}{e^2}\right)\right) - 2 \rho_{\rm Q}(R_{\rm s}) - \frac{\alpha \, e^{R_{\rm s}^2/R_{\rm M}^2}}{8 \pi G_{\rm N} \, R_{\rm s}^2} \, \operatorname{erfc}\left(\frac{R_{\rm s}}{R_{\rm M}}\right)\right] \frac{R_{\rm s}^2}{r^2}\, .\label{eq: density function near zero}
\end{equation}

Similarly, the expansion of the hairy term of the angular component is given by 
\begin{equation}
    \lim_{r \to 0^+} T^{2 \phantom{2}(H)}_{\phantom{2}2}(r) = \frac{\alpha}{2} \rho_{\rm M} \left[\left(1 + \frac{1}{e^2}\right) + 2\frac{R_{\rm s}^2}{R_{\rm M}^2} \left(\frac{\sqrt{\pi} R_{\rm s}}{R_{\rm M}} \operatorname{erfc}\left(\frac{R_{\rm s}}{R_{\rm M}}\right) e^{R_{\rm s}^2/R_{\rm M}^2} - 1\right)\right]\, .
\end{equation}
Grouping it with the quantum part, the total angular component can be written, up to $\mathcal{O}(r^2)$, as
\begin{align}
\lim_{r \to 0^+} T^2_{\phantom{2}2}(r) &\simeq \rho_{\rm M} \left[1 + \frac{\alpha}{2}\left(1 + \frac{1}{e^2}\right)\right] 
    - 4\rho_{\rm Q}(R_{\rm s})+ \nonumber\\[8pt] 
    & \qquad \qquad \qquad \qquad + \alpha\,\rho_{\rm M}\,\frac{R_{\rm s}^2}{R_{\rm M}^2} \left[\frac{\sqrt{\pi} R_{\rm s}}{R_{\rm M}} \operatorname{erfc}\left(\frac{R_{\rm s}}{R_{\rm M}}\right) e^{R_{\rm s}^2/R_{\rm M}^2} - 1\right].\label{eq: tangential pressure function near zero}
\end{align}
Eq. \eqref{eq: density function near zero} shows that the temporal and radial components diverge at $r = 0$, unless the coefficients cancel $r^{-2}$. Even though these components still carry a singularity at the origin, it is a much milder one compared to the classical RN geometry, since the volume integrals are always finite due to being locally integrable for $r > 0$. Meanwhile, the angular component remains finite, due to Eq. \eqref{eq: tangential pressure function near zero}, which can also be realized in Fig. \ref{fig: density and tangential pressure plots}.

From the total temporal component \eqref{eq: total energy density}, it is possible to compute the Misner--Sharp mass for the quantum hairy geometry, reading 
\begin{equation}
    m(r) = 4\pi \int_0^r T^0_{\phantom{0}0}(\mathsf{r}) \; \mathsf{r}^2 \; d\mathsf{r} \,. 
\end{equation}
Integration performed over the quantum temporal component $T^{0 \phantom{0}(q)}_{\phantom{0}0}(x)$ yields the result found in Ref. \cite{Antonelli:2025mcv}, which can be written as
\begin{equation}
    m^q(r) = M \operatorname{erf} \left(\frac{r}{R_{\rm s}}\right) - \frac{Q^2}{R_{\rm s}} \operatorname{F} \left(\frac{r}{R_{\rm s}}\right).
\end{equation}

Integration over the hairy temporal component $T^{0 \phantom{0}(H)}_{\phantom{0}0}(x)$ yields the hairy contribution to the total Misner--Sharp mass, which can be read as
\begin{eqnarray}
    \!\!\!\!\!\!\!\! m^H(r) &\!=\!&  -\frac{\alpha}{4}  M e^{R_{\rm s}^2/R_{\rm M}^2}\left[e^{2r/R_{\rm M}} \operatorname{erfc}\left(\frac{r}{R_{\rm s}} \!+\!\frac{R_{\rm s}}{R_{\rm M}}\right) \!+\! e^{-2r/R_{\rm M}} \operatorname{erfc}\left(\frac{r}{R_{\rm s}}\!-\!\frac{R_{\rm s}}{R_{\rm M}}\right) \!-\!2 e^{-2r/R_{\rm M}}\right] \nonumber \\
    && +\frac{\alpha M}{2e^2} \operatorname{erf}\left(\frac{r}{R_{\rm s}}\right),
\end{eqnarray}
where we used the lower bound over the hairy parameter $\ell = M/e^2$ \eqref{eq: bounding condition for ell}. The Misner--Sharp mass for the quantum-corrected GD hairy solution can be written as 
\begin{eqnarray}
\!\!\!\!\!\!\!\!\!\!\!  m(r) &\!=\!&  M \operatorname{erf}\left(\frac{r}{R_{\rm s}}\right)\left(1 + \frac{\alpha}{2e^2}\right) - \frac{Q^2}{R_{\rm s}} \operatorname{F} \left(\frac{r}{R_{\rm s}}\right) \nonumber\\[8pt]
&&    -\frac{\alpha}{4}  M e^{R_{\rm s}^2/R_{\rm M}^2}\!\left[e^{2r/R_{\rm M}} \operatorname{erfc}\left(\frac{r}{R_{\rm s}} \!+\!\frac{R_{\rm s}}{R_{\rm M}}\right) \!+\! e^{-2r/R_{\rm M}} \operatorname{erfc}\left(\frac{r}{R_{\rm s}}-\frac{R_{\rm s}}{R_{\rm M}}\right) \!-\!2 e^{-2r/R_{\rm M}}\right]. \label{eq: misner-sharp mass}
\end{eqnarray}
For large values of $r$, the quantum corrected part $m^q(r)$ yields the ADM mass of the system \cite{Antonelli:2025mcv}, namely
\begin{equation}
    \lim_{r \to + \infty} m^q(r) = M. 
\end{equation}

However, the hairy correction terms do not vanish in the  $r \to + \infty$ limit, yielding a more intricate expression for large distances. In fact, the Misner--Sharp mass for the quantum hairy corrected geometry yields 
\begin{equation}
    \lim_{r \to + \infty}m(r) = M  \left(1 + \frac{\alpha}{2e^2}\right), \label{eq: asymptotic mass}
\end{equation}
which is consistent with observing the coherent quantum  GD hairy black hole very far from the quantum core, resembling the classical GD hairy limit \cite{ovalle2021hairy}. 
For a tiny characteristic size of the quantum core, the Misner--Sharp mass reduces to
\begin{equation}
    \lim_{R_{\rm s} \to 0^+} m(r) = M  \left(1 + \frac{\alpha}{2e^2}\right) - \frac{Q^2}{2r} + \frac{\alpha M}{2} e^{-r/G_\textsc{n} M}.
\end{equation}

\begin{figure}
    \subfigure[$\;\;R_{\rm Q}/R_{\rm M} = 0.1.$]{
        \includegraphics[width=0.48\textwidth]{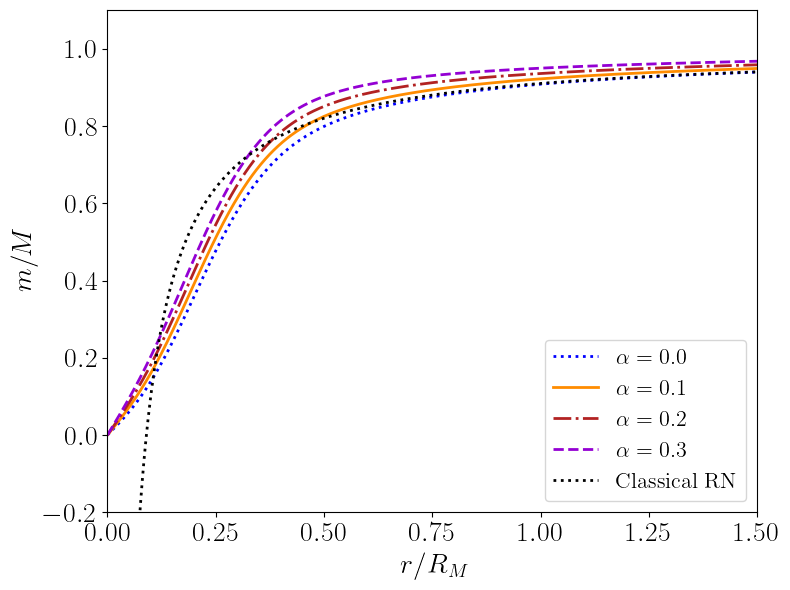}
        \label{fig:mx_b01}}
    \hfill
    \subfigure[$\;\;R_{\rm Q}/R_{\rm M} = 0.3.$]{
        \includegraphics[width=0.48\textwidth]{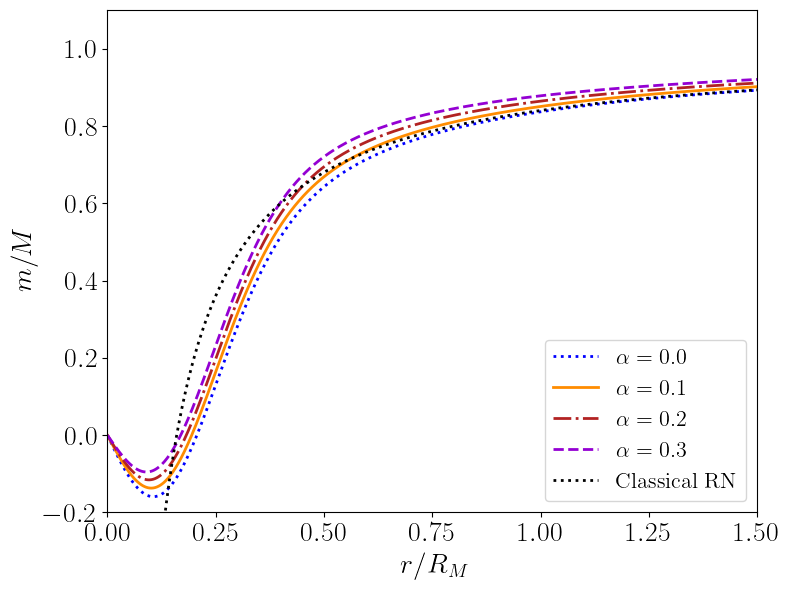}
        \label{fig:mx_b03}}
    \caption{\small Behavior of the normalized mass function $m(r)/M$ for fixed $R_{\rm s}/R_{\rm M}=0.1$ and $R_{\rm Q}/R_{\rm M} = 0.3$ (left) and $R_{\rm Q}/R_{\rm M}=0.4$ (right).}
    \label{fig:mass function plots}
\end{figure}
Fig. \ref{fig:mass function plots} shows the radial behavior of the normalized mass function $m(r)/M$ for different values of the hairy parameter $\alpha$, with fixed $R_{\rm s}/R_{\rm M}=0.2$ and two representative values of $R_{\rm Q}/R_{\rm M}$. For $R_{\rm Q}/R_{\rm M}=0.3$ (left panel), the normalized mass function $m(r)/M$ increases monotonically from the origin and sharply approaches its asymptotic value, with larger $\alpha$ resulting in larger total masses due to the hair charge. On the other hand, for $R_{\rm Q}/R_{\rm M}=0.4$ (right panel), the mass function develops a shallow negative region at small radii, whose depth decreases as a function of $\alpha$, while all curves converge to an asymptotic mass at large radial distance, whose value depends on the hair charge $\alpha$, as stated in Eq. \eqref{eq: asymptotic mass}. In both plots, we verify the finiteness of the mass function $m(r)/M$ of the coherent quantum hairy black hole, different from the divergent mass function of the classical RN black hole.

\section{Resolving the singularity at the origin}
\label{sec:regularity}
The metric function for the quantum-corrected GD hairy geometry $f(r) = 1 + 2 V^q_\textsc{gdh}(r)$ is analytic. 
Therefore, it is possible to expand it around $r = 0$ through a power series as proposed in Ref. \cite{Antonelli:2025mcv}:
\begin{equation}
    f(r) = \sum_{n = 0}^{\infty} f_n r^n \label{eq: power series of the metric},
\end{equation}
where
$\displaystyle
    f_n = \frac{f^{(n)}(0)}{n!}.
$ To check whether the quantum-corrected GD hairy geometry is regular around the origin, it is necessary to analyze the curvature invariants, which can be conveniently written in terms of the expansion coefficients of Eq. \eqref{eq: power series of the metric}. These can be read up to $\mathcal{O}(r)$, respectively, as \cite{Antonelli:2025mcv}
\begin{subequations}
\begin{eqnarray}\label{kr-1}
    \!\!\!\!\!\!\!\!\!\!\!\!\lim_{r\to0^+}R &=& -\frac{2}{r^2}(f_0 - 1) - \frac{6}{r} f_1 - 12f_2,\\
\!\!\!\!\!\!\!\!\!\!\!\!\!\!\!\!\lim_{r\to0^+}R_{\phantom{\mu}\nu}^{\mu} R_{\phantom{\mu}\mu}^\nu &=& \frac{2}{r^4}(f_0 - 1)^2 + \frac{8}{r^3} f_1 (f_0 - 1) + \frac{2}{r^2}\left[6f_2(f_0 - 1) + 5f_1^2\right] \nonumber \\
    &&+\frac{4}{r}\left[4f_3(f_0-1) + 9f_1f_2\right] + 4\left[5 f_4(f_0 - 1) + 14 f_1 f_3 + 9f_2^2\right],\\
\!\!\!\!\!\!\!\!\!\!\!\!\lim_{r\to0^+}R_{\mu\nu\rho\sigma}R^{\mu\nu\rho\sigma} &=& \frac{4}{r^4}(f_0 - 1)^2 + \frac{8}{r^3} f_1 (f_0 - 1) + \frac{8}{r^2} \left[f_2(f_0 - 1) + f_1^2\right]\nonumber \\
    &&+\frac{8}{r}\left[f_3(f_0-1) + 3 f_1f_2\right] + 8\left[f_4(f_0 - 1) + 4 f_1 f_3 + 3f_2^2\right].\label{kr1}
\end{eqnarray}
\end{subequations}
When $f_0 = 1$ and $f_1 = 0$, the three quantities (\ref{kr-1}) -- (\ref{kr1}) are finite: 
\begin{equation}
    R = -12f_2, \qquad \qquad R_{\phantom{\mu}\nu}^{\mu} R_{\phantom{\mu}\mu}^\nu = 36 f_2^2, \qquad \qquad R_{\mu\nu\rho\sigma}R^{\mu\nu\rho\sigma} = 24 f_2^2.
\end{equation}
To check the geometry regularity, it is sufficient to calculate the $f_0$, $f_1$, and $f_2$ coefficients. Specializing to the quantum-corrected GD hairy metric function, given by $f(r)$ in Eq. \eqref{eq: quantum + hairy metric}, it follows that:

\begin{subequations}
\begin{eqnarray}\label{f01}
   \!\!\! \!\!\!\!\!\!\!\!\!\!\!f_0 &=& 1 + \frac{2}{R_{\rm s}}\left(\frac{R_{\rm Q}^2}{R_{\rm s}} - \frac{R_{\rm M}}{\sqrt{\pi}}\right) - \frac{2 \alpha G_\textsc{n}\ell}{\sqrt{\pi} R_{\rm s}} - \alpha\left[\frac{R_{\rm M}}{\sqrt{\pi} R_{\rm s}}-\operatorname{erfc}\left(\frac{R_{\rm s}}{R_{\rm M}}\right) e^{R_{\rm s}^2/R_{\rm M}^2}\right], \\
   \!\!\! \!\!\!\!\!\!\!\!\!\!\!f_1 &=& 0, \label{eq: f0} \\
   \!\!\!\!\!\! \!\!\!\!\!\!\!\!f_2 \!&\!=\!&\! -\frac{4}{3R_{\rm s}^3}\left(\frac{R_{\rm Q}^2}{R_{\rm s}} \!-\! \frac{R_{\rm M}}{2 \sqrt{\pi}}\right) \!+\! \frac{2\alpha G_\textsc{n} \ell}{3 \sqrt{\pi} R_{\rm s}^3} \!-\! \frac{\alpha}{3} \left[\frac{2}{\sqrt{\pi} R_{\rm M} R_{\rm s}} \!-\! \frac{R_{\rm M}}{\sqrt{\pi} R_{\rm s}^3} \!-\! \frac{2}{ R_{\rm M}^2} \operatorname{erfc}\left(\frac{R_{\rm s}}{R_{\rm M}}\right) e^{R_{\rm s}^2/R_{\rm M}^2}\right].
\end{eqnarray}
\end{subequations}
Hence, two possible scenarios can be read off, depending on whether $f_0 = 1$ or $f_0 \neq 1$. If the first condition is satisfied, a regular configuration at $r = 0$ sets in, corresponding to a single, doubly-degenerate horizon. 

Replacing the condition $f_0 = 1$ in Eq. \eqref{f01} and manipulating it, while using the extremal condition for the hair charge $\ell$ given in Eq. \eqref{eq: bounding condition for ell}, we end up with the following equation:
\begin{equation}
    \frac{R_{\rm Q}^2}{R_{\rm M}^2} = \frac{R_{\rm s}}{\sqrt{\pi} R_{\rm M}} \left[1 + \frac{\alpha}{2} \left(1 + \frac{1}{e^2}\right)\right] - \frac{\alpha}{2} \frac{R_{\rm s}^2}{R_{\rm M}^2} e^{R_{\rm s}^2/R_{\rm M}^2} \operatorname{erfc} \left(\frac{R_{\rm s}}{R_{\rm M}}\right). \label{eq30}
\end{equation}
\!It is worth emphasizing that the regularity condition \eqref{eq30} plays a dual role in the present construction. Besides leading finite curvature invariants, it also removes the leading divergence in the effective temporal component of the energy-momentum tensor \eqref{eq: density function near zero}. This can be explicitly seen by manipulating the coefficient in Eq. \eqref{eq: density function near zero} and using the explicit forms of $\rho_{\rm M}$ and $\rho_{\rm Q}(R_{\rm s})$, leading to
\begin{eqnarray}
    \frac{R_{\rm M}^2}{R_{\rm s}^4} \frac{1}{4\pi G_{\textsc{n}}} \left[\frac{R_{\rm s}}{\sqrt{\pi} R_{\rm M}} \left(1 + \frac{\alpha}{2}\left(1 + \frac{1}{e^2}\right)\right) - \frac{R_{\rm Q}^2}{R_{\rm M}^2} - \frac{\alpha}{2} \frac{R_{\rm s}^2}{R_{\rm M}^2} e^{R_{\rm s}^2/R_{\rm M}^2}\operatorname{erfc} \left(\frac{R_{\rm s}}{R_{\rm M}}\right)\right] \label{eq: coefficient of the energy density}\, .
\end{eqnarray}
By a simple inspection, one clearly realizes that substituting the expression \eqref{eq30} into the $R_{\rm Q}^2/R_{\rm M}^2$ term in Eq. \eqref{eq: coefficient of the energy density} makes the coefficient null. As a consequence, this leads to a null and finite value of the energy density component $T^0_{\phantom{0}0}(r)$ at $r=0$, according to Eq. \eqref{eq: density function near zero}. The fact that Eq. \eqref{eq30} determines the regularization of both the temporal component function $T^0_{\phantom{0}0}(r)$ and the curvature invariants is not merely an algebraic coincidence. This condition was originally obtained from the purely geometric requirement that the curvature invariants remain finite at the origin, without any additional constraints on the matter source. It determines precisely the combination of parameters that leads to the vanishing of the curvature singularity. Remarkably, the same relation automatically removes the leading divergence in the reconstructed temporal component of the energy-momentum tensor. Therefore, the regularity of the geometry and that of the effective matter sector emerge simultaneously from the same condition, being a direct consequence of the regularity of the spacetime geometry. This behavior is consistent with recent developments on regular black holes, where the singularity resolution has been achieved through different mechanisms, including phantom scalar fields, nonlinear DBI matter sectors, and effective loop-quantum-gravity corrections \cite{Gonzalez:2025yjm, Parvez:2025wtq, Belfaqih:2024vfk}. Although the microscopic origin of the regularization differs among these approaches, they state that a physically meaningful nonsingular spacetime requires not only finite curvature invariants but also a well-behaved effective source in the high-curvature regime. In our framework, this requirement is automatically satisfied as long as Eq. \eqref{eq30} holds. Conversely, away from this condition, the effective energy-momentum tensor's temporal component has singular behavior near the origin, signaling the breakdown of the coherent-state interpretation of the regularized core.

In addition, it is worth emphasizing that Eq.~(\ref{eq30}) plays a central role in the regularization mechanism. This relation among the characteristic scales of the solution ensures the simultaneous cancellation of the leading short-distance singularities in both the curvature invariants and the effective temporal component of the energy-momentum tensor reconstructed from Einstein's equations. Conversely, departures from Eq.~(\ref{eq30}) generally spoil these cancellations and reintroduce the leading singular contribution in the near-origin expansion of the effective source. Therefore, the regularity of the solution is tied to the fulfillment of Eq. \eqref{eq30}, which identifies a distinguished regular subset of the model parameter space. Whether this relation remains preserved under quantum fluctuations or higher-order corrections is a question that depends on the microscopic theory underlying the coherent-state description and lies beyond the scope of the present effective analysis.

The fact that the regularity condition also regularizes the source represents a nontrivial confirmation of the consistency of Einstein's equations in the effective quantum regime in the high curvature region near the core. Since the energy-momentum tensor $T^{\mu}_{\phantom{\mu} \nu}$ is reconstructed from the geometry through the Einstein tensor $G^{\mu}_{\phantom{\mu}\nu}$ in Section \ref{sec:effective_source}, we should expect a confluence between the geometry and matter terms in the model. The fact that the same algebraic condition over the set of parameters $(R_{\rm Q}, R_{\rm s}, R_{\rm M}, \alpha$) simultaneously eliminates divergences near the origin in both sectors is a relevant, nontrivial result that ensures the validity of Einstein's field equations.

The limit $R_{\rm s}/R_{\rm M} \ll 1$ yields 
\begin{equation}
    \frac{R_{\rm s}}{R_{\rm M}} = \frac{2\sqrt{\pi} \left(R_{\rm Q}/R_{\rm M}\right)^2}{2 + \alpha\left(1 + 1/e^2\right)}. \label{eq: regularity for small Rs}
\end{equation}
Therefore, for $R_{\rm s}/R_{\rm M} \ll 1$, it is possible to find values of $R_{\rm s}$ that make the geometry of the quantum GD hairy black hole to be regular at $r = 0$, for certain values of $R_{\rm Q}$, $R_{\rm M}$ and $\alpha$.

\begin{figure}
    \centering
    \includegraphics[scale=0.5]{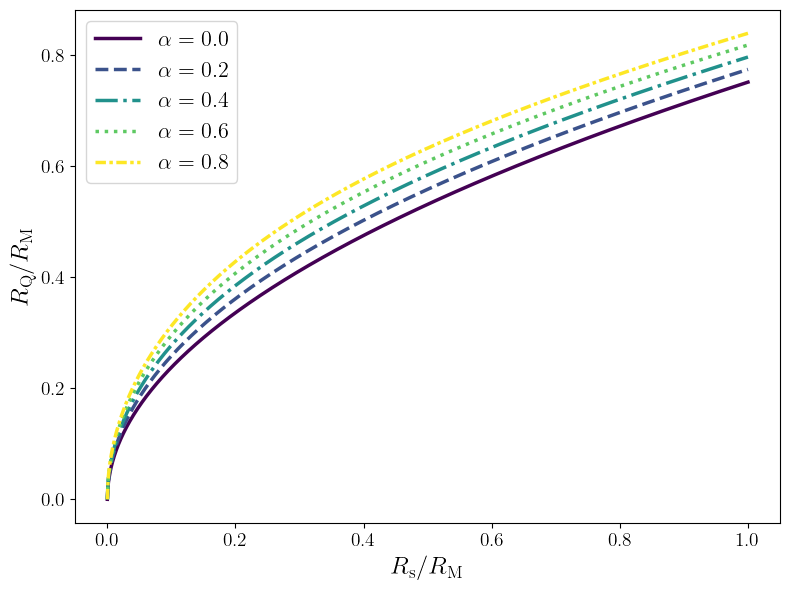}
    \caption{\small {Values of $R_{\rm Q}/R_{\rm M}$ in terms of $R_{\rm s}/R_{\rm M}$ that provide a regular geometry at the origin.}}
    \label{fig50}
\end{figure}

In a more general approach, we can solve Eq. \eqref{eq30} numerically for fixed values of $\alpha$, and find a set of solutions for $R_{\rm Q}/R_{\rm M}$ in terms of $R_{\rm s}/R_{\rm M}$. This can be visualized in Fig. \ref{fig50}.
Fig.~\ref{fig50} illustrates the relation between the normalized parameters $R_{\rm Q}/R_{\rm M}$ and $R_{\rm s}/R_{\rm M}$ for different values of the hairy parameter  $\alpha$. In all cases, $R_{\rm Q}/R_{\rm M}$ increases monotonically with $R_{\rm s}/R_{\rm M}$, defining a well-behaved parameter space for the solutions. Increasing $\alpha$ shifts the curves upward, indicating that stronger GD hairy effects enhance the allowed charge scale $R_{\rm Q}/R_{\rm M}$ for a fixed quantum core radius $R_{\rm s}/R_{\rm M}$.

On the other hand, if the case $f_0 \neq 1$ is considered, Eq. \eqref{eq30} does not hold anymore, and the quantum-corrected GD hairy geometry contains an integrable singularity at $r=0$. As pointed out in Ref. \cite{Antonelli:2025mcv}, this emulates the case for the coherent quantum RN  geometry, and even though the curvature invariants diverge, the integrable singularity is weaker than in the classical RN geometry \cite{Lukash:2013}. 
The integrability of this singularity is due to the nature of the energy density function $\rho(r)$ \eqref{eq: total energy density} in the coherent quantum GD hairy geometry. Even though $\rho(r)$ is not regular at $r=0$, as can be seen clearly in Fig. \ref{fig: density and tangential pressure plots}, it yields a finite Misner--Sharp mass \eqref{eq: misner-sharp mass}, which can also be seen in Fig. \ref{fig:mass function plots}. The fact that the mass function vanishes at $r=0$ can be explained by the finite nature of the potential $V^q_{\textsc{gdh}}$ due to the quantum corrections of the coherent-state approach \cite{Arrechea:2025,Lukash:2013}.

\section{Strong-field photon dynamics and observational signatures of coherent quantum GD hairy black holes}
\label{geo1}

The coherent quantum GD hairy black hole geometry significantly modifies the RN geometry. As a consequence, the existence of a quantum core and corrections due to the hairy parameter in the strong-curvature regime produce observable effects, allowing observational tests to constrain the scale of modifications to GR.  

In this section, we study the dynamical properties of both massive and massless particles in the geometry associated with coherent quantum GD hairy black holes and investigate how the hairy parameter affects observational properties beyond the classical RN geometry. Ref.  \cite{Antonelli:2025mcv} investigated how a purely coherent quantum RN black hole geometry affects the observational properties of photons. This geometry is a particular case of coherent quantum  GD hairy black holes for $\alpha=0$ and $\ell{}= 0$. Ref.  \cite{Urmanov:2024qai} considered a similar approach for a quantum Schwarzschild-like geometry and analyzed the dynamics of both massive and massless particles. 

The standard approach to investigating geodesics is followed, considering the motion of point-like particles on the equatorial plane (corresponding to the azimuthal angle $\theta = \pi/2$) without loss of generality, due to the rotational isometry. The two Killing vectors corresponding to two constants of motion for particles on geodesics are the particle energy and its angular momentum, both quantities measured per unit mass, respectively given by \cite{Boehmer:2009bmu}  
\begin{subequations}
\begin{gather}
     E = f(r) \dot t  \label{eq: geodesics energy}\, ,\\[8pt]
    L = r^2 \dot \phi. \label{eq: geodesics angular momentum}
\end{gather}
\end{subequations}
Then, the geodesic equation reads:
\begin{eqnarray}\label{scn}
    \dot r^2 &=& E^2 - V_\textsc{eff}(r),
    \end{eqnarray} where 
    \begin{eqnarray}\label{scn1}  V_\textsc{eff} &=& f(r) \left(\frac{L^2}{r^2} - \mu\right), 
\end{eqnarray}
with $\mu$ being the norm of the tangent vector to the geodesic, taking $\mu = -1, 0, 1$ whether the geodesic is timelike, null, or spacelike, respectively, and the dot sign denoting the derivative with respect to the affine parameter along the geodesic. Throughout this section, we will address the dynamics of photons in the spacetime defined by the coherent quantum GD hairy black hole metric, probing for observable astrophysical properties.

\begin{figure}[h!]
    \centering
    \includegraphics[width=0.48\textwidth]{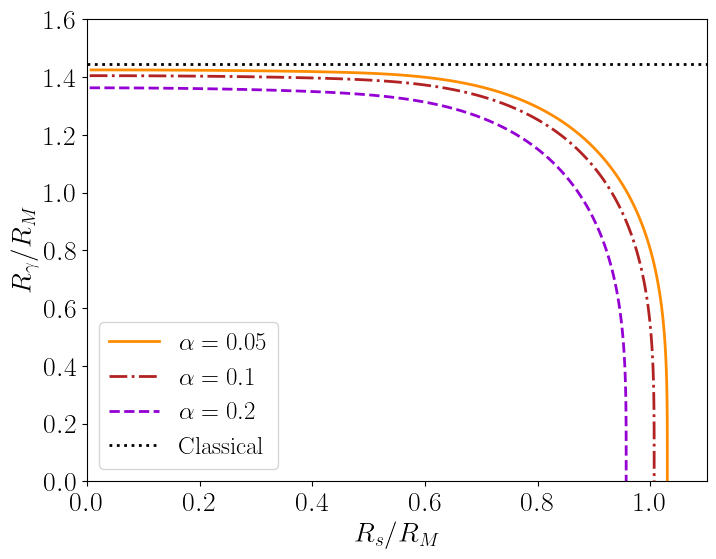}
    \hfill
    \includegraphics[width=0.48\textwidth]{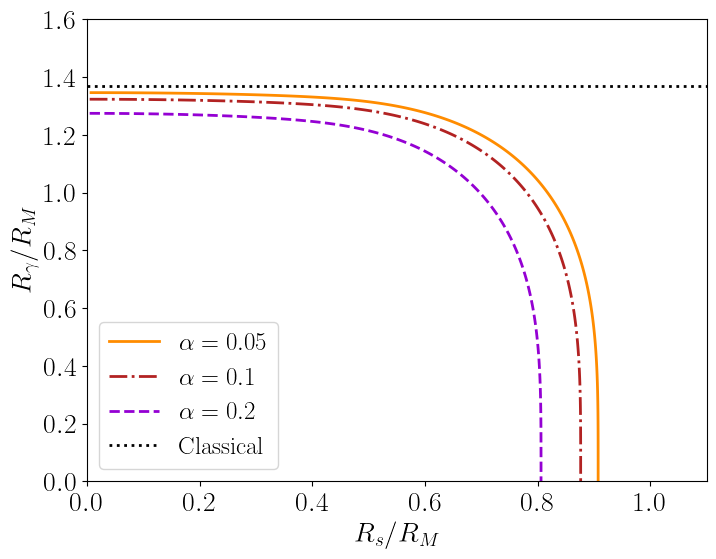}
    \caption{\small Photon radius $R_\gamma$ in units of $R_{\rm M}$ as a function of $R_{\rm s}/R_{\rm M}$ for different values of the hairy parameter $\alpha$. In the left panel, we set $R_{\rm Q}/R_{\rm M} = 0.2$ and in the right panel, we set $R_{\rm Q}/R_{\rm M} = 0.3$. The classical value for the photon radius is plotted as a dashed black line.}
    \label{fig40}
\end{figure}

Since photons are massless particles, the geodesics are null. In this case, one can consider $\mu = 0$ in Eq.  (\ref{scn1}). 
A particularly relevant quantity to obtain is the photon rings $R_\gamma$. They can be derived through the condition $V'_\textsc{eff}(R_\gamma) = 0$, which implies
\begin{equation}
   R_\gamma \, f'(R_\gamma) - 2f(R_\gamma) = 0. \label{eq: photon ring condition}
\end{equation}
We can split Eq. \eqref{eq: photon ring condition} into two parts. The first one consists of the quantum contribution $f^q(r)$ (\ref{qp}) of $f(r)$, whose solution was found in Ref. \cite{Antonelli:2025mcv}, whereas the second one comprises the hairy part $f^H(r)$ (\ref{hp}). It implies that Eq. \eqref{eq: photon ring condition} can be written as 
\begin{equation}
    [R_\gamma \, f'^q(R_\gamma) - 2f^q(R_\gamma)] + [R_\gamma \, f'^H(R_\gamma) - 2f^H(R_\gamma)] = 0.
\end{equation}
 The quantum part yields the following equation for $R_\gamma$:
\begin{equation}
    1 - \frac{R_{\rm Q}^2}{R_{\rm s}^2} + \frac{R_{\rm M}}{\sqrt{\pi} R_{\rm s}} \, \exp \left(-\frac{R_\gamma}{R_{\rm s}^2}\right) + \frac{R_{\rm Q}^2 (3R_{\rm s}^2 + 2R_\gamma^2)}{R_\gamma R_{\rm s}^3} \, \operatorname{F} \left(\frac{R_\gamma}{R_{\rm s}}\right) - \frac{3 R_{\rm M}}{2 R_\gamma} \,\operatorname{erf}\left(\frac{R_\gamma}{R_{\rm s}}\right) = 0 . \label{eq: photon radius equation for the quantum part}
\end{equation}
The hairy component of the metric  \eqref{eq: quantum + hairy metric} yields the following terms containing the photon ring radius, where the lower bound condition for $\ell$ \eqref{eq: bounding condition for ell} is already imposed: 
\begin{multline}
    \frac{3 \alpha R_{\rm M}}{2e^2 \, R_\gamma} \, \operatorname{erf} \left(\frac{R_\gamma}{R_{\rm s}}\right) -\frac{\alpha R_{\rm M}}{\sqrt{\pi} R_{\rm s}}\left(1 + \frac{1}{e^2}\right) \exp\left(-\frac{R_\gamma^2}{R_{\rm s}^2}\right) + \\[8pt]
    + \frac{\alpha}{2}\operatorname{erfc}\left(\frac{R_{\rm s}}{R_{\rm M}} + \frac{R_\gamma}{R_{\rm s}}\right) \exp\left(\frac{R_{\rm s}^2}{R_{\rm M}^2} + \frac{2R_{\gamma}}{R_{\rm M}}\right) \left(1- \frac{3R_{\rm M}}{2R_\gamma}\right) + \\[8pt]
    +\frac{\alpha}{2} \operatorname{erfc}\left(\frac{R_{\rm s}}{R_{\rm M}} - \frac{R_\gamma}{R_{\rm s}}\right) \exp\left(\frac{R_{\rm s}^2}{R_{\rm M}^2} - \frac{2R_{\gamma}}{R_{\rm M}}\right) \left(1+ \frac{3R_{\rm M}}{2R_\gamma}\right)=0. \label{eq: photon radius equation for the hairy part}
\end{multline}
The photon ring equation for the coherent quantum GD hairy black hole model is given by a sum of Eqs. \eqref{eq: photon radius equation for the quantum part} and \eqref{eq: photon radius equation for the hairy part}. It can only be solved through numerical methods, and the curves representing $R_{\gamma}/R_{\rm M}$ in terms of $R_{\rm s}/R_{\rm M}$ are displayed in the plots in Fig. \ref{fig40}.

Fig.~\ref{fig40} shows the photon ring radius $R_\gamma$ (in units of $R_{\rm M}$) as a function of $R_{\rm s}/R_{\rm M}$ for different values of the GD hairy parameter $\alpha$, with $R_{\rm Q}/R_{\rm M}=0.2$ (left panel) and $R_{\rm Q}/R_{\rm M}=0.3$ (right panel). For each value of $\alpha$, the photon ring becomes slightly smaller as the ratio $R_{\rm Q}/R_{\rm M}$ increases, while for fixed $R_{\rm Q}/R_{\rm M}$ the photon radius decreases with $\alpha$, indicating the photon ring decreases due to GD hair. At small and intermediate values of $R_{\rm s}/R_{\rm M}$, increasing $\alpha$ leads to photon radii smaller than the classical value and extends the admissible range of $R_{\rm s}/R_{\rm M}$ before the disappearance of circular photon orbits. However, for each fixed $\alpha$, there exists a critical regime in which the photon ring becomes smaller than that of the quantum RN black hole. In the weak-hair limit, all curves approach the classical photon radius, ensuring consistency with the standard case.

Once the photon radius is determined, it is possible to find the critical impact parameter, defined as
\begin{equation}
    b_{\rm c} = \frac{R_{\gamma}}{\sqrt{f(R_{\gamma})}}. \label{eq: critical impact parameter bc}
\end{equation}

\begin{figure}[h!]
    \centering
    \includegraphics[width=0.48\linewidth]{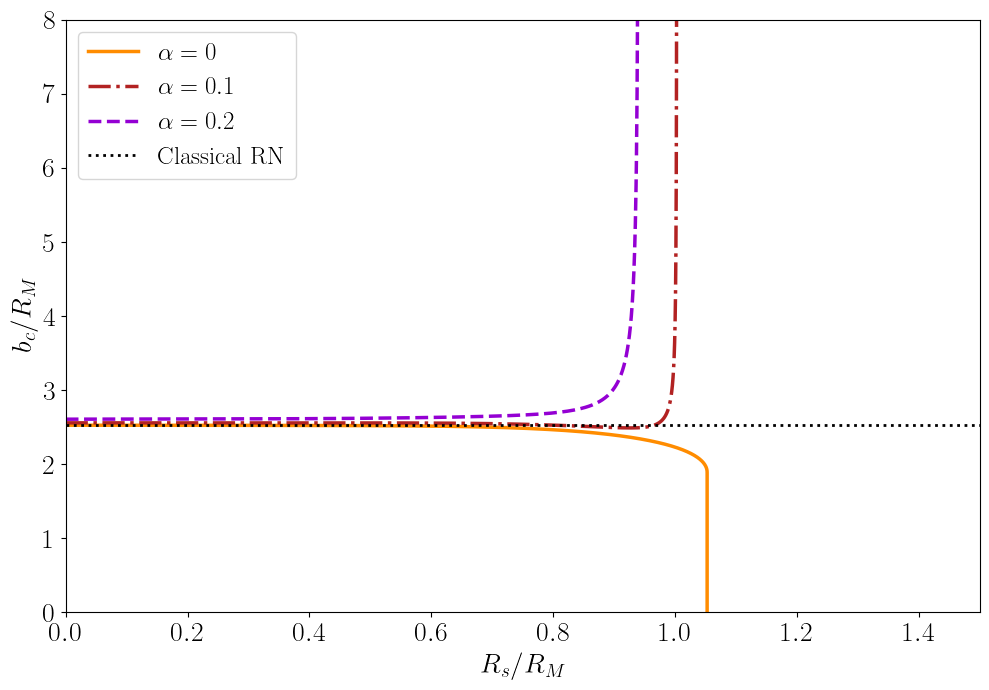}
    \hfill
    \includegraphics[width=0.48\linewidth]{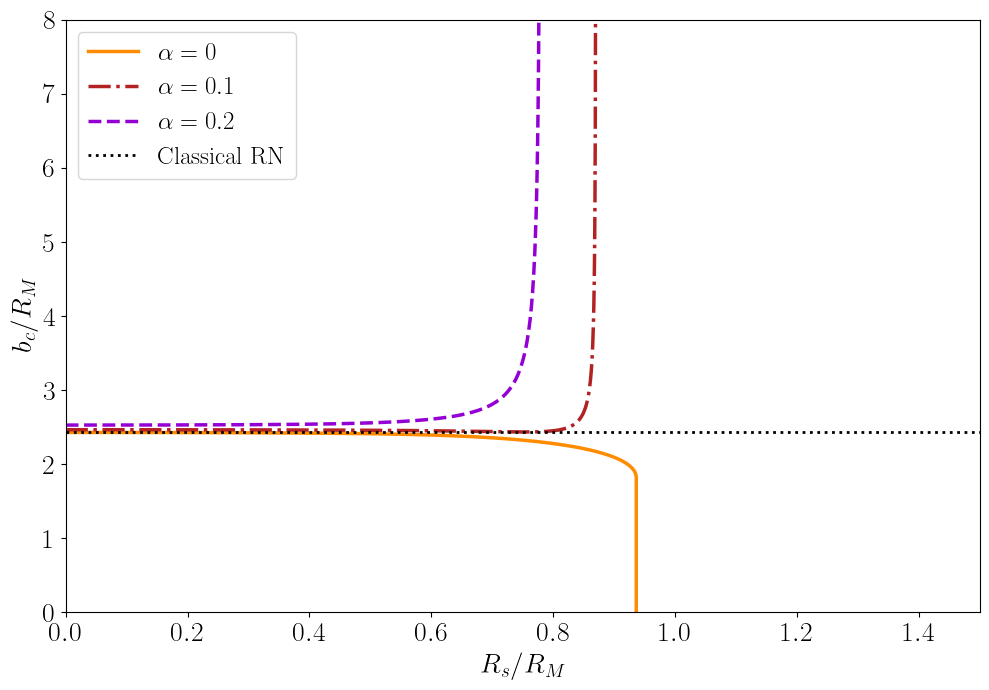}
    \caption{\small Critical impact parameter $b_c$ in units of $R_{\rm M}$ with respect to $R_{\rm s}/R_{\rm M}$ for different values of the hairy parameter $\alpha$. In the left panel, we set $R_{\rm Q}/R_{\rm M} = 0.2$ and in the right panel, we set $R_{\rm Q}/R_{\rm M} = 0.3$. In both plots, the classical photon ring is shown.}
    \label{fig: critical impact parameter}
\end{figure}

Eq. \eqref{eq: critical impact parameter bc} corresponds to the minimal impact parameter value $b = L/E$ below which the photon falls into the black hole. Since we have determined the photon radius $R_\gamma$ numerically, the critical impact parameter is obtained similarly. Fig. \ref{fig: critical impact parameter} shows the behavior of $b_c/R_{\rm M}$ with respect to $R_{\rm s}/R_{\rm M}$.

Fig. \ref{fig: critical impact parameter} displays the critical impact parameter $b_c$ (in units of $R_{\rm M}$) as a function of $R_{\rm s}/R_{\rm M}$ for different values of the hairy parameter $\alpha$, with $R_{\rm Q}/R_{\rm M}=0.2$ (left panel) and $R_{\rm Q}/R_{\rm M}=0.3$ (right panel). For comparison, the classical RN critical impact parameter and the hairless coherent quantum RN solution ($\alpha = 0$) are also shown. A clear qualitative distinction emerges between the cases with vanishing and non-vanishing GD hair. For $\alpha = 0$, $b_c$ is nearly indistinguishable from the classical RN value for lower values of $R_{\rm s}/R_{\rm M}$, and as the quantum core becomes larger, it starts to decrease, eventually vanishing at a critical value of $R_{\rm s}/R_{\rm M}$. This behavior indicates the existence of a maximum quantum-core size beyond which the spacetime no longer supports a non-vanishing critical impact parameter. For $\alpha \neq 0$, the GD hair modifies the critical impact parameter value even for lower $R_{\rm s}/R_{\rm M}$ configurations. Larger values of $\alpha$ increase the value of $b_c$ even when the quantum core is small, indicating that the presence of hair increases the minimum impact parameter required for photons to remain on critical orbits. Nevertheless, we still encounter a limit value of $R_{\rm s}/R_{\rm M}$ for which $b_c$ remains stable. Unlike the hairless case, where the critical impact parameter decreases and eventually vanishes, the presence of GD hair leads to a divergent behavior of $b_c$ as a critical value of $R_{\rm s}/R_{\rm M}$ is approached. Furthermore, this divergence occurs at progressively smaller values of $R_{\rm s}/R_{\rm M}$ as $\alpha$ increases, suggesting that the combined effects of the quantum core and GD hair reduce the range of admissible quantum-core sizes while simultaneously enhancing the critical impact parameter.

\begin{figure}[h!]
    \centering
    \includegraphics[width=0.48\linewidth]{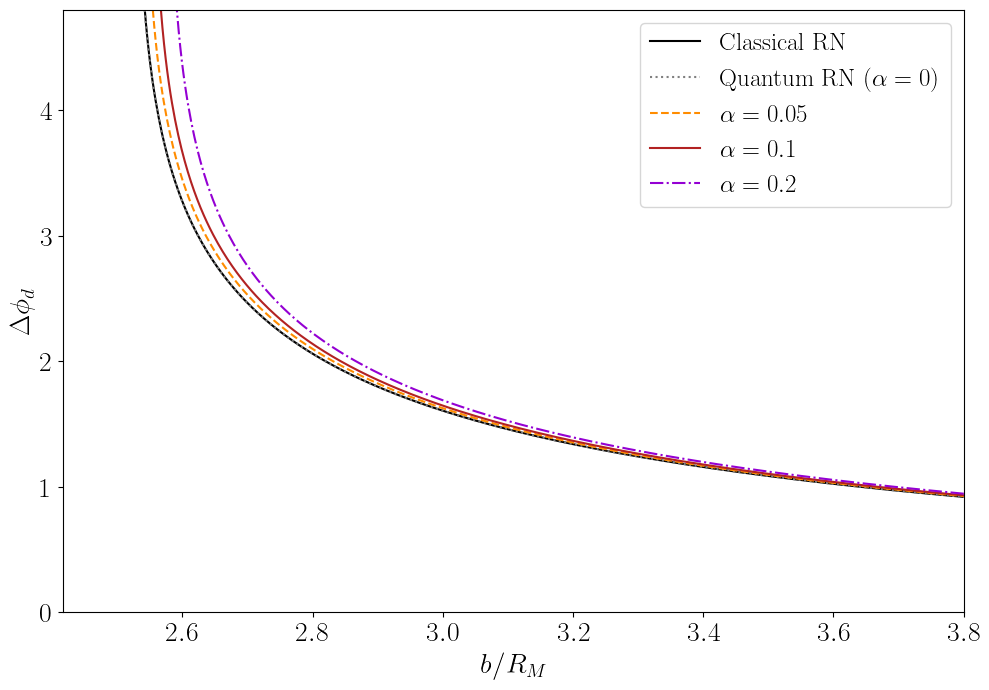}
    \hfill
    \includegraphics[width=0.48\linewidth]{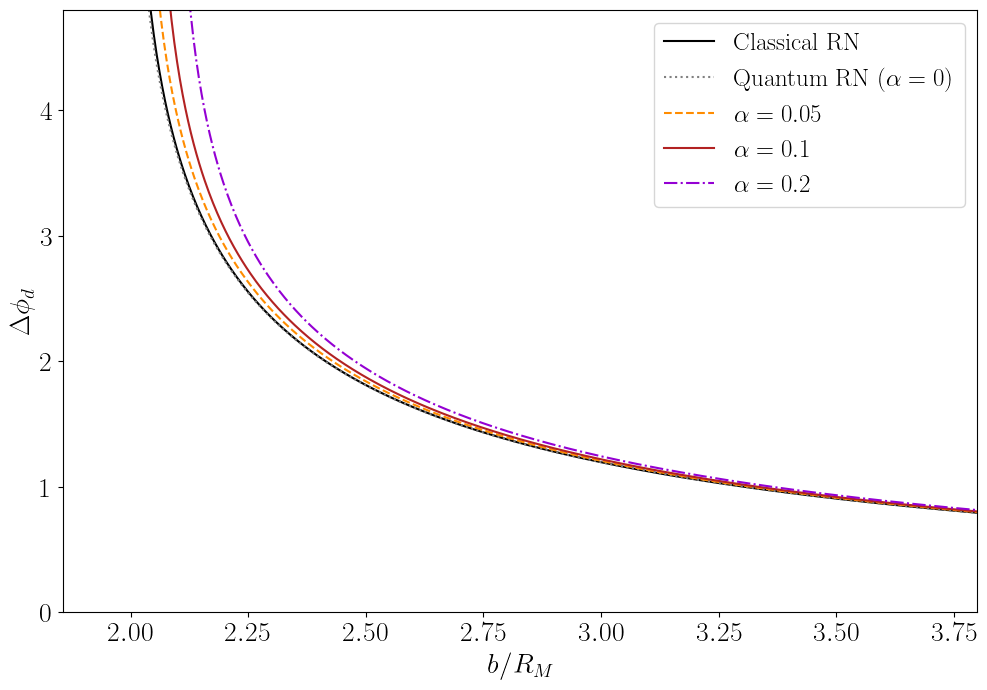}
    \caption{\small Deflection angle $\Delta \phi_d = \Delta \phi - \pi$ of light due to the coherent quantum GD hairy black hole, in terms of the normalized impact parameter. In both plots, we used $R_{\rm s}/R_{\rm M} = 0.1$. In the left panel, we set $R_{\rm Q}/R_{\rm M} = 0.1$, and in the right panel, we set $R_{\rm Q}/R_{\rm M} = 0.3$.} 
    \label{fig: light deflection plots}
\end{figure}

Another important observable variable is the gravitational lensing of light rays caused by the strong gravitational fields of black holes. Since the angular momentum is given by Eq. (\ref{eq: geodesics angular momentum}),  the geodesics of photons can be used to quantify the angular deflection of light in the coherent quantum GD hairy black hole geometry, reading 
\begin{equation}
    \dot \phi = \pm \frac{\dot r}{r \sqrt{\displaystyle\frac{r^2}{b^2} - f(r)}}. \label{eq: ODE of the light deflection}
\end{equation} 
When $\dot r = 0$, the orbit presents a turning point at radius $r = r_0$. Imposing this position in Eq. \eqref{scn}, and using  Eq. \eqref{eq: geodesics angular momentum}, it is possible to determine that the impact parameter $b$ can be written in terms of the turning point $r_0$ as
\begin{equation}
    b = \frac{r_0}{\sqrt{f(r_0)}}. \label{eq: impact parameter in the turning point}
\end{equation}
To compute the angle variation of light $\Delta \phi$ due to the presence of the quantum-corrected GD hairy black hole, we must integrate Eq. \eqref{eq: ODE of the light deflection}, assuming that the light ray comes from infinity, reaches the turning point $r_0$, and drifts off toward infinity in space. This yields:
\begin{equation}
    \Delta \phi = 2 \int_{r_0}^{\infty} \frac{dr}{r \sqrt{\displaystyle \frac{r^2}{b^2} - f(r)}}. \label{eq: integral of the light deflection}
\end{equation}
The integral in Eq. \eqref{eq: integral of the light deflection} is computed numerically due to the high complexity of the metric function. The results are shown in Fig. \ref{fig: light deflection plots}, where the light deflection angle $\Delta \phi_d = \Delta \phi - \pi$ is plotted in terms of the normalized impact parameter $b/R_{\rm M}$, with the influence of the hairy parameter $\alpha$.

Fig. \ref{fig: light deflection plots} shows the light deflection angle as a function of the normalized impact parameter $b/R_{\rm M}$ for the coherent quantum GD hairy black hole, compared with the classical RN case, and the hairless coherent quantum RN solution. In both panels, the classical RN light deflection is almost indistinguishable from the deflection from the coherent quantum RN solution. Increasing the GD hair parameter $\alpha$ enhances the deflection angle at small impact parameters, primarily in the strong-deflection regime (small impact parameters), whereas all curves converge at large $b/R_{\rm M}$. The left and right panels indicate that a larger charge increases the deviation from the classical RN behavior in the strong-lensing regime.

The observational properties studied here reveal that the GD hair charge causes relevant deviations from both the purely coherent quantum black hole model of \cite{Antonelli:2025mcv} and the classical RN black hole. This implies that astrophysical observations may be used to test the coherent quantum GD hairy black hole model.

\chapter{Scalar perturbations of coherent quantum hairy black holes}
\label{chap: QNM}

The first detection of gravitational waves (GWs) in 2015 opened a new window onto the Universe, marking the beginning of the era of gravitational-wave astronomy \cite{LIGOGW150914,LIGOScientific:2016emj,LIGOScientific:2016sjg,LIGOScientific:2017vwq,LIGOScientific:2017vox,LIGOScientific:2017bnn,LIGOScientific:2017ync,LIGOScientific:2018mvr}. Gravitational waves are propagating dynamical perturbations of the gravitational field governed by Einstein's field equations. Even though our current instruments have only detected gravitational waves produced during the coalescence of compact objects, namely black holes and neutron stars, one may consider perturbations of different spin fields propagating on a given background spacetime to be capable of generating gravitational waves. Some simpler examples are perturbations induced by probe fields or even particle motion.

Since the seminal works of Regge and Wheeler \cite{Regge:1957td}, black hole perturbation theory has been playing a fundamental role in understanding the properties of such compact objects. With the advent of gravitational-wave observations, the study of perturbative gravitational systems has become even more important, since we can directly investigate and constrain numerous properties of black holes and neutron stars through the detected signals, which is an important tool for testing and confronting alternative and extended theories of gravity \cite{Cardoso:2019rvt, Barack:2018yly}. However, describing the dynamics of spacetime in the strong-field regime remains a highly nontrivial problem.

Although gravitational perturbations are the physically relevant degrees of freedom associated with gravitational-wave signals, scalar perturbations provide a considerably simpler framework that preserves many of the essential mathematical features of the problem. Consequently, they are widely employed as a first step in the investigation of black-hole stability and quasinormal spectra. The main objective of this chapter is to explore the simplest setting of black-hole perturbation theory: perturbations induced by a massless scalar probe field propagating in the fixed background spacetime. Such perturbations do not correspond to the gravitational perturbations responsible for the emission of gravitational waves and therefore are not directly observable through gravitational-wave measurements. Nonetheless, they provide an important theoretical framework for understanding the characteristic oscillation spectrum of black holes, the so-called quasinormal modes (QNMs), and their dependence on the additional parameters. Throughout the following sections, we provide an overview of basic concepts regarding QNMs of black holes, and we end by applying these ideas to the coherent quantum GD hairy black hole model. The main goal here is to obtain the quasinormal spectrum of frequencies of the black hole and analyze deviations from the classical black hole models when the GD hairy parameter and the coherent quantum parameters are introduced.

\section{Quasinormal modes of black holes: A motivation}

A real astrophysical black hole can never be an isolated object. Typically, black holes are located in the centers of galaxies and/or have complex distributions of matter around them, such as galactic nuclei, accretion disks, strong magnetic fields, other stars, etc, and are therefore actively interacting with the outer environment. This leads to the conclusion that a real black hole, as simple as it might be, can never be fully described by its basic parameters and is always in a perturbed state \cite{Konoplya:2011qq}. 

In the framework of GR, QNMs arise as perturbations of stellar or black hole spacetimes. Such perturbations can be of different spins, which define their intrinsic nature (scalar, electromagnetic, Dirac, and gravitational perturbations). Unlike most idealized physical systems, perturbed black holes are intrinsically dissipative due to the presence of the event horizon, which acts like a one-way membrane of the system \cite{berti2016notes,Berti:2009kk}. As a consequence, black holes do not present normal mode oscillations, but instead their frequencies become quasinormal. This means that black hole oscillations are not stationary, which characterizes complex frequencies, with the real part acting as the actual frequency of oscillation, and the imaginary part representing the damping rate of the system \cite{Kokkotas:1999bd,Nollert:1999ji}. Another important consequence of the dissipative nature of perturbed black holes is that the system is asymmetric in time, and the associated boundary value problem is non-Hermitian. The corresponding eigenfunctions are usually not normalizable and, in general, do not form a complete set \cite{Berti:2009kk}.

Although first studied in the context of black hole perturbation theory, the concept of QNMs appears in a wide range of different physical systems. In particular, linear bound systems, subject to damping, show characteristic damped oscillations. An astrophysical example of such a system is the oscillations of stars when accounting for internal damping. Neutron stars specifically show damped oscillations even when the internal viscosity is ignored, since their perturbations lead to the emission of gravitational radiation \cite{Nollert:1999ji}. Other examples of physical systems that show quasinormal mode ringing include a vibrating string coupled to a surrounding medium, where energy is transmitted to infinity throughout the medium; a torsion fibre whose moment of inertia changes along the length; and laser and resonant leaky cavities. All of these systems can be described by a wave equation containing an additional potential or a variable refractive index \cite{Nollert:1999ji,Berti:2009kk}. 

Historically, black hole perturbation theory was pioneered by Regge and Wheeler \cite{Regge:1957td} in 1957, when they analyzed gravitational perturbations of the Schwarzschild geometry. Later in 1961, Newman and Penrose \cite{Newman:1961qr} developed a formalism to study gravitational radiation using spin coefficients, paving the way for the studies of QNMs of rotating black holes. In 1970, Zerilli \cite{Zerilli:1970wzz} extended the Regge--Wheeler analysis to general perturbations of a Schwarzschild black hole, showing that the perturbation equations can be reduced to a pair of Schrödinger-like equations, and applying this formalism to study the gravitational radiation emitted by an infalling particle \cite{Berti:2009kk}. In the late 1960's, Thorne and collaborators \cite{Thorne:1968zz,Thorne:1969rba} studied perturbations of relativistic stars, aiming at extending the known properties of Newtonian oscillation theory to GR, to estimate the frequencies and energy radiated as gravitational waves \cite{Kokkotas:1999bd}. In 1970, Vishveshwara \cite{Vishveshwara:1970zz} pointed out the QNMs of black holes when he conducted a numerical study of the scattering of gravitational waves by a Schwarzschild black hole, and found that, during a certain interval of time, the evolution of some initial perturbation is dominated by damped single-frequency oscillations. He found that the frequency and damping of such oscillations depend only on the black hole's parameters, being independent of the particular initial perturbation that excited them \cite{Nollert:1999ji, Berti:2009kk, Kokkotas:1999bd}. This is a very brief review of the foundational works on QNMs. Throughout this chapter, we will provide additional historical references of important works, but for a more detailed review of the QNMs research milestones (until 2009), see \cite{Berti:2009kk}.

The first detections of gravitational waves by the LIGO/Virgo collaboration have only been possible due to the theoretical study of QNMs of black holes. This has been a major milestone in the history of GR, mainly due to the fact that it has opened a new window to study the universe. Gravitational wave observations can be used to test GR and put constraints on theoretical models. Among some of the possibilities are: constrain equations of state of neutron stars \cite{Takami:2014zpa,Lackey:2014fwa,DelPozzo:2013ala,Bauswein:2012ya,Agathos:2015uaa,Read:2009yp,Walker:2024loo,Radice:2017lry}; estimate parameters of compact binary systems \cite{Berry:2014jja,Veitch:2014wba,Cutler:1994ys,Poisson:1995ef}; distinguish GR from modified theories of gravity and constrain alternative models \cite{Alves:2016iks,Alves:2010ms,Konoplya:2016pmh,Yagi:2009zm,Manfredi:2017xcv,Capozziello:2019klx,Belgacem:2017ihm,Gong:2017bru}; test the no-hair theorem and other aspects of GR black holes through black hole spectroscopy \cite{Isi:2019aib,Dreyer:2003bv,Berti:2005ys,Meidam:2014jpa,Berti:2015itd,Berti:2016lat}. Additionally, we expect that future, more sensitive detectors, such as the Einstein Telescope (ET), will impact our understanding of fundamental physics, cosmology, the early Universe, astrophysics of compact objects, the physics of matter under extreme conditions, and the dynamics of stellar collapse \cite{ET:2025xjr}.

More specifically, QNMs of black holes could be used to test the coherent quantum GD hairy black hole model. The reason is that the ringdown spectrum of QNMs is entirely determined by the underlying geometry, and as a consequence, small deviations from the Schwarzschild or Kerr metrics can leave characteristic imprints on the oscillation frequencies and damping times. The QNMs of GD hairy black holes have been recently studied. In \cite{Cavalcanti:2022cga}, the authors investigated scalar perturbations
of the classical GD hairy black hole and showed that the corresponding quasinormal frequencies differ from those of the Schwarzschild spacetime, demonstrating the influence of the GD hair on the effective scattering potential. In \cite{Guimaraes:2025jsh}, the authors studied gravitational perturbations of the classical GD hairy black hole solution and found deviations from the predictions of GR, implying that gravitational wave observations could potentially be used to probe GD black holes. More recently, the QNMs of coherent quantum black hole geometries have been analyzed \cite{Antonelli:2025mcv, Antonelli:2025yol}, and the authors showed that quantum corrections also modify the ringdown spectrum. These previous results motivate investigating how the combined effects of GD hair and coherent quantum corrections influence the QNM spectrum.

The coherent quantum GD hairy black hole solution corresponds to an electrically charged, static, and spherically symmetric spacetime. Due to the presence of electric charge, electromagnetic and gravitational perturbations are coupled, making a complete analysis of spin-1 and spin-2 perturbations considerably more involved. The goal here is to isolate the imprint of the quantum-corrected geometry itself. We therefore consider a minimally coupled, massless test scalar field propagating fixed on the background as an initial tool for analyzing QNMs. Although such scalar perturbations are not directly observable GW modes, they provide a clean and widely used probe of the effective geometry and allow us to quantify how the coherent quantum corrections and the GD hair modify the QNM spectrum. Since our main aim in this chapter is to show the unique signatures of coherent quantum hairy black holes compared to other geometries, we restrict ourselves to computing the QNMs of scalar perturbations. These can be treated as the QNMs of a minimally coupled, massless scalar field propagating in our fixed background. Throughout the next section, we detail the dynamics of scalar fields that correspond to perturbations over a fixed background.

\section{Scalar field perturbations}

Perturbations of a black hole spacetime can be performed in two ways: by adding fields to the black hole spacetime or by perturbing the black hole metric itself. In the linear approximation, i.e, when a field's amplitude is sufficiently small so it does not backreact on the background metric, the first type of perturbation is reduced to the propagation of fields in the background of a black hole \cite{Konoplya:2011qq}. In this section, we consider the dynamics of a scalar probe field $\psi$ evolving on a fixed spherically symmetric and static background, characterizing a perturbation of the first type, where the backreaction on the metric is neglected \cite{berti2016notes,Ferrari:2020nzo}. 

The covariant form of the equation of motion for a scalar field $\psi$ os mass $\mu$ in the background of the metric $g_{\mu \nu}$ is the general covariant Klein--Gordon equation
\begin{equation}
   (\Box - \mu^2) \psi = (\nabla^\nu \nabla_\nu - \mu^2) \psi = 0\, , \label{eq: klein gordon equation}
\end{equation}
where $\Box$ is the d'Alembertian operator in curved spacetime, and $\nabla_\nu$ is the covariant derivative. Using the standard identity of tensor algebra, the Klein--Gordon equation can be recast in the form
\begin{equation}
    \frac{1}{\sqrt{-g}} \partial_\nu (g^{\mu \nu} \sqrt{-g}\,  \partial_\mu \psi) - \mu^2 \psi = 0\, ,
\end{equation}
where $\sqrt{-g} = r^2 \sin \theta$ is the metric determinant of a generic spherically symmetric spacetime. Due to spacetime symmetry, the field should be independent of rotations. This suggests that it is possible to perform a spherical harmonic decomposition of the scalar field, i.e, to expand $\psi(t,r,\theta,\varphi$) in a basis of complex functions of the angular variables, the spherical harmonics $\{Y_{lm}(\theta, \varphi)\}$ \cite{berti2016notes,Ferrari:2020nzo}:
\begin{equation}
    \psi(t,r,\theta,\varphi) = \sum_{l=0}^{\infty} \sum_{m=-l}^l \frac{\Psi_{lm}^{s=0}(r)}{r} P_{lm}(\theta) \, e^{-i\omega t} \, e^{im\varphi}\, , \label{eq: decomposicao de psi em harmonicos esfericos}
\end{equation}
where the superscript in $\Psi^{s=0}_{lm}$ denotes that we are working with a spin-0 field, $Y_{lm} (\theta, \varphi) = P_{lm}(\theta) e^{im\varphi}$ are the standard scalar spherical harmonics, and the associated Legendre functions $P_{lm}(\theta)$ satisfy
\begin{equation}
    \frac{1}{\sin \theta} \partial_\theta (\sin \theta \, \partial_\theta P_{lm}) - \frac{m^2}{\sin^2\theta} P_{lm} = - l(l+1) P_{lm}\, .
\end{equation}
This is the most general possible decomposition of $\psi$, because the spherical harmonics are a complete orthonormal set of functions \cite{berti2016notes}. Inserting \eqref{eq: decomposicao de psi em harmonicos esfericos} into Eq. \eqref{eq: klein gordon equation}, we get the following radial wave equation for $\Psi_{lm}(r)$:
\begin{equation}
    f^2 \frac{d^2 \Psi_l^{s=0}}{dr^2} + f \, f'\frac{d\Psi_l^{s=0}}{dr} + \left[\omega^2 - \left(\mu^2 f + \frac{l(l+1)}{r^2} f + \frac{f}{r}\right)\right] \Psi_l^{s=0} = 0\, , \label{eq: radial equation of the scattering problem}
\end{equation}
where we can write $\Psi_l(r)$, omitting the azimuthal number $m$ from the index, because the differential equation does not depend on it due to the spherical symmetry \cite{berti2016notes}. Moreover, $f$ accounts for the time and radial coordinates of a spherically symmetric geometry, as written in the line element \eqref{eq: line element with f(r)}. At this point, we shall assume that the scalar field $\psi$ is massless, and we set $\mu = 0$. It is also useful to introduce the generalized tortoise coordinates $r_\star$. The coordinate $r_\star$ maps the semi-infinite region from the horizon to infinity into the $(-\infty, +\infty)$ region. This allows us to formulate the problem of black hole perturbations as a one-dimensional scattering problem over the real axis. The tortoise coordinate is defined as
\begin{equation}
    \frac{dr}{dr_\star} = f \, , \label{eq: tortoise coordinate definition}
\end{equation}
and implementing it into eq. \eqref{eq: radial equation of the scattering problem} we eliminate the first-order derivative and obtain the following radial equation:
\begin{equation}
    \frac{d^2 \Psi_l^{s=0}}{dr^2_\star} + [\omega^2 - V_0(r)] \Psi_l = 0\, . \label{eq: schoredinger like equation for the scalar field}
\end{equation}
The term $V_0(r)$ denotes a scalar potential that reads
\begin{equation}
    V_0(r) \equiv f \left[\frac{l(l+1)}{r^2} + \frac{f'}{r}\right]\, . \label{eq: potential for the scalar field}
\end{equation}

Eq. \eqref{eq: schoredinger like equation for the scalar field} has the same form as the time-independent Schrödinger equation for a quantum mechanical problem in one dimension. Because of this, Eq. \eqref{eq: schoredinger like equation for the scalar field} is often referred to as a Schrödinger-like equation for the QNMs of black holes. This implies that such an equation can be solved and analyzed with the standard methods developed for quantum mechanics. In particular, the scattering of a wave by a Schwarzschild black hole can be simply analyzed as the scattering of a wave packet off the effective potential given in Eq. \eqref{eq: potential for the scalar field} \cite{Ferrari:2020nzo}.

It is important to remark that the radial equation \eqref{eq: schoredinger like equation for the scalar field} and the associated scalar potential \eqref{eq: potential for the scalar field} specifically describe the dynamics of a massless scalar field. If one tries to describe perturbations of massless spin-1 and spin-2 fields, i.e, electromagnetic and gravitational perturbations, one will notice that obtaining the equations of motion is not as easy as separating the angular dependence for the scalar field. The angular separation can be performed using vector and tensor spherical harmonics. However, the process leads to a remarkable result: any perturbation induced by bosonic fields satisfies a single master equation, which reads \cite{berti2016notes}
\begin{equation}
    \frac{d^2 \Psi^{s}_l}{dr^2_\star} + [\omega^2 - V_s] \Psi^s_l = 0\, , \label{eq: master equation for QNM}
\end{equation}
where $s$ denotes the field's spin, and we can generalize the effective potential of the disturbing field for $s=0,1,2$ as
\begin{equation}
    V_s = f \left[\frac{l(l+1)}{r^2} + \frac{f'(1-s^2)}{r}\right]\, . \label{eq: master effective potential}
\end{equation}
When $s=1$, the effective potential \eqref{eq: master effective potential} corresponds to the Maxwell field, and when $s=2$ we obtain the effective potential of the gravitational perturbations of the axial type, derived by Regge and Wheeler \cite{Konoplya:2011qq}. Since we are interested purely in scalar perturbations, our main objective here is to solve Eq. \eqref{eq: schoredinger like equation for the scalar field}, which is simply the master equation \eqref{eq: master equation for QNM} when we set $s=0$. From now on, we drop the $s=0$ subscript and superscript to simplify the notation.

\section{Defining QNMs and their main properties}

In spherically symmetric spacetimes, the study of black hole perturbations due to linearized fields of spin $s$ can be reduced to the study of the differential equation \eqref{eq: master equation for QNM}. The QNMs of black holes are solutions of the wave equation \eqref{eq: master equation for QNM}, and to determine the solutions of this ODE, we must impose physically motivated boundary conditions \cite{Berti:2009kk,Konoplya:2011qq}. 

At the event horizon, the tortoise coordinate goes to ($r_\star \to -\infty$), and the boundary condition is a requirement of the pure ingoing waves. Typically, as $r_\star \to - \infty$, the potential $V \to 0$; in this limit, the solutions to the wave equation \eqref{eq: master equation for QNM} behave as
\begin{equation}
    \Psi \sim e^{-i\omega(t + r_\star)}\, ,  \qquad r_\star \to -\infty \; (r \to r_+)\, , \label{eq: boundary condition at the horizon}
\end{equation}
where the plus sign in the exponential argument represents the ingoing modes \cite{Berti:2009kk}. Another boundary condition is imposed at spatial infinity ($r_\star \to +\infty$). For asymptotically flat spacetimes, the metric at spatial infinity tends to the Minkowski metric, and therefore the potential for wave propagation is zero in that region. In terms of the master equation \eqref{eq: master equation for QNM}, the potential must be zero at infinity, a condition fulfilled by requiring
\begin{equation}
    \Psi \sim e^{-i\omega(t - r_\star)}\, , \qquad r_\star \to +\infty \; (r \to \infty)\, . \label{eq: boundary condition at infinity}
\end{equation}
This condition discards unphysical waves entering the spacetime from infinity, in a way that we account only for pure outgoing waves \cite{Konoplya:2011qq, berti2016notes, Berti:2009kk}.

The main difference between QNM problems and other physical problems involving small oscillations is that, in the context of black hole perturbation theory, the system is dissipative. The reason for that is that waves can escape either into infinity or into the black hole. This makes an expansion into normal modes impossible. There is therefore a discrete infinity of QNMs, which are defined as eigenfunctions satisfying the described boundary conditions \cite{Berti:2009kk, Kokkotas:1999bd, Nollert:1999ji}. Recalling that $\Psi \sim e^{-i\omega t}$, the corresponding eigenfrequencies can be written in the general complex form:
\begin{equation}
    \omega = \omega_R - i \omega_I\, .
\end{equation}
The component $\omega_R$ denotes the real oscillation frequency, and $\omega_I$ is the imaginary part, which is proportional to the damping rate of the mode. Positive values of $\omega_I$ denote a damping in $\Psi$, while negative values denote instability \cite{Konoplya:2011qq}. One usually sorts the QNM frequencies by the magnitude of the imaginary part and labels them by the (integer) overtone number $n$. The fundamental mode $n=0$ is the least damped mode, and being very long-lived, is usually the one that dominates the ringdown waveform \cite{Berti:2009kk}.

Another important aspect of QNMs of non-AdS black holes is that they do not form a complete set of wavefunctions. As a consequence, the signal cannot be represented as a sum over the QNMs all of the time, since these modes are quasistationary states that decay exponentially with time and are excited only at a particular instant in time. For asymptotically AdS black holes, due to their special boundary conditions, QNMs dominate all the time \cite{Berti:2009kk, Konoplya:2011qq}. Quasinormal frequencies also do not depend on the specific perturbation that acts upon the black hole or the field surrounding it. For that reason, QNMs completely determine the black hole's parameters and are therefore called fingerprints of black holes. Specifically because of this trait, QNMs make a really important tool for probing hairy black holes and other corrections to the black hole's geometry \cite{Konoplya:2011qq}.  

\section{The WKB approximation}

To determine the QNMs of a perturbed black hole and compute their frequencies, one must solve the eigenvalue problem represented by the wave equation \eqref{eq: master equation for QNM}, with the boundary conditions specified by Eq. \eqref{eq: boundary condition at the horizon} at the horizon, and by Eq. \eqref{eq: boundary condition at infinity} at spatial infinity \cite{Berti:2009kk}. Even though there is no universal prescription to compute QNMs, the wave equation can be solved using many familiar numerical and semi-analytical methods from non-relativistic quantum mechanics, in particular from scattering theory \cite{berti2016notes}.

The first semi-analytic formula for finding QNMs was suggested by B. Mashhoon in 1983 \cite{Mashhoon:1982im}, and it was based on reducing the potential to the inverse Pöschl--Teller potential \cite{Poschl:1933zz}. Later in 1984, Ferrari and Mashhoon \cite{Ferrari:1984zz} showed that such a reduction is capable of yielding an exact calculation of QNMs for some spacetimes. A year later, in 1985, B. Schutz and C. M. Will \cite{Schutz:1985km} applied the Wentzel--Kramers--Brillouin (WKB) approximation to the problem of scattering around black holes. Their derivation and results are closely related to the Bohr--Sommerfeld quantization rule from quantum mechanics. They used the WKB expansion at both asymptotic regions, near the event horizon and at spatial infinity, and matched them near the peak of the effective potential with a Taylor expansion. At first-order WKB, the Schutz--Will formula reproduced the Mashhoon formula, yielding estimated quasinormal frequencies with about 6\% accuracy \cite{Konoplya:2019hlu,Berti:2009kk}.

In the following years, different authors developed higher-order WKB formulas aiming at improving the method's accuracy. In 1986, Iyer and Will \cite{Iyer:1986np} developed a third-order WKB extension that improved the accuracy for the fundamental mode up to fractions of one percent. In 2003, Konoplya \cite{Konoplya:2003ii} extended the WKB formula to the sixth order, and more recently, in 2017, Matyjasek and Opala \cite{Matyjasek:2017psv} increased the accuracy of the WKB approach through the usage of the Padé approximation, yielding a thirteenth-order expansion. A more detailed review on the history of the WKB and other semi-analytical methods for computing QNMs can be found in \cite{Konoplya:2019hlu}, and for details on other approaches, can be found in \cite{Konoplya:2011qq}.

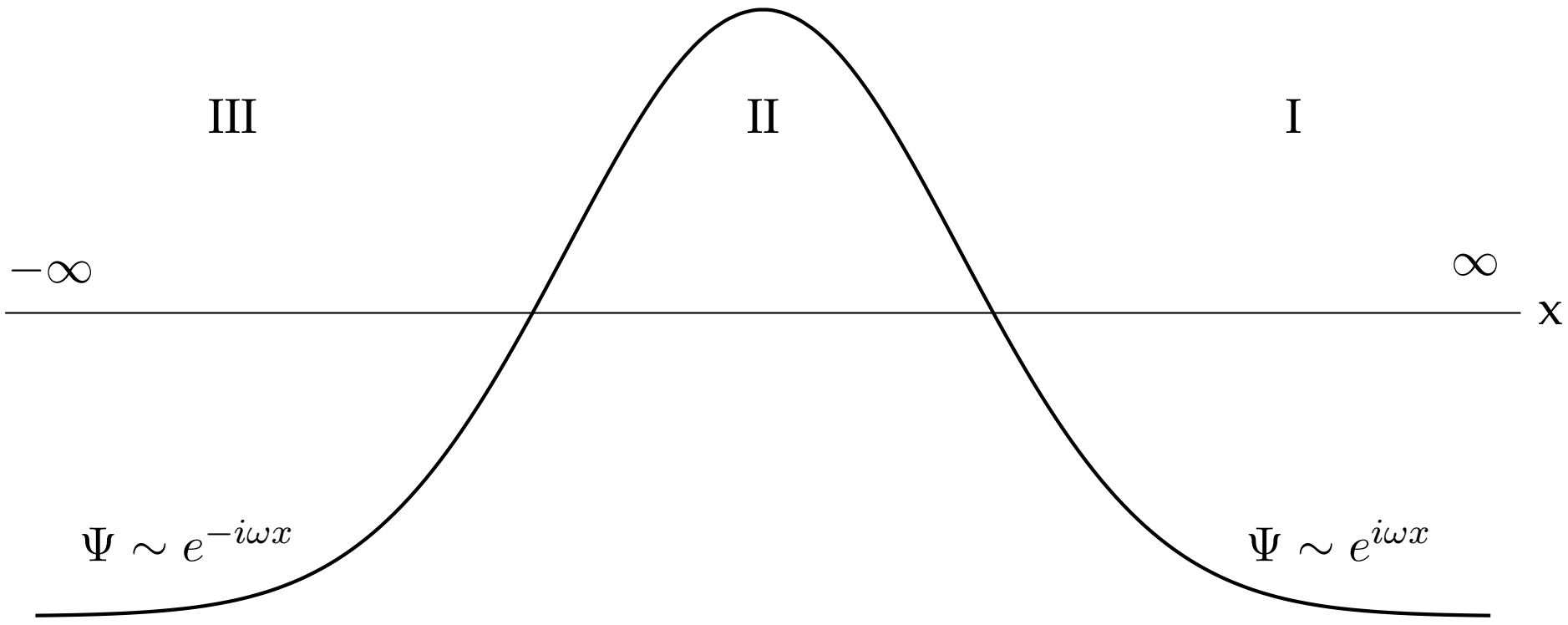
\begin{figure}[h]
    \centering
    \begin{tikzpicture}[scale=1.2]
        
        % 1. Desenhando o eixo x horizontal
        \draw (-5, -0.5) -- (5, -0.5) node[right] {x};
        
        % 2. Adicionando os limites do eixo x (-infinito e infinito)
        \node[below] at (-4.7, 0) {$-\infty$};
        \node[below] at (4.7, 0) {$\infty$};
        
        % 3. Desenhando a barreira de potencial (Gaussiana deslocada)
        % A função usada é y = 4*exp(-0.3*x^2) - 2.5
        % Isso cria um pico positivo no centro e caudas negativas
        \draw[thick, domain=-4.8:4.8, samples=100, smooth] 
            plot (\x, {4*exp(-0.3*\x*\x) - 2.5});
        
        % 4. Adicionando os rótulos das Regiões (I, II, III)
        % As posições (x, y) foram ajustadas para ficar acima do eixo x
        \node at (3.5, 0.8) {I};
        \node at (0, 0.8) {II};
        \node at (-3.5, 0.8) {III};
        
        % 5. Adicionando as funções de onda nos cantos inferiores
        \node at (-3.8, -2) {$\Psi \sim e^{-i\omega x}$};
        \node at (3.8, -2) {$\Psi \sim e^{i\omega x}$};
        
    \end{tikzpicture}
    \caption{A schematic representation of the effective potential barrier of the scattering problem. Here we see the three regions separated by the turning points.}
    \label{fig: potential barrier WKB}
\end{figure}

Throughout this section, we shall review the basic aspects of the WKB approach, which is the method selected for computing the QNMs of the coherent quantum GD hairy black hole undergoing scalar field perturbations. The WKB method can be used for effective potentials that have the form of a potential barrier and take constant values at the event horizon and spatial infinity. The method's core relies on matching the asymptotic solutions at these two boundaries with the Taylor expansion near the potential's peak through the two turning points \cite{berti2016notes,Konoplya:2011qq}. The first step is to rewrite Eq. \eqref{eq: master equation for QNM} in a slightly different form:
\begin{equation}
    \frac{d^2 \Psi}{dx^2} + Q(x) \Psi(x) = 0\, . \label{eq: wave equation for the WKB method}
\end{equation}
Here $\Psi(x)$ is the one-dimensional radial function of the perturbation, and we identify $x = r_\star$ and $Q(x) = \omega^2 - V$ by comparing it to Eq. \eqref{eq: master equation for QNM}. The function $Q(x)$ is an effective potential that has the form of a potential barrier with a single peak, approaching negative constants as $x \to \pm \infty$, as represented in Figure \ref{fig: potential barrier WKB}.

The domain of definition of $Q(x)$ can be separated into three regions, as shown in Figure \ref{fig: potential barrier WKB}: a region I, to the right of the turning point $Q(x_I) = 0$, a region III, to the left of the turning point $Q(x_{III}) = 0$, and a region II, which is an intermediate region where $x_I > x > x_{III}$. Despite being constant in both limits, the function $Q(x)$ is not necessarily the same on both ends. Furthermore, it always rises to a peak in the vicinity of $x=0$ (for a Schwarzschild black hole, for example, the maximum is located at $r \simeq 3M$) \cite{berti2016notes}. The asymptotic WKB expansions in both infinities have the following general form:

\begin{equation}
    \Psi \sim \exp\left(\sum_{n = 0}^{\infty} \frac{S_n(x) \epsilon^n}{\epsilon}\right)\, , \label{eq: asymptotic WKB expansion with epsilon}
\end{equation}
where we introduce the WKB parameter $\epsilon$ in order to track orders of the WKB expansion \cite{Konoplya:2011qq}. Substituting the expansion \eqref{eq: asymptotic WKB expansion with epsilon} into the wave equation \eqref{eq: wave equation for the WKB method}, we can find
\begin{gather}
    S_0(x) = \pm i \int^x Q(\eta)^{1/2} d\eta\, ,\label{eq: S0 for the WKB method}\\[8pt]
    S_1(x) = -\frac{1}{4} \ln{Q(x)}\, .
\end{gather}

The $\pm$ sign present in Eq. \eqref{eq: S0 for the WKB method} represents the possibility to consider either incoming or outgoing waves at either of the infinities, $x \to \pm \infty$. The region I in Figure \ref{fig: potential barrier WKB} corresponds to the spatial infinity, where $x \to + \infty$. In this region, $Q(x) \to \omega^2$ in the dominant order, so that $S_0 \to +i\omega x$ for the outgoing to infinity wave, and $S_0 \to - i \omega x$ for the incoming infinity wave. We can write these solutions for region I as
\begin{equation}
    \Psi_+^{I} \sim e^{+i \omega x}\, , \qquad \Psi_-^{I} \sim e^{-i\omega x}\, , \qquad x \to +\infty \, .
\end{equation}
Defining $Z^{I}_{in}$ and $Z^{I}_{out}$ as the amplitudes of the ingoing and outgoing waves of region I, respectively, we can write a general solution for the wave equation in that region as
\begin{equation}
    \Psi_I \sim Z^{I}_{in} \Psi_-^{I} + Z^{I}_{out} \Psi_+^{I}\, .
\end{equation}
Analogously, region III of Figure \ref{fig: potential barrier WKB} represents the infinity corresponding to the event horizon. This means that when $x \to -\infty$, we can write $S_0 \to +i\omega x$ for the wave incoming from the event horizon, while $S_0 \to - i \omega x$ represents a wave outgoing to the event horizon. These solutions can be written as
\begin{equation}
    \Psi_+^{III} \sim e^{+i \omega x}\, , \qquad \Psi_-^{III} \sim e^{-i\omega x}\, , \qquad x \to -\infty \, .
\end{equation}
Associating the amplitudes $Z^{III}_{in}$ and $Z^{III}_{out}$ to the ingoing and outgoing waves in region III, the general solution for the horizon infinity can be written as \cite{Konoplya:2011qq}
\begin{equation}
    \Psi_{III} \sim Z^{III}_{in} \Psi_+^{III} + Z^{III}_{out} \Psi_-^{III}\, .
\end{equation}
The amplitudes at $+\infty$ are connected with the amplitudes ate $-\infty$ through the linear matrix relation:
\begin{equation} \label{eq: S matrix general form}
    \begin{pmatrix}
        Z^{III}_{out} \\
        Z^{III}_{in}
    \end{pmatrix} = 
    \begin{pmatrix}
        S_{11} & S_{12} \\
        S_{21} & S_{22} 
    \end{pmatrix}
    \begin{pmatrix}
        Z^{I}_{out} \\
        Z^{I}_{in}
    \end{pmatrix}\, .
\end{equation}
The next step is the matching between both WKB solutions of the form \eqref{eq: asymptotic WKB expansion with epsilon} in regions I and III with a proper solution for region II throughout the two turning points $x_I$ and $x_{III}$ where $Q(x_I) = Q(x_{III}) = 0$. \cite{Konoplya:2011qq}. If both the turning points are close enough, i.e, if $\omega^2 \sim V_{\text{max}}$, where $V_{\text{max}}$ is the peak of the potential, the solution in region II can be well approximated by the Taylor expansion
\begin{equation}
    Q(x) = Q_0 + \frac{1}{2} Q''_0 (x-x_0)^2 + \mathcal{O}(x-x_0)^3\, ,
\end{equation}
where $x_0$ is the point where $Q(x)$ reaches its maximum, $Q(x) = Q(x_0)$, and $Q''_0$ is the second derivative at the point $x=x_0$. Introducing the new functions
\begin{gather}
    k \equiv \frac{1}{2} Q_0''\, , \qquad t = (4k)^{1/4} e^{i\pi/4} (x-x_0)\, ,\\[8pt]
    \nu + \frac{1}{2} = -\frac{iQ_0}{\sqrt{2Q''_0}}\, , 
\end{gather}
we can rewrite the wave equation \eqref{eq: wave equation for the WKB method} as
\begin{equation}
    \frac{d^2 \Psi}{dt^2} + \left(\nu + \frac{1}{2} - \frac{1}{4} t^2\right)\Psi = 0\, .
\end{equation}
The general solution of this equation can be expressed in terms of parabolic cylinder functions $D_{\nu}(t)$ as
\begin{equation}
    \Psi = AD_\nu(t) + BD_{-\nu - 1}(it)\, .
\end{equation}
Using the asymptotic behavior of the parabolic cylinder functions and relating to the matching conditions, we can find the elements of the S-matrix in Eq. \eqref{eq: S matrix general form} as \cite{Konoplya:2011qq}
\begin{equation}
    \begin{pmatrix}
        Z^{III}_{out} \\
        Z^{III}_{in}
    \end{pmatrix} = 
    \begin{pmatrix}
        e^{i\pi \nu} & \frac{iR^2 e^{i\pi \nu} (2\pi)^{1/2}}{\Gamma(\nu + 1)}\\
        \frac{R^{-2} (2\pi)^{1/2}}{\Gamma(-\nu)} & -e^{i\pi \nu} 
    \end{pmatrix}
    \begin{pmatrix}
        Z^{I}_{out} \\
        Z^{I}_{in}
    \end{pmatrix}\, ,
\end{equation}
where
\begin{equation}
    R = (\nu + 1)^{(\nu+1/2)/2} e^{-(\nu + 1/2)/2}\, .
\end{equation}
The boundary conditions for the QNMs of a black hole ensure that we cannot have waves being reflected by the horizon, nor waves coming from infinity. This leads us to conclude that $Z^{I}_{in} = Z^{III}_{out} = 0$. Such conditions can only be satisfied if 
\begin{equation}
    \Gamma(-\nu) = \infty\, ,
\end{equation}
which leads us to conclude that $\nu$ must be an integer. Therefore, the leading order WKB approximation yields a formula analogous to a Bohr--Sommerfeld quantization rule defining the QNM frequencies \cite{Konoplya:2011qq, berti2016notes}
\begin{equation}
    n + \frac{1}{2} = -\frac{iQ_0}{\sqrt{2 Q_0''}}\, , \qquad n = 0,1,2,\dots \, .\label{eq: WKB primeira ordem}
\end{equation}
Eq. \eqref{eq: WKB primeira ordem} gives us the complex QNMs labeled by an overtone number $n$ at the first WKB order \cite{Schutz:1985km, Konoplya:2011qq}. As previously mentioned, higher-order corrections to this parabolic approximation have been computed. For the quasinormal mode analysis of the coherent quantum GD hairy black hole, we shall apply the third-order WKB expansion as derived by Iyer and Will \cite{Iyer:1986np}. Their result allows one to write the quasinormal frequencies as \cite{berti2016notes}
\begin{eqnarray}
    \omega^2 = \left[V + \sqrt{(-2V^{(2)})} \Gamma\right] - i \sqrt{\delta (-2V^{(2)})} \,(1 + \Omega)\, , \label{eq: third order WKB}
\end{eqnarray}
where
\begin{eqnarray}
  \!\!\!  \!\!\!\!\!\!\!\!\!\Gamma &=& \frac{1}{\sqrt{-2 V^{(2)}}} \left[\frac{1}{8} \left(\frac{V^{(4)}}{V^{(2)}}\right) \left(\frac{1}{4} + \delta \right)
    - \frac{1}{288}\left(\frac{V^{(3)}}{V^{(2)}}\right)^2 (7 + 60 \delta)   \right]\, ,\nonumber\\[8pt]
  \!\!\!\!\!\!\!\!\!\!\!\!  \Omega &=& -\frac{1}{2V^{(2)}} \Biggl[\frac{5}{6912} \left(\frac{V^{(3)}}{V^{(2)}}\right)^4 (77 + 188\delta) - \frac{1}{134}\left(\frac{(V^{(3)})^2 V^{(4)}}{(V^{(2)})^3} (51 + 100\delta)\right)\nonumber \\
   \!\!\!\!\!\!\!\!\! &&+ \frac{(67 + 68\delta)}{2304} \left(\frac{V^{(4)}}{V^{(2)}}\right)^2
    +\frac{1}{288} \left(\frac{V^{(3)} V^{(5)}}{(V^{(2)})^2}\right)(19 + 28\delta) - \frac{1}{288} \left(\frac{V^{(6)}}{V^{(2)}}\right) (5 + 4 \delta)  \Biggl]\, ,
\end{eqnarray}
and
\begin{eqnarray}
    \delta = \left(\frac{1}{2} + n\right)^2\, .
\end{eqnarray}

To extend the WKB formula to higher orders, one must take higher orders in the $\epsilon$ WKB series \eqref{eq: asymptotic WKB expansion with epsilon} and take the appropriate number of consequent terms in the Taylor expansion. Since the S-matrix \eqref{eq: S matrix general form} depends only on $\nu$, its elements can be found simply by solving the interior problem in region II at higher orders in $\epsilon$ \cite{Iyer:1986np}, without needing to explicitly match the interior solution with WKB solutions in regions I and III at all the same orders \cite{Konoplya:2011qq}. 

\section{Scalar ringdown of Schwarzschild black holes}

Having covered the basic theory of QNMs of black holes under scalar field perturbations and the WKB approach, we now proceed to show that it can be used to calculate the quasinormal frequencies of the most basic case of black hole perturbation theory: a Schwarzschild black hole undergoing a scalar field perturbation. Let us recall that the Schwarzschild metric components are shown in the line element \eqref{eq: Schwarzschild metric}. From now on, we shall use geometric units, setting $G_{\textsc{n}} = 1$. According to the adopted notation, we name $f(r)$ the time component, and we immediately see that 
\begin{eqnarray}
    f(r) = 1 - \frac{2M}{r}\, .
\end{eqnarray}
Upon solving the Klein--Gordon equation for the massless probe scalar field, we found that the wave equation that describes the dynamics of the field $\Psi$ was given by Eq. \eqref{eq: schoredinger like equation for the scalar field}. For convenience, we rewrite the wave equation here, omitting the $s=0$ superscript:
\begin{eqnarray}
    \frac{d^2 \Psi_l}{dr_\star^2} + [\omega^2 - V_0(r)] \Psi_l = 0\, .
\end{eqnarray}
The tortoise coordinate $r_\star$ was defined in \eqref{eq: tortoise coordinate definition}, and according to it, one can easily integrate the differential equation to find that in the Schwarzschild geometry $r_\star$ is given as
\begin{eqnarray}
    r_\star = r + 2M \ln{\left|\frac{r}{2M} - 1\right|}\, .
\end{eqnarray}
Furthermore, the effective scalar potential $V_0(r)$ for the Schwarzschild geometry is defined, according to \eqref{eq: master effective potential}, as
\begin{eqnarray}
    V_0(r) = \left(1 - \frac{2M}{r}\right) \left(\frac{l(l+1)}{r^2} + \frac{2M}{r^3}\right)\, .
\end{eqnarray}
Taking the limit of flat spacetime ($M=0$), the effective potential reduces to the classical centrifugal term $V_0(r) = l(l+1)/r^2$, which is a monotonically decreasing function. This shows that the scalar field indeed propagates in the Schwarzschild background as a wave scattered by the effective potential \cite{Ferrari:2020nzo}. 
\begin{figure}[h!]
    \centering
    \includegraphics[width=0.6\linewidth]{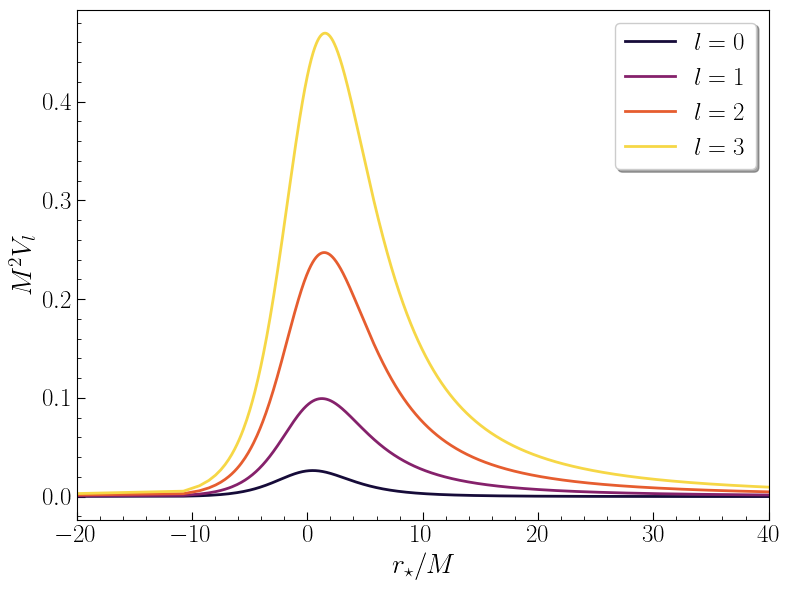}
    \caption{Effective potential $V_0(r)$ for scalar perturbations on a Schwarzschild black hole in tortoise coordinates for different values of $l$.}
    \label{fig:Schwarzschild effective potential}
\end{figure}

The effective potential of a Schwarzschild black hole in terms of the tortoise coordinate is plotted and shown in Figure \ref{fig:Schwarzschild effective potential} for different values of $l$. We notice that it resembles what was described as expected for the effective potential of the scattering problem: A potential barrier, with a maximum point near the origin, that reaches a constant value as $r_\star \to \pm \infty$. For the Schwarzschild black hole case, we notice that both near the horizon ($r_\star \to -\infty$) and at spatial infinity ($r_\star \to +\infty$), the potential goes to zero. Moreover, it can also be shown that the scalar potential has an analytical expression for the position of its maximum value, given as
\begin{eqnarray}
    r_{\text{max}} = \frac{3l(l+1) + \sqrt{l(l+1)(9l(l+1)+14) + 9} - 3}{2l(l+1)} M\, .
\end{eqnarray}
One notices that in the $l \to \infty$ limit, the maximum's location coincides with the location of the photon sphere, that is, the light ring at $r = 3M$ \cite{Ferrari:2020nzo}.

As briefly detailed in the last sections, there is a wide range of semi-analytical methods available in the literature that allow us to compute the QNMs of black holes. Since the effective potential consists of a single smooth barrier, the WKB approximation provides an efficient method for the calculation. Particularly, we shall apply the third-order WKB method to find the quasinormal frequencies for scalar perturbations of the Schwarzschild black hole, reproducing the results of Iyer and Will \cite{Iyer:1986np,Iyer:1986nq}. By applying the formula \eqref{eq: third order WKB}, we obtain the quasinormal frequencies displayed in Table \ref{tab: QNM Schwarzschild} for different combinations of the numbers $l$ and $n$, until $l=3$. Notice that the frequencies are displayed in $2M\omega$ units, which is a commonly used representation in the literature. 

\begin{table}[h!]
    \centering
    \renewcommand{\arraystretch}{1.3}
    \setlength{\tabcolsep}{20pt}
    \begin{tabular}{llc}
        \toprule
        $l$ &
        $n$ &
        $2M\omega$\\
        \midrule
        0 & 0 & $0.2093-0.2304i$\\
        1 & 0 & $0.5822-0.1960i$\\
        1 & 1 & $0.5244-0.6149i$\\
        2 & 0 & $0.9664-0.1936i$\\
        2 & 1 & $0.9264-0.5916i$\\
        2 & 2 & $0.8633-1.0070i$\\
        3 & 0 & $1.3500-0.1930i$\\
        3 & 1 & $1.3210-0.5847i$\\
        3 & 2 & $1.2700-0.9882i$\\
        3 & 3 & $1.2040-1.4020i$\\
        \bottomrule
    \end{tabular}
    \caption{QNM frequencies ($2M\omega$) for the scalar perturbations of a Schwarzschild black hole using the third-order WKB approximation.}
    \label{tab: QNM Schwarzschild}
\end{table}
Considering that the quasinormal frequencies are written as $\omega = \omega_R - i \omega_I$, by the values in Table \ref{tab: QNM Schwarzschild}, we verify that for every pair of $l$ and $n$, we obtain $\text{Re}(\omega) > 0$ and $\text{Im}(\omega) > 0$. In particular, the positive values of the imaginary frequencies indicate that the oscillations are damped for the scalar perturbations of the Schwarzschild black hole. The damping time can be simply obtained by calculating $\tau = 1/|\text{Im}(\omega)|$. The results displayed in Table \ref{tab: QNM Schwarzschild} will be particularly important when we compare the quasinormal frequencies of the coherent quantum GD hairy black hole to the Schwarzschild case. By comparing the results, we shall be able to evaluate whether the additional parameters of the modified geometry affect the quasinormal spectra or not. 

\section{Scalar ringdown of the coherent quantum GD hairy black hole}

The main motivation for studying the QNMs of the coherent quantum GD hairy black hole is that the ringdown spectrum of a black hole is entirely determined by the underlying geometry \cite{Kokkotas:1999bd, Berti:2009kk}. As a consequence, even small deviations from the Schwarzschild or Kerr metrics can leave characteristic imprints on the oscillation frequencies and damping times, making QNMs a valuable tool for testing the coherent quantum GD hairy black hole, which combines two distinct sources of geometric modifications. The GD scalar hair, which alters the exterior gravitational field, and coherent quantum corrections, which regularize the near-horizon and interior regions. Since these two parameters affect different sectors of the quantum hairy GD geometry, it is not evident whether they produce independent, competing, or even complementary signatures in the QNM spectrum. The main goal of this section is therefore to investigate how their interplay modifies the effective scattering potential and the corresponding ringdown frequencies.

As mentioned in the first section of this chapter, in \cite{Cavalcanti:2022cga} the authors investigated the scalar perturbations and the QNMs of the GD hairy black hole, while in \cite{Antonelli:2025mcv,Antonelli:2025yol} the authors investigated QNMs of coherent quantum black holes for different perturbation spins. Since the coherent quantum GD hairy black hole represents an electrically charged solution, we choose to simplify the analysis in two ways. The first is to simply restrict ourselves to scalar perturbations. The second is to reduce the metric \eqref{eq: quantum + hairy metric} to a Schwarzschild-like geometry, using the DEC conditions imposed over the hair charges \eqref{eq: bounding condition for Q} and \eqref{eq: bounding condition for ell}. This second simplification is motivated by the fact that the most general solution of the coherent quantum GD hairy black hole is a spacetime defined by the parameters $(M,\alpha, Q, \ell, R_{\rm s})$, which are respectively the black hole mass, the three primary hair charges, and the size of the quantum core. If we set $M =1$ and saturate the inequalities \eqref{eq: bounding condition for Q} and \eqref{eq: bounding condition for ell}, the charges $Q$ and $\ell$ are written in terms of $\alpha$. Such restriction reduces the system's degrees of freedom, in a way that the spacetime parameters are now defined only by $(\alpha, R_{\rm s})$, and the metric function can be recast as
\begin{align}
    f(r,\alpha, R_{\rm s}) &= 1 - \frac{R_{\rm M}}{r} \left(1 + \frac{\alpha}{2e^2}\right) \operatorname{erf} \left(\frac{r}{R_{\rm s}}\right) + \frac{2 \alpha R_{\rm M}^2}{r \, R_{\rm s}\, e^2} \,\operatorname{F}\left(\frac{r}{R_{\rm s}}\right) + \nonumber\\[8pt]
    &+\frac{\alpha R_{\rm M}}{4r} \, e^{R_{\rm s}^2/R_{\rm M}^2} \left[e^{2r/R_{\rm M}} \operatorname{erfc}\left(\frac{R_{\rm s}}{R_{\rm M}} + \frac{r}{R_{\rm s}}\right) - e^{-2r/R_{\rm M}} \operatorname{erfc}\left(\frac{R_{\rm s}}{R_{\rm M}} - \frac{r}{R_{\rm s}}\right)\right]. \label{eq: metric function for qnm}
\end{align}

\begin{figure}[h]
    \centering
    \includegraphics[width=0.6\linewidth]{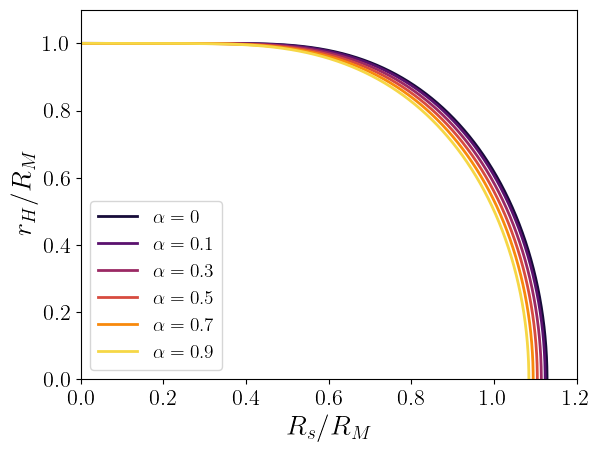}
    \caption{Event horizon position relative to the quantum core size of a coherent quantum hairy black hole, described by the metric \eqref{eq: metric function for qnm}, for different values of $\alpha$.}
    \label{fig:horizon_radius}
\end{figure}

The black hole's event horizon position is an important feature when analyzing its QNMs, since the tortoise coordinate $r_\star$ maps the semi-infinite region from the horizon to infinity into the $(-\infty, +\infty)$ region \cite{Konoplya:2011qq}. When considering the spacetime described by the metric function \eqref{eq: metric function for qnm}, the event horizon can be found by computing  $f(r_H,\alpha, R_{\rm s}) = 0$, which has no analytical solution, although it can be solved numerically. Fig.  \ref{fig:horizon_radius} depicts the dependence of $r_H/R_{\rm M}$ with respect to $R_{\rm s}/R_{\rm M}$ for some values of $\alpha$. It is interesting to notice that for $0 < R_{\rm s}/R_{\rm M} \lesssim 0.4$ the event horizon remains practically unaltered relative to the Schwarzschild radius. However, it is important to emphasize that even for low values of $R_{\rm s}/R_{\rm M}$, the event horizon cannot be considered precisely $r_H = 2$, due to the influence of the hair parameter $\alpha$, which slightly shifts the horizon radius upwards. The dependence of $\alpha$ becomes more noticeable with increasing values of the quantum core size, until it reaches a point where $R_{\rm s}$ surpasses the corresponding horizon. This suggests that such geometry could describe black hole mimickers under certain conditions, which is a feature found in other coherent quantum black hole models (see, e.g, Ref. \cite{Antonelli:2025yol}). \textcolor{black}{In particular, once the quantum core exceeds the event-horizon radius, no trapped region exists despite the object remaining compact and regular. Such configurations resemble horizonless compact objects, whose quasinormal spectra are expected to differ qualitatively from those of genuine black holes.}

\begin{figure}[ht]
    \centering
    % --- PRIMEIRA LINHA ---
    % Note que aqui usamos o comando \subfigure e não um ambiente
    \subfigure[\;$l=0$.]{
        \includegraphics[width=0.45\textwidth]{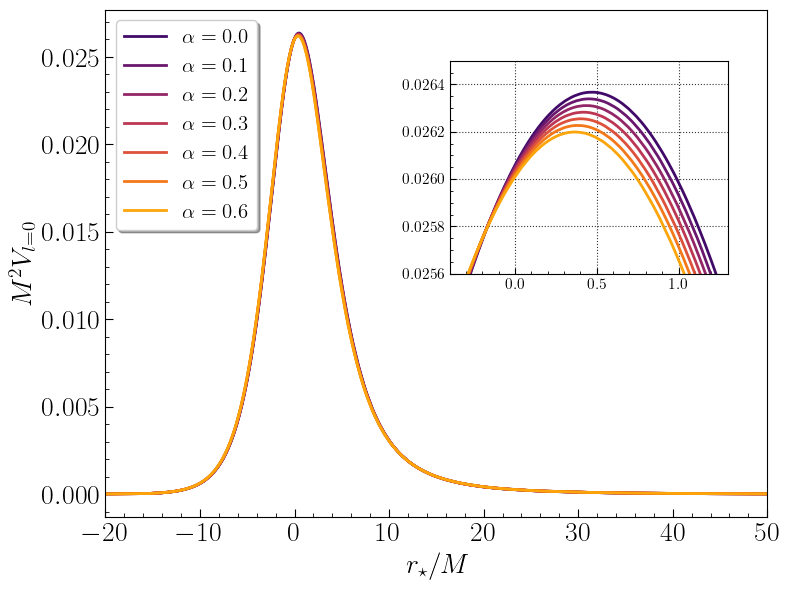}
        \label{fig:l=0}
    }
    \hfill
    \subfigure[\;$l=1$.]{
        \includegraphics[width=0.45\textwidth]{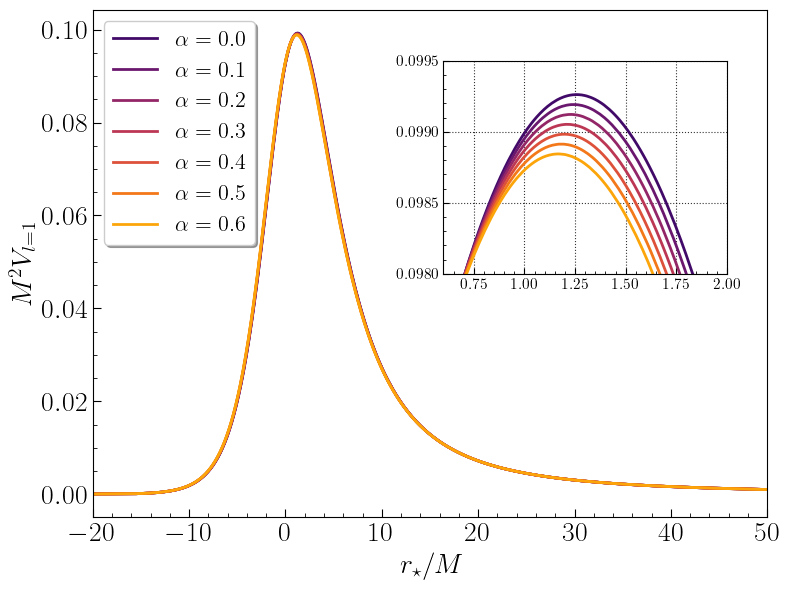}
        \label{fig:l=1}
    }
    
    \vspace{0.5cm} % Espaço entre as linhas
    
    % --- SEGUNDA LINHA ---
    \subfigure[\;$l = 2$.]{
        \includegraphics[width=0.45\textwidth]{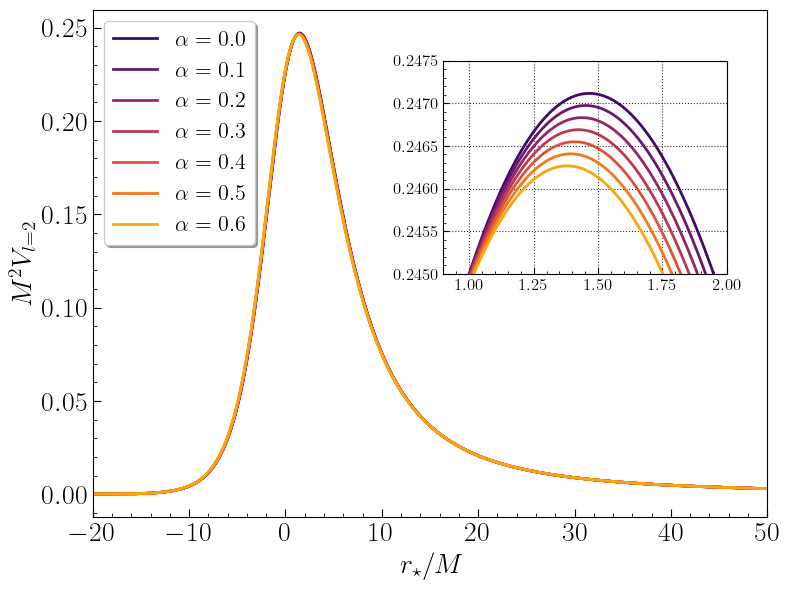}
        \label{fig:l=2}
    }
    \hfill
    \subfigure[\;$l = 3$.]{
        \includegraphics[width=0.45\textwidth]{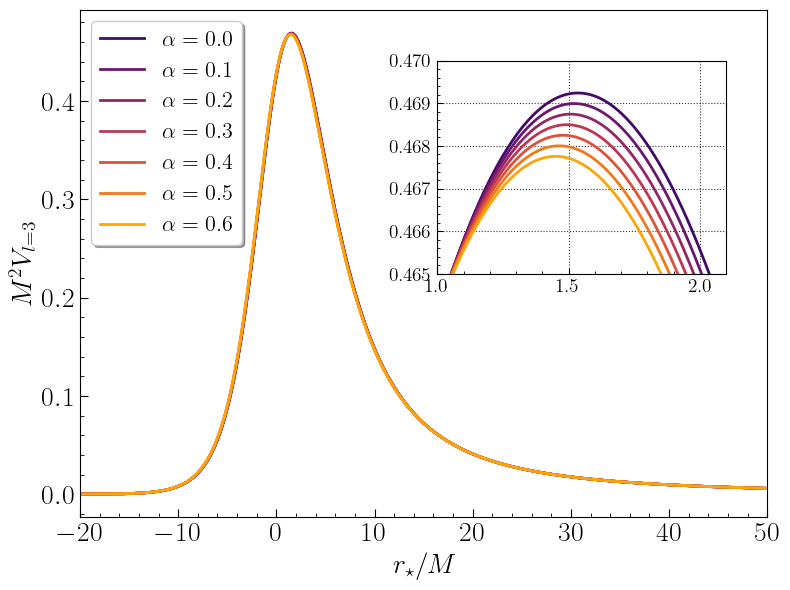}
        \label{fig:l=3}
    }
    
    \caption{\small {Effective potential for the metric \eqref{eq: metric function for qnm} in tortoise coordinates for $l=0,1,2,3$, and different values of the hair parameter $\alpha$. For every configuration, we set $M=1$ and used a fixed value of $R_{\rm s} = 0.2$.}}
    \label{fig: effective potential plot for qnm}
\end{figure}

Since we are dealing with scalar perturbations, the wave equation that describes the dynamics of the field is the Klein--Gordon equation \eqref{eq: klein gordon equation}, and its solution is given by Eq. \eqref{eq: schoredinger like equation for the scalar field}. For the coherent quantum GD hairy black hole, we can obtain the effective potential $V_0(r)$ as \eqref{eq: potential for the scalar field}. Fig. \ref{fig: effective potential plot for qnm} depicts the dependence of $V_0(r)$ on the hair parameter $\alpha$, for a fixed quantum core size $R_{\rm s}=0.2$, and four different values of the orbital number $l$. For $\alpha=0$ we recover the Schwarzschild effective potential. 

As the hair parameter $\alpha$ increases, the potential barrier becomes progressively lower while its peak is displaced only slightly along the tortoise coordinate. This behavior is also observed in the classical GD hairy black hole \cite{Cavalcanti:2022cga}. However, the effect is considerably weaker in the coherent quantum geometry. From Fig.~\ref{fig: effective potential plot for qnm}, one finds that increasing the hair parameter from $\alpha=0$ to $\alpha=0.6$ lowers the potential maximum by an amount ranging from $0.01\%$ to $0.3\%$, depending on the value of $l$, whereas the position of the maximum changes only marginally. Thus, unlike the classical solution, where the GD hair substantially suppresses the scattering barrier, the coherent quantum corrections largely preserve its height while introducing only small quantitative modifications. Physically, increasing the GD hair parameter redistributes the effective gravitational field outside the horizon, weakening the curvature responsible for the trapping of scalar waves. As a consequence, the effective potential barrier becomes lower than in the Schwarzschild case.

This attenuation effect over the black hole effective potential is also present in the classical GD hairy black hole geometry, as reported in Ref.  \cite{Cavalcanti:2022cga}, where it is verified that for $\alpha = 0.6$ the potential peak is $\sim $ 10\% lower than the Schwarzschild case. However, in the current coherent quantum GD hairy black hole, such attenuation is not as sharp as it is in the classical picture. By inspecting Fig. \ref{fig: effective potential plot for qnm}, one can estimate that for $\alpha =0.6$ the largest potential peak is $\sim 0.3 \%$ lower than the peak for $\alpha = 0$, for $l=0$, implying that for objects within the coherent quantum black hole models the GD hair has a weaker influence over the effective potential.

\begin{figure}[ht]
    \centering
    \includegraphics[width=0.48\linewidth]{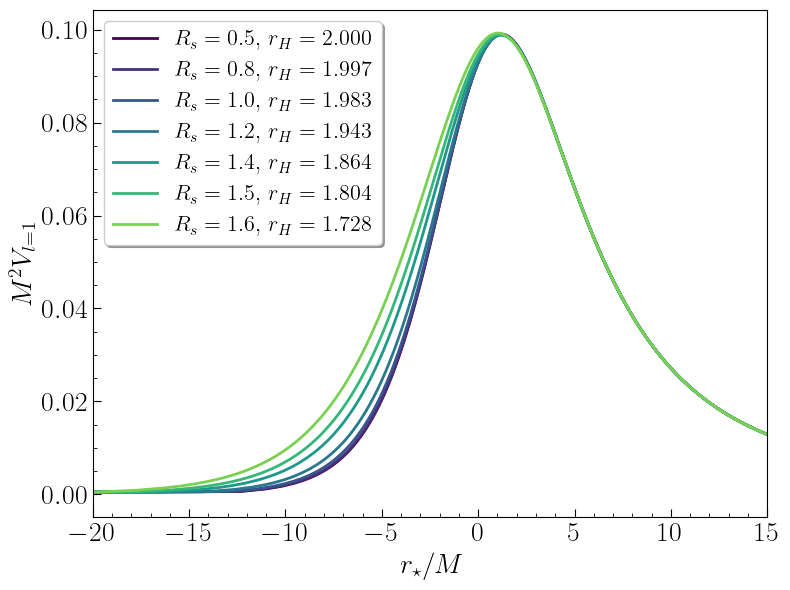}
    \hfill
    \includegraphics[width=0.48\linewidth]{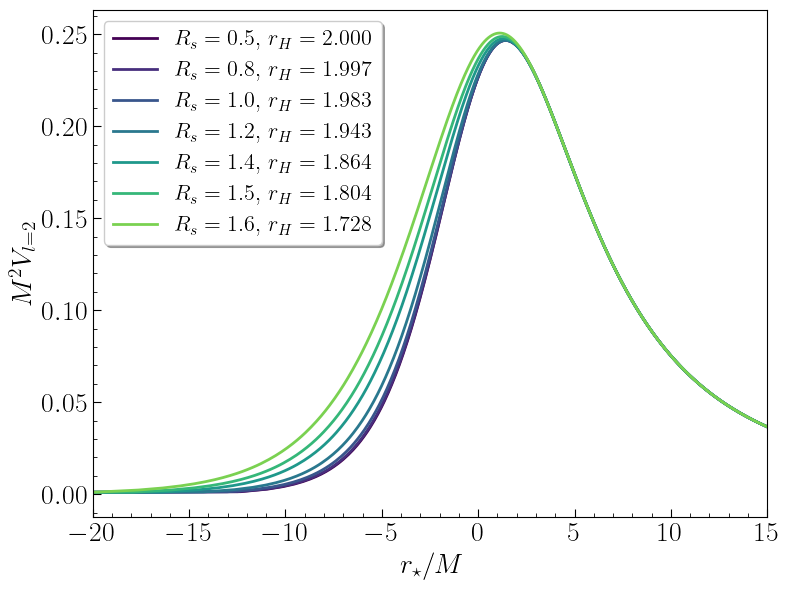}
    \caption{\small {Effective potential for the metric \eqref{eq: metric function for qnm} in tortoise coordinates for $l = 1$ (left) and $l = 2$ (right), and different values of quantum core size $R_{\rm s}$. For every configuration, we set $M=1$ and use a fixed value of $\alpha = 0.3$.}} 
    \label{fig: effective potential plots for different Rs}
\end{figure}

It is also worth analyzing the effect of the quantum core size on the effective potential. The parameter $R_{\rm s}$ is associated with the black hole inner region, and as already mentioned, the event horizon depends on its value, as depicted in Fig. \ref{fig:horizon_radius}. Recalling that now we consider $R_{\rm M} = 2$, one can realize that the major changes in the horizon position occur for quantum cores of order $R_{\rm s} \sim 0.8$ or higher. Fig.  \ref{fig: effective potential plots for different Rs} depicts the effect of higher $R_{\rm s}$ values on the effective potential curves. In both panels, we fixed $\alpha = 0.3$. {We can clearly see that for progressively larger quantum core sizes, the effective potential barrier becomes increasingly asymmetric. This behavior reflects the fact that the coherent quantum corrections mainly modify the near-horizon region of the geometry, while the asymptotic Schwarzschild-like behavior remains essentially unchanged. Consequently, only the inner side of the potential barrier undergoes significant deformation.} In particular, the left-hand side of the barrier broadens, producing a more gradual rise toward the maximum, while the right-hand side remains almost unchanged. As a consequence, the location of the peak is slightly shifted toward larger values of the tortoise coordinate, although its maximum value is only marginally affected. These modifications become appreciable only when $R_{\rm s}$ approaches the regime where the event horizon begins to depart significantly from the Schwarzschild value, consistently with the behavior shown in Fig. \ref{fig:horizon_radius}. Therefore, the dominant influence of the quantum core size does not alter the height of the potential barrier, but rather modifies its shape and width, especially in the near-horizon region. Since the QNM spectrum is determined by the shape of the effective potential, these geometric modifications are expected to induce quantitative changes in the oscillation frequencies and damping times of the coherent quantum hairy black hole. Such changes are expected to affect the propagation of perturbations through the geometry and may lead to quantitative differences in the corresponding QNM spectrum.

Comparing the two multipoles in Fig. \ref{fig: effective potential plots for different Rs}, we observe that the influence of the quantum core size is qualitatively the same for both $l=1$ and $l=2$. In both cases, increasing $R_{\rm s}$ yields the effective potential barrier to become progressively more asymmetric, with the left-hand side broadening and the peak shifting slightly toward larger values of the tortoise coordinate, while the right-hand side remains essentially unchanged. The maximum of the potential is only weakly affected, indicating that the dominant effect of the quantum core is to reshape the barrier rather than to modify its height. Quantitatively, however, the deformation is slightly more pronounced for the $l=2$ mode, whose higher potential barrier exhibits a somewhat larger broadening of the left shoulder and a marginally greater displacement of the peak. Nevertheless, the similarity between the two multipoles suggests that the quantum core primarily modifies the near-horizon geometry, with only a weak dependence on the angular momentum number. Consequently, one expects the corresponding QNM spectra to exhibit the same qualitative trends for different multipoles, although the precise frequency shifts and damping rates must be determined through the QNM analysis.

Finally, to compute the QNM frequencies of the coherent quantum GD hairy black hole, we employ the third-order WKB approximation. The quasinormal frequencies are given by Eq. \eqref{eq: third order WKB}. We present results for the QNM frequencies for values of $l$ such that $n \leq l$, since this is the range where the WKB method is most reliable. For lower multipoles, particularly the fundamental $l=0$ mode, the WKB approximation is generally less accurate. Nevertheless, it remains sufficient for identifying the qualitative dependence of the spectrum on the parameters $\alpha$ and ${R}_{\rm s}$. Different cases are analyzed, aiming to illustrate the influence of $\alpha$ and $R_{\rm s}$ on the oscillation frequencies and how they deviate from classical black hole models, including the classical hairy GD black hole.

The first case analyzed is the coherent quantum hairless black hole, consisting of setting $\alpha = 0$ in Eq. \eqref{eq: metric function for qnm}, which yields a metric function that reads
\begin{eqnarray}
    f(r,R_{\rm s}) = 1 -\frac{2M}{r} \,\operatorname{erf}\left(\frac{r}{R_{\rm s}}\right)\, .
\end{eqnarray}
Such a metric function corresponds to a quantum Schwarzschild geometry obtained by the coherent states approach. The QNMs of such a configuration are obtained in Ref. \cite{Antonelli:2025yol}, where the authors implement the WKB method using Padé approximants of order [6/7]. Their calculation is based on the library routine presented in Ref. \cite{Konoplya:2019hlu}. We employ the third-order WKB approximation to calculate the quasinormal frequencies for different values of the quantum core size $R_{\rm s}$. These results can be seen in Table \ref{tab:qnm alpha = 0}. The column $R_{\rm s} = 0$ corresponds to the classical Schwarzschild black hole case, and we can check that the quasinormal frequencies here have the same values found in Table \ref{tab: QNM Schwarzschild}. We notice that for a quantum core size of $R_{\rm s} = 0.5$ there is no relevant deviation for the quasinormal frequencies compared to the classical hairy black hole configuration. This is in agreement with our previous remarks, considering the effects of low $R_{\rm s}$ values on the effective potential. As $R_{\rm s}$ gets bigger than 1, the calculated frequencies start to show small deviations from the classical case.

\begin{table}[h!]
    \centering
    \renewcommand{\arraystretch}{1.3}
    \setlength{\tabcolsep}{8pt}
    \begin{tabular}{llllll}
        \specialrule{0.15em}{0pt}{2pt}
        $l$ &
        $n$ &
        $R_{\rm s} = 0$ (Classical) &
        $R_{\rm s} = 0.5$  &
        $R_{\rm s} = 1.0$  &
        $R_{\rm s} = 1.5$  \\
        \specialrule{0.08em}{2pt}{2pt}

        0 & 0 & $0.2093 - 0.2304i$ & $0.2093 - 0.2304i$ & $0.1758-0.2154i$ & $0.1825-0.2139i$  \\
        1 & 0 & $0.5822 - 0.1960i$ & $0.5822 - 0.1960i$ & $0.5801-0.1945i$ & $0.5782-0.1762i$ \\
        1 & 1 & $0.5244 - 0.6149i$ & $0.5244 - 0.6149i$ & $0.5109-0.6106i$ & $0.4949-0.5634i$\\
        2 & 0 & $0.9664 - 0.1936i$ & $0.9664 - 0.1936i$ & $0.9656-0.1930i$ & $0.9694-0.1772i$\\
        2 & 1 & $0.9264 - 0.5916i$ & $0.9264 - 0.5916i$ & $0.9216-0.5892i$ & $0.9222-0.5412i$\\
        2 & 2 & $0.8633 - 1.0070i$  & $0.8633 - 1.007i$  & $0.8493-1.0020i$ & $0.8422-0.9238i$\\
        3 & 0 & $1.3500 - 0.1930i$  & $1.3500 - 0.1930i$  & $1.3500-0.1926i$ & $1.3570-0.1775i$\\
        3 & 1 & $1.3210 - 0.5847i$  & $1.3210 - 0.5847i$  & $1.3180-0.5828i$ & $1.3250-0.5369i$\\
        3 & 2 & $1.2700 - 0.9882i$  & $1.2700 - 0.9882i$  & $1.2610-0.9842i$ & $1.2670-0.9067i$\\
        3 & 3 & $1.2040 - 1.4020i$   & $1.2040 - 1.4020i$   & $1.1860-1.3960i$ & $1.1900-1.2870i$\\
        \specialrule{0.15em}{2pt}{0pt}
    \end{tabular}
    \caption{QNM frequencies ($2M\omega$) for the hairless ($\alpha = 0$) coherent quantum Schwarzschild black hole.}
    \label{tab:qnm alpha = 0}
\end{table}

For a non-vanishing value of  $\alpha$, we recover the metric \eqref{eq: metric function for qnm}. Computing the WKB approximation to calculate the quasinormal frequencies for $\alpha =0.3$, we obtain the results shown in Table \ref{tab:qnm alpha = 0.3} for different values of $R_{\rm s}$. Table \ref{tab:qnm alpha = 0.6} shows the results for the quasinormal frequencies when considering $\alpha = 0.6$. The columns $R_{\rm s} = 0$ correspond to the classical GD configuration, where there are no quantum corrections to the black hole geometry. The first thing to notice from the results shown in Tables \ref{tab:qnm alpha = 0.3} and \ref{tab:qnm alpha = 0.6} is that a non-vanishing $\alpha$ results in relevant changes to the quasinormal frequencies when compared to the hairless configuration (Table \ref{tab:qnm alpha = 0}), even for lower values of $R_{\rm s}$. We also verify that for higher values of $\alpha$, both the real and imaginary frequencies decrease. Since the imaginary frequency oscillation is associated with the damping rate, this implies that the GD hair parameter $\alpha$ brings the black hole to a behavior closer to an oscillator. Since the magnitude of the imaginary part decreases, the damping time $\tau=1/|{\rm Im}\,\omega|$ increases. Therefore, perturbations survive for longer times, indicating that the GD hair makes the black hole ring down more slowly.

\begin{table}[h!]
    \centering
    \renewcommand{\arraystretch}{1.3}
    \setlength{\tabcolsep}{8pt}
    \begin{tabular}{llllll}
        \specialrule{0.15em}{0pt}{2pt}
        $l$ &
        $n$ &
        $R_{\rm s} = 0$ (GD) &
        $R_{\rm s} = 0.5$  &
        $R_{\rm s} = 1.0$  &
        $R_{\rm s} = 1.5$  \\
        \specialrule{0.08em}{2pt}{2pt}

        0 & 0 & $0.2028-0.2143i$ & $0.1939-0.2169i$ & $0.1688-0.2062i$ & $0.1671-0.2027i$ \\
        1 & 0 & $0.5727-0.1869i$ & $0.5475-0.1843i$ & $0.5455-0.1828i$ & $0.5419-0.1671i$ \\
        1 & 1 & $0.5199-0.5828i$ & $0.4907-0.5787i$ & $0.4793-0.5751i$ & $0.4568-0.5358i$ \\
        2 & 0 & $0.9491-0.1849i$ & $0.9097-0.1822i$ & $0.9088-0.1815i$ & $0.9104-0.1689i$ \\
        2 & 1 & $0.9132-0.5637i$ & $0.8710-0.5569i$ & $0.8667-0.5543i$ & $0.8630-0.5158i$ \\
        2 & 2 & $0.8554-0.9574i$ & $0.8096-0.9479i$ & $0.7977-0.9436i$ & $0.7814-0.8807i$ \\
        3 & 0 & $1.3260-0.1844i$ & $1.2710-0.1817i$ & $1.2710-0.1812i$ & $1.2750-0.1694i$ \\
        3 & 1 & $1.2990-0.5579i$ & $1.2430-0.5505i$ & $1.2400-0.5484i$ & $1.2430-0.5124i$ \\
        3 & 2 & $1.2530-0.9416i$ & $1.1930-0.9304i$ & $1.1860-0.9263i$ & $1.1850-0.8651i$ \\
        3 & 3 & $1.1930-1.3340i$ & $1.1300-1.3200i$ & $1.1150-1.3140i$ & $1.1050-1.2280i$ \\
        \specialrule{0.15em}{2pt}{0pt}
    \end{tabular}
    \caption{QNM frequencies ($2M\omega$) for the coherent quantum GD hairy black hole with $\alpha = 0.3$.}
    \label{tab:qnm alpha = 0.3}
\end{table}

\begin{table}[h!]
    \centering
    \renewcommand{\arraystretch}{1.3}
    \setlength{\tabcolsep}{8pt}
    \begin{tabular}{llllll}
        \specialrule{0.15em}{0pt}{2pt}
        $l$ &
        $n$ &
        $R_{\rm s} = 0$ (GD) &
        $R_{\rm s} = 0.5$  &
        $R_{\rm s} = 1.0$  &
        $R_{\rm s} = 1.5$  \\
        \specialrule{0.08em}{2pt}{2pt}

        0 & 0 & $0.1969-0.1978i$ & $0.1803-0.2043i$ & $0.1597-0.1960i$ & $0.1523-0.1923i$ \\
        1 & 0 & $0.5630-0.1779i$ & $0.5165-0.1736i$ & $0.5147-0.1725i$ & $0.5095-0.1585i$ \\
        1 & 1 & $0.5160-0.5512i$ & $0.4610-0.5455i$ & $0.4518-0.5432i$ & $0.4221-0.5098i$ \\
        2 & 0 & $0.9315-0.1762i$ & $0.8588-0.1719i$ & $0.8579-0.1713i$ & $0.8578-0.1611i$ \\
        2 & 1 & $0.8999-0.5361i$ & $0.8215-0.5251i$ & $0.8178-0.5233i$ & $0.8100-0.4919i$ \\
        2 & 2 & $0.8478-0.9083i$ & $0.7621-0.8939i$ & $0.7521-0.8910i$ & $0.7267-0.8398i$ \\
        3 & 0 & $1.3010-0.1758i$ & $1.2000-0.1714i$ & $1.2000-0.1710i$ & $1.2010-0.1618i$ \\
        3 & 1 & $1.2770-0.5313i$ & $1.1730-0.5192i$ & $1.1710-0.5177i$ & $1.1700-0.4893i$ \\
        3 & 2 & $1.2360-0.8954i$ & $1.1260-0.8775i$ & $1.1190-0.8746i$ & $1.1110-0.8258i$ \\
        3 & 3 & $1.1820-1.2670i$ & $1.0640-1.2450i$ & $1.0520-1.2410i$ & $1.0300-1.1720i$ \\
        \specialrule{0.15em}{2pt}{0pt}
    \end{tabular}
    \caption{QNM frequencies ($2M\omega$) for the coherent quantum GD hairy black hole with $\alpha = 0.6$.}
    \label{tab:qnm alpha = 0.6}
\end{table}

Our analysis shows that the GD hair and the coherent quantum core leave complementary imprints on the QNM spectrum. While the hair parameter primarily lowers the effective potential barrier, reducing both the oscillation frequency and the damping rate, the quantum core mainly reshapes the near-horizon portion of the potential and becomes relevant only when its size approaches the horizon scale. Consequently, the two parameters modify the ringdown signal in qualitatively different ways. The GD hair mainly shifts the characteristic frequencies of the oscillations, whereas the coherent quantum core produces additional changes associated with the deformation of the scattering potential close to the horizon. Since the ringdown phase of a compact-object merger is entirely governed by the QNM spectrum, sufficiently precise GW observations could, in principle, discriminate between classical scalar hair and coherent quantum corrections. Although the present analysis is restricted to scalar perturbations, the observed trends originate from modifications of the background geometry itself and are therefore expected to carry over, at least qualitatively, to the physically relevant gravitational perturbations.

\chapter{Conclusions}
\label{chap:conclusion}

Applying this prescription to the GD hairy black hole yields a geometry that is asymptotically classical while developing a finite quantum core at short distances. The Gaussian regulator suppresses high-momentum modes in the Fourier--Bessel decomposition, eliminating the characteristic $r^{-1}$ and $r^{-2}$ singularities. As a result, the coherent quantum GD hairy metric function becomes analytic at the origin, with all curvature invariants remaining finite under suitable parameter conditions. 

The classical GD hairy potential decomposes into an RN term and a Yukawa-like contribution controlled by the hair parameter $\alpha$ and the scale $\ell$. After Gaussian regularization, both the electromagnetic and hairy sectors are finite at the origin. The resulting coherent quantum GD hairy spacetime smoothly interpolates between an asymptotically flat exterior and a nonsingular quantum core, preserving the large-distance behavior while resolving the central singularity. 
From the effective Einstein equations, the corresponding stress-energy tensor can be interpreted as an anisotropic quantum fluid. The energy density and pressures remain finite at the center, with a vacuum-like equation of state analogous to a de Sitter core. The difference between tangential and radial pressures reflects the intrinsic anisotropy induced by quantum smearing and hair contributions.

We also computed the Misner--Sharp mass function and showed that, while the quantum RN sector asymptotically reproduces the ADM mass $M$, the hairy corrections renormalize the total mass at infinity. For small values of $R_{\rm s}$, the mass function reduces to the classical GD hairy expression with additional Yukawa-type corrections. 
The horizon structure of the coherent quantum GD hairy solution was investigated numerically. Depending on the values of $(R_{\rm M}, R_{\rm Q}, R_{\rm s}, \alpha)$, the coherent quantum GD hairy spacetime can exhibit two horizons, a degenerate (extremal) configuration, or no horizon at all. The competition between charge, mass, quantum core size, and hair amplitude determines whether a black hole or a horizonless compact object forms. In particular, we derived the condition for regularity at the origin and identified parameter regions where the geometry is nonsingular.

We analyzed null geodesics in the quantum-corrected GD hairy background. The photon ring radius, critical impact parameter, and light deflection were computed numerically. Both the quantum core scale $R_{\rm s}$ and the hair parameter $\alpha$ produce measurable deviations from the classical and quantum RN cases in the strong-field regime. These modifications leave imprints on black hole shadows and gravitational lensing, providing potential phenomenological settings to constrain the scale of quantum corrections and the presence of hair. {We additionally employed the third-order WKB method to calculate the QNMs of the coherent quantum GD hairy black hole for scalar perturbations, under the saturated hair charge conditions (Eqs. \eqref{eq: bounding condition for Q} and \eqref{eq: bounding condition for ell}), reducing its metric function to \eqref{eq: quantum + hairy metric}, which leads to a Schwarzschild-like coherent quantum GD hairy black hole. The results displayed in Tables \ref{tab:qnm alpha = 0}, \ref{tab:qnm alpha = 0.3}, and \ref{tab:qnm alpha = 0.6} show that both parameters $R_{\rm s}$ and $\alpha$ modify the oscillation frequencies relative to both the classical Schwarzschild black hole and the GD hairy black hole. These findings indicate that the quantum corrections introduced through the coherent-state approach also leave observable imprints on the dynamics of scalar perturbations in this spacetime. Since the third-order WKB approximation provides only a first estimate of the QNM spectrum, more accurate frequencies are expected from higher-order WKB schemes or fully numerical methods. We further expect that gravitational and other higher-order spin perturbations exhibit analogous deviations from their classical counterparts, potentially providing an additional observational probe of the model in the era of next-generation GW  detectors.}

The coherent quantum GD hairy black hole setup provides a self-consistent framework in which UV regularization, singularity resolution, modified horizon structure, and potentially observable strong-field signatures arise from a quantum description. The Gaussian smearing scale $R_{\rm s}$ governs the transition between classical geometry and a regular quantum core, while the hair parameter $\alpha$ controls deviations from the purely quantum-corrected RN case. 
Our results support the interpretation of GD hairy black holes as macroscopic quantum states whose classical singularities are softened, while admitting phenomenologically relevant hair.

\appendix
\renewcommand{\thechapter}{\Alph{chapter}}
\chapter{Gaussian regularization to the GD metric potential}
\label{Appendix_A}

In this appendix, we show how to effectively implement the Gaussian regularization of the potential $V(r)$ of the GD hairy black hole metric \eqref{eq: GD hairy black hole solution}, which is written in Eq. \eqref{eq: sum of both potentials}. Let us recall that we denote $V_{\rm RN}$ as the classical RN potential \eqref{eq:VRN_classical}, and $V_H$ is the GD hairy potential, written in \eqref{eq: GD hairy potential}. The regularization procedure shown here follows the one adopted in Ref. \cite{Antonelli:2025mcv}. In Section A.1, we reproduce the regularization done by the authors of the quantum RN potential, and in Section A.2, we apply it to the hairy potential.

\section{Regularized classical RN potential} \label{sec: A.1}
For a spherically symmetric function $V(r)$ in three dimensions, the Fourier transform is defined as
\begin{equation}
\tilde{V}({k})
= \int_{\mathbb{R}^3} \! d^3 r \; e^{i {k}\cdot{r}} V(r).
\end{equation}
Because $V(r)$ depends only on $r = |{r}|$,  
the transform also depends only on $k = |{k}|$.  
Performing the angular integrations gives the standard 3D radial transform:
\begin{equation}
\tilde{V}_{\rm RN}(k)
= 4\pi \int_0^{\infty} dr\, r^2 V(r) \frac{\sin(kr)}{kr}.
\label{eq:FT-3D}
\end{equation}
The classical RN solution reads 
\begin{equation}
V_{\rm RN}(r) = -\frac{G_NM}{r} + \frac{G_NQ^2}{2r^2},
\end{equation}
where $G_N$ is the gravitational coupling, $M$ is a mass parameter,
and $Q$ represents a charge-like parameter. The first step consists of computing the Fourier transform of the classical $V_{\rm RN}$.

Substituting into \eqref{eq:FT-3D}:
\begin{align}
\tilde{V}_{\rm RN}(k)
&= 4\pi \int_0^\infty dr\, r^2
\left(-\frac{G_NM}{r} + \frac{G_NQ^2}{2r^2}\right)
\frac{\sin(kr)}{kr} \notag\\[6pt]
&= \frac{4\pi}{k} \int_0^\infty dr\,
\left(-G_NM\,r + \frac{G_NQ^2}{2}\right) \frac{\sin(kr)}{r}.
\end{align}
Simplifying,
\begin{equation}
\tilde{V}_{\rm RN}(k)
= \frac{4\pi}{k}\left[
   -G_NM \int_0^\infty dr\, \sin(kr)
   + \frac{G_N Q^2}{2} \int_0^\infty dr\, \frac{\sin(kr)}{r}
   \right].
\label{eq:FT-separated}
\end{equation}
One recalls the standard integrals:
\begin{align}
\int_0^\infty \sin(kr)\,dr &= \frac{1}{k}, \\[4pt]
\int_0^\infty \frac{\sin(kr)}{r}\,dr &= \frac{\pi}{2}.
\end{align}
Substituting into Eq.~\eqref{eq:FT-separated} yields 
\begin{align}
\tilde{V}_{\rm RN}(k)
&= -\frac{4\pi G_NM}{k^2} + \frac{\pi^2 G_NQ^2}{k}.
\end{align}
The same result can be expressed using the general $d$-dimensional formula:
\begin{equation}
\tilde{V}_{\rm RN}(k)
= (2\pi)^{d/2} k^{1 - \frac{d}{2}}
\int_0^\infty dr\, r^{\frac{d}{2}} V(r)
J_{\frac{d}{2}-1}(kr),
\end{equation}
and for $d=3$, since $J_{1/2}(x)
= \sqrt{\tfrac{2}{\pi x}} \sin x$, one can verify that this reduces to Eq.~\eqref{eq:FT-3D}.

We want to compute the integral
\begin{equation}
\tilde{V}_{\rm RN}^{\rm q}(r) = \int_0^\infty \frac{k^2 \, dk}{2 \pi^2} \, \tilde{V}_{\rm RN}(k) \, e^{-k^2 R_S^2 /4} \, j_0(k r) \, . \label{eq: regularization of the RN potential}
\end{equation}
This integral yields the regularized quantum potential, obtained from the expectation value of the massless scalar field $\hat \Phi$ over the coherent state $\ket{g}$. The referred Gaussian regulator is the $\exp(-k^2 R_{\rm s}^2/4)$ term inside the integral. For completeness, the quantum corrected potential without regularization obtained in \cite{casadio2022quantum} reads:
\begin{align}
    ^{\rm (old)} \, V^{\rm q}_{\rm RN} (r) &= \bra{g} \hat \Phi \ket{g} = \int_0^{R_{\rm s}^{-1}} \frac{k^2 \, dk}{2 \pi^2} \, \tilde V_{\rm RN} (k) \, j_0 (kr) \\[8pt]
    &= -\frac{G_{\rm N}\, M}{r} \frac{2}{\pi} \, {\rm Si} \left(\frac{r}{R_{\rm s}}\right) + \frac{G_{\rm N} \, Q^2}{2r^2} \left[1 - \cos \left(\frac{r}{R_{\rm s}}\right)\right] \label{eq: old quantum RN potential}
\end{align}
The old quantum corrected potential in Eq. \eqref{eq: old quantum RN potential} contains a cosine and the sine integral function ${\rm Si}(z)$. The so-called spurious oscillations \cite{Antonelli:2025mcv} that show up in the geometry described by this potential are related to the presence of these functions. Such oscillations carry no physical significance and are related to the sharp UV cut-off $R_{\rm s}$. The Gaussian regulator factor employed in Eq. \eqref{eq: regularization of the RN potential} removes these oscillations, generating an \emph{improved quantum-corrected RN potential} \cite{Antonelli:2025mcv}.

Going back to the regularized potential, we start by splitting the integral \eqref{eq: regularization of the RN potential}
\[
\tilde{V}_{\rm RN}^{\rm q}(r) = -\frac{2 G_N M}{\pi} \int_0^\infty e^{-k^2 R_S^2 /4} \frac{\sin(kr)}{kr} \, dk 
+ \frac{G_N Q^2}{2} \int_0^\infty k \, e^{-k^2 R_S^2 /4} \frac{\sin(kr)}{kr} \, dk,
\]
One can rewrite each integral as
\[
\tilde{V}_{{\rm RN}_1}^{\rm q} = \int_0^\infty \frac{\sin(kr)}{k} e^{-k^2 R_S^2 /4} \, dk, \quad
\tilde{V}_{{\rm RN}_2}^{\rm q} = \int_0^\infty \sin(kr) e^{-k^2 R_S^2 /4} \, dk
\]
and, thereafter, express them in terms of special functions, as 
\begin{align*}
\tilde{V}_{{\rm RN}_1}^{\rm q} &= \int_0^\infty \frac{\sin(kr)}{k} e^{-a^2 k^2} \, dk
= \frac{\pi}{2} \, \mathrm{erf}\left(\frac{r}{2a}\right), \quad a = \frac{R_S}{2}, \\
\tilde{V}_{{\rm RN}_2}^{\rm q} &= \int_0^\infty \sin(kr) e^{-a^2 k^2} \, dk
= \frac{\sqrt{\pi}}{2a} \, \operatorname{F}\left(\frac{r}{2a}\right), \quad \operatorname{F}(x) = e^{-x^2} \int_0^x e^{y^2} dy .
\end{align*}

Since $2a = R_S$, we have
\[
\tilde{V}_{{\rm RN}_1}^{\rm q} = \frac{\pi}{2} \, \mathrm{erf}\left(\frac{r}{R_S}\right), \quad
\tilde{V}_{{\rm RN}_2}^{\rm q} = \frac{\sqrt{\pi}}{R_S} \, F\left(\frac{r}{R_S}\right).
\]

It implies that 
\[
\tilde{V}_{\rm RN}^{\rm q}(r) = -\frac{2 G_N M}{\pi r} \tilde{V}_{{\rm RN}_1}^{\rm q} + \frac{G_N Q^2}{2 r} \tilde{V}_{{\rm RN}_2}^{\rm q}
= -\frac{2 G_N M}{\pi r} \cdot \frac{\pi}{2} \mathrm{erf}\left(\frac{r}{R_S}\right)
+ \frac{G_N Q^2}{2 r} \cdot \frac{\sqrt{\pi}}{R_S} \operatorname{F}\left(\frac{r}{R_S}\right)
\]

\begin{equation}  
    \tilde{V}_{\rm RN}^{\rm q}(r) = -\frac{G_N M}{r} \, \mathrm{erf}\!\left(\frac{r}{R_S}\right) 
    + \frac{G_N Q^2}{2 r^2} \, \frac{2r}{R_S} \, \operatorname{F}\!\left(\frac{r}{R_S}\right)
    \,.    \label{eq: potencial quantico padrão RN}
\end{equation}

Eq. \eqref{eq: potencial quantico padrão RN} represents the regularized quantum RN potential, obtained in \cite{Antonelli:2025mcv}. For the small-$r$ limit of \eqref{eq: potencial quantico padrão RN}, where $F(x)$ is Dawson's function:
\[
F(x) = e^{-x^2} \int_0^x e^{y^2} \, dy.
\]
we can consider $r \ll R_S$. From the small-$x$ expansions, 
\begin{align*}
\mathrm{erf}(x) &\approx \frac{2}{\sqrt{\pi}} \left(x - \frac{x^3}{3} + \mathcal{O}(x^5)\right), \quad x \to 0,\\
F(x) &\approx x - \frac{2}{3} x^3 + \mathcal{O}(x^5), \quad x \to 0.
\end{align*}
Letting $x = r/R_S$, then
\[
\mathrm{erf}(r/R_S) \approx \frac{2}{\sqrt{\pi}} \frac{r}{R_S}, \quad
F(r/R_S) \approx \frac{r}{R_S}.
\]
The first term:
\[
-\frac{G_N M}{r} \mathrm{erf}\Big(\frac{r}{R_S}\Big) \approx -\frac{G_N M}{r} \cdot \frac{2}{\sqrt{\pi}} \frac{r}{R_S} = -\frac{2 G_N M}{\sqrt{\pi} R_S}.
\]
Second term:
\[
\frac{G_N Q^2}{ r R_S } F\Big(\frac{r}{R}\Big) \approx \frac{G_N Q^2}{r R_S} \cdot \frac{r}{R} = \frac{G_N Q^2}{R_S^2}.
\]
Both terms are finite as $r \to 0$.
Combining small-$r$ terms yields 
\[
\tilde{V}_{\rm RN}^{\rm q}(r) \approx -\frac{2 G_N M}{\sqrt{\pi} R_S} + \frac{G_N Q^2}{R_S^2}, \quad r \ll R.
\]
The small-$r$ behavior matches the Gaussian approximation:
\[
\tilde{V}_{\rm RN}^{\rm q}(r) \sim \exp\left(-\frac{R_S^2}{R_S^2}\right) \left(-\frac{2 G_N M}{\sqrt{\pi} R_S} + \frac{G_N Q^2}{R_S^2}\right),
\]
since $\exp(-R_S^2/R_S^2) \approx 1$ for $r \ll R_S$.
The singular $1/r$ Newtonian potential is regularized by the smearing scale $R_S$.

\section{Regularized GD hairy potential} \label{sec: A.2}

The Hairy Black Hole solution by gravitational decoupling under Dominant Energy Conditions (DEC) is given as
\begin{equation}
    f(r) = 1 - \frac{2 G_{\rm N} M + \alpha G_{\rm N} \ell}{r} + \frac{G_{\rm N}Q^2}{r^2} - \frac{\alpha G_{\rm N} M e^{-r/(G_{\rm N}M)}}{r}
\end{equation}
We can divide this term into the standard RN solution and the hair terms as
\begin{equation}
    f(r) = \left(1 - \frac{2G_{\rm N}M}{r} + \frac{G_{\rm N}Q^2}{r^2}\right) + \left(-\frac{\alpha G_{\rm N} M e^{-r/(G_{\rm N}M)}}{r} - \frac{\alpha G_{\rm N} \ell}{r}\right)
\end{equation} 
Recalling that the $f(r)$ term can be written in terms of a potential as $f(r) = 1 + 2V(r)$, the standard RN potential has been calculated previously, while the hairy potential can be given as
\begin{equation}
    V_\mathrm{H}(r) = \frac{1}{2}\left(-\frac{\alpha G_{\rm N} M e^{-r/G_{\rm N}M}}{r} - \frac{\alpha G_{\rm N} \ell}{r}\right) \label{eq: hairy potential}
\end{equation}
Now we want to compute the 3D Fourier--Bessel (Henkel) transform\footnote{See \url{https://math.arizona.edu/~faris/methodsweb/hankel.pdf}.} of the extra terms in the hairy black hole metric 
$$V_{\rm H1}(r) = -\dfrac{\alpha G_{\rm N} M e^{-r/G_{\rm N}M}}{r}, \qquad \qquad V_{\rm H2} = -\frac{\alpha G_{\rm N} \ell}{r}$$
The three-dimensional Fourier--Bessel transform of a spherically symmetric function $V(r)$ is defined as
\begin{equation}
\tilde{V}_{\rm H1}(k)
= 4\pi \int_0^\infty r^2V_{\rm H1}(r) \frac{\sin(kr)}{kr}\, dr
= \frac{4\pi}{k} \int_0^\infty r\, V_{\rm H1}(r)\, \sin(kr)\, dr.
\label{eq:fbdef}
\end{equation}
Substituting
\[
V_{\rm H1}(r) = -\frac{\alpha G_{\rm N} M e^{-r/G_{\rm N}M}}{r},
\]
we have
\begin{equation}
\tilde{V}_{\rm H1}(k)
= -\frac{4\pi \alpha G_{\rm N} M}{k}
\int_0^\infty e^{-r/G_{\rm N}M}\sin(kr)\, dr.
\end{equation}

\vspace{1em}
\noindent
Using the standard integral
\[
\int_0^\infty e^{-a r}\sin(b r)\, dr
= \frac{b}{a^2 + b^2}, \qquad a > 0,
\]
with $a = 1/G_{\rm N}M$ and $b = k$, we obtain
\begin{align}
\int_0^\infty e^{-r/G_{\rm N}M}\sin(kr)\, dr
&= \frac{k}{(1/G_{\rm N}M)^2 + k^2}
= \frac{k (G_{\rm N}M)^2}{1 + k^2(G_{\rm N}M)^2}.
\end{align}

\vspace{1em}
\noindent
Substituting back into (\ref{eq:fbdef}) gives
\begin{align}
\tilde{V}_{\rm H1}(k)
&= -\frac{4\pi \alpha G_{\rm N} M}{k}
\cdot \frac{k (G_{\rm N}M)^2}{1 + k^2 (G_{\rm N}M)^2}
= -\frac{4\pi \alpha (G_{\rm N} M)^3}{1 + k^2 (G_{\rm N}M)^2}.
\end{align}
\noindent
This is the standard Yukawa form factor. In the limit $ M \to \infty $,
\[
V(r) \to \frac{\alpha}{r}
\quad \Longrightarrow \quad
\tilde{V}_{\rm RN}(k) \to -\frac{4\pi \alpha G_{\rm N}}{k^2},
\]
which recovers the Fourier transform of the Coulomb potential.

We want to evaluate
\begin{equation}
\tilde{V}_{\rm H1}^{\rm q}(r)
= -\int_0^\infty
\frac{k^2}{2\pi^2}\,
\frac{4\pi \alpha (G_{\rm N} M)^3}{1 + k^2 (G_{\rm N}M)^2}\,
e^{-k^2 R_S^2/4}\,
j_0(kr)\, dk,
\label{eq:I_def}
\end{equation}
where $ j_0(kr) = \sin(kr)/(kr) $ is the spherical Bessel function of order zero.
\noindent
Simplifying constants gives
\begin{equation}
\tilde{V}_{\rm H1}^{\rm q}(r)
= -\frac{2\alpha (G_{\rm N}M)^3}{\pi r}
\int_0^\infty
\frac{k\, e^{-k^2 R_S^2/4}\, \sin(kr)}{1 + k^2 (G_{\rm N} M)^2}\, dk.
\label{eq:I_simplified}
\end{equation}
For real positive parameters $a, b, c > 0$, the following result holds:
\begin{equation}
\int_0^\infty
\frac{k\, e^{-a k^2}\, \sin(b k)}{k^2 + c^2}\, dk
= \frac{\pi}{2}\, e^{a c^2}
\left[
e^{-b c}\, \operatorname{erfc}\!\left(\frac{2 a c - b}{2\sqrt{a}}\right)
- e^{b c}\, \operatorname{erfc}\!\left(\frac{2 a c + b}{2\sqrt{a}}\right)
\right],
\label{eq:identity}
\end{equation}
where 
 $\operatorname{erfc}(x)$ is the complementary error function, defined by
\begin{equation}
\operatorname{erfc}(x)
= 1 - \operatorname{erf}(x)
= \frac{2}{\sqrt{\pi}} \int_{x}^{\infty} e^{-t^{2}}\, dt,
\label{eq:erfc_def}
\end{equation}
where \begin{equation}
\operatorname{erfc}(x)
= 1 - \operatorname{erf}(x)
= \frac{2}{\sqrt{\pi}} \int_{x}^{\infty} e^{-t^{2}}\, dt,
\label{eq:erfc}
\end{equation}
where the (ordinary) error function is
\begin{equation}
\operatorname{erf}(x)
= \frac{2}{\sqrt{\pi}} \int_{0}^{x} e^{-t^{2}}\, dt.
\label{eq:erf}
\end{equation}

In Eq.~\eqref{eq:I_simplified}, we identify
\[
a = \frac{R_S^2}{4}, \qquad
b = r, \qquad
c = \frac{1}{G_{\rm N} M}.
\]
Substituting these into Eq.~\eqref{eq:identity} gives
\begin{align}
\int_0^\infty
\frac{k\, e^{-k^2 R_S^2/4}\, \sin(kr)}{1 + k^2 M^2}\, dk
&= \frac{\pi}{2(G_{\rm N} M)^2}\, e^{R_S^2/(4 G_{\rm N}^2 M^2)} \nonumber \\
&\quad \times
\left[
e^{-r/G_{\rm N} M}\, \operatorname{erfc}\!\left(\frac{R_S}{2G_{\rm N} M} - \frac{r}{R_S}\right)
- e^{r/G_{\rm N} M}\, \operatorname{erfc}\!\left(\frac{R_S}{2G_{\rm N} M} + \frac{r}{R_S}\right)
\right].
\end{align}

Substituting this back into Eq.~\eqref{eq:I_simplified} yields
\begin{equation}
\tilde{V}_{\rm H1}^{\rm q}(r)
= \frac{\alpha G_{\rm N}  M e^{R_S^2/(2G_{\rm N} M)^2}}{r}
\left[e^{r/G_{\rm N} M}\, \operatorname{erfc}\!\left(\frac{R_S}{2G_{\rm N} M} + \frac{r}{R_S}\right)
-e^{-r/G_{\rm N} M}\, \operatorname{erfc}\!\left(\frac{R_S}{2G_{\rm N} M} - \frac{r}{R_S}\right)
\right]\, .\label{eq: correção do primeiro potencial de cabelo}
\end{equation}

For the limit $R_S \to 0$, since
\[
\operatorname{erfc}\!\left(\frac{R_S}{2G_{\rm N}M} - \frac{r}{R_S}\right) \to 2, \qquad
\operatorname{erfc}\!\left(\frac{R_S}{2G_{\rm N}M} + \frac{r}{R_S}\right) \to 0,
\]
we recover
\[
\lim_{R_S\to0}\tilde{V}_{\rm H1}^{\rm q}(r) = -\frac{\alpha G_{\rm N} M e^{-r/G_{\rm N}M}}{r},
\]
which is the standard Yukawa potential.

The large-$r$ behavior can also be implemented, as
For $r \gg R, M$,
\[
\tilde{V}_{\rm H1}^{\rm q}(r) \approx \frac{\alpha G_{\rm N} M e^{-r/G_{\rm N}M}}{r},
\]
showing that the Gaussian factor acts as a short-range regulator without altering long-distance physics.

Now, for the second hairy term, we repeat the procedure. First we must compute the 3D Fourier-Bessel transform for $V_{\rm H2}(r)$:
\begin{align}
    \tilde{V}_{\rm RN2}(k) &= 4\pi \int_0^{\infty} r^2 \, V_{\rm H2}(r) \, \frac{\sin(kr)}{kr} \, dr\\[6pt]
    &= -\frac{4\pi \alpha G_{\rm N} \ell}{k} \int_0^{\infty} \sin(kr) \, dr
\end{align}
which gives
\begin{equation}
    \tilde{V}_{\rm H2}(k) = -\frac{4\pi \alpha G_{\rm N} \ell}{k^2}
\end{equation}
We now wish to evaluate the quantum correction to the potential by calculating
\begin{equation}
    V^q_{\rm H2} (r) = -\int_{0}^{\infty} \frac{k^2 \, dk}{2 \pi^2}\, \frac{4\pi \alpha G_{\rm N} \ell}{k^2} \, e^{-k^2 R_S^2/4} \, j_0(kr)
\end{equation}
Simplifying the constants, we get
\begin{align*}
    V^q_{\rm H2} (r) = -\frac{2 \alpha G_{\rm N} \ell}{\pi r} \int_{0}^{\infty} \frac{\sin(kr)}{k} \, e^{-k^2 R_S^2/4} \, dk
\end{align*}
Using the integral again
\begin{equation}
    \int_{0}^{\infty} \frac{\sin(kr)}{k} \, e^{-a^2 k^2} \, dk = \frac{\pi}{2} \operatorname{erf}\left(\frac{r}{2a}\right),
\end{equation}
we obtain the final expression for the second term of the hairy potential:
\begin{equation}
    V^q_{\rm H2} = -\frac{\alpha G_{\rm N} \ell}{r} \operatorname{erf} \left(\frac{r}{R_S}\right) \label{eq: correção do segundo potencial de cabelo}
\end{equation}

By simply adding $V^{\rm q}_{\rm H1}$ and $V^{\rm q}_{\rm H2}$, we get the final form of the GD hairy potential as
\begin{align}
    V^{\rm q}_{\rm H} &= \frac{\alpha G_\textsc{n} M}{2r}\,
e^{R_{\rm s}^2/(2G_\textsc{n}M)^2}
\Bigg[
e^{r/(G_\textsc{n}M)}
\erfc\!\left(\frac{R_{\rm s}}{2G_\textsc{n}M}+\frac{r}{R_{\rm s}}\right)
\nonumber\\
&\hspace{4.5cm}
-
e^{-r/(G_\textsc{n}M)}
\erfc\!\left(\frac{R_{\rm s}}{2G_\textsc{n}M}-\frac{r}{R_{\rm s}}\right)
\Bigg]
- \frac{\alpha G_\textsc{n}\ell}{2r}\,
\erf\!\left(\frac{r}{R_{\rm s}}\right) \, .
\end{align}
\newpage

\bibliography{bibliografia.bib}
\addcontentsline{toc}{chapter}{Bibliography}

\end{document}